\documentclass[11pt,reqno]{amsart}
\usepackage[english]{babel}
\usepackage[letterpaper,margin=1in]{geometry}
\usepackage[utf8]{inputenc}
\usepackage{microtype}
\usepackage{mathtools}
\usepackage{amsmath,amsthm,amssymb,mathrsfs,stmaryrd}
\SetSymbolFont{stmry}{bold}{U}{stmry}{m}{n}
\usepackage{booktabs,array,enumitem}
\usepackage{tikz}
\usepackage{tikz-cd}
\usepackage[unicode,colorlinks=true,linkcolor=blue!55!black,citecolor=blue!55!black,urlcolor=blue!55!black]{hyperref}
\usepackage{colortbl}

\definecolor{ink}{RGB}{27,53,74}
\definecolor{sea}{RGB}{11,106,109}
\definecolor{brick}{RGB}{158,72,43}

\newif\ifshowchanges
\showchangestrue
\usepackage[normalem]{ulem}
\definecolor{revDel}{RGB}{176,41,53}
\definecolor{revIns}{RGB}{0,85,166}
\makeatletter
\newcommand{\redmathaux}[2]{\begingroup
  \setbox\z@=\hbox{$\m@th#1#2$}%
  \dimen@=\dimexpr(\ht\z@-\dp\z@)/2\relax
  \leavevmode\rlap{\raise\dimen@\hbox{\rule{\wd\z@}{.54pt}}}\box\z@\endgroup}

\makeatother

\newif\ifzwnotes
\zwnotestrue
\DeclareRobustCommand{\zw}[1]{%
  \ifshowchanges\ifzwnotes
    \leavevmode\begingroup\normalfont\small\color{red}%
    \hypersetup{citecolor=red,linkcolor=red,urlcolor=red}%
    [\textbf{zw:}~#1]\endgroup
  \fi\fi}
\numberwithin{equation}{section}
\allowdisplaybreaks[1]
\setlist[enumerate]{topsep=5pt,itemsep=3.5pt,leftmargin=2em}
\setlist[itemize]{topsep=5pt,itemsep=3.5pt,leftmargin=1.8em}
\makeatletter
\renewcommand\subsection{\@startsection{subsection}{2}{\z@}{13pt \@plus 3pt \@minus 2pt}{5pt}{\normalfont\normalsize\bfseries}}
\renewcommand\paragraph{\@startsection{paragraph}{4}{\z@}{8pt \@plus 2pt \@minus 1pt}{-0.7em}{\normalfont\normalsize\bfseries}}
\def\@tocline#1#2#3#4#5#6#7{\relax
  \ifnum #1>\c@tocdepth
  \else
    \par \addpenalty\@secpenalty\addvspace{#2}%
    \begingroup \hyphenpenalty\@M
    \@ifempty{#4}{%
      \@tempdima\csname r@tocindent\number#1\endcsname\relax
    }{%
      \@tempdima#4\relax
    }%
    \parindent\z@ \leftskip#3\relax \advance\leftskip\@tempdima\relax
    \rightskip\@pnumwidth plus4em \parfillskip-\@pnumwidth
    #5\leavevmode\hskip-\@tempdima
      #6\nobreak\relax
    \ifnum #1=1 \hfill\else
      \leaders\hbox{$\m@th\mkern 4.5mu\hbox{.}\mkern 4.5mu$}\hfill
    \fi
    \hbox to\@pnumwidth{\@tocpagenum{#7}}\par
    \nobreak
    \endgroup
  \fi}
\renewcommand{\l@section}{\@tocline{1}{2.2pt plus 0.5pt}{0pt}{}{\bfseries}}
\renewcommand{\l@subsection}{\@tocline{2}{0.5pt}{2.2em}{}{\normalfont}}
\renewcommand{\l@subsubsection}{\@tocline{3}{0pt}{3.8em}{}{\normalfont\small}}
\renewenvironment{abstract}{%
  \global\setbox\abstractbox=\vtop \bgroup
    \vspace{6pt}%
    {\centering\normalfont\scshape\normalsize\abstractname\par}%
    \vspace{5pt}%
    \normalfont\small
    \linespread{1.12}\selectfont
    \list{}{\labelwidth\z@
      \leftmargin 2.2em \rightmargin\leftmargin
      \listparindent 1.5em \itemindent 1.5em
      \topsep\z@ \partopsep\z@
      \parsep \z@
      
    }%
    \item\relax
}{%
  \endlist\egroup
  \ifx\@setabstract\relax \@setabstracta \fi
}
\makeatother

\theoremstyle{plain}
\newtheorem{theorem}{Theorem}[section]
\newtheorem{proposition}[theorem]{Proposition}
\newtheorem{lemma}[theorem]{Lemma}
\newtheorem{corollary}[theorem]{Corollary}

\theoremstyle{definition}
\newtheorem{definition}[theorem]{Definition}

\DeclareMathOperator{\GL}{GL}
\DeclareMathOperator{\SL}{SL}
\DeclareMathOperator{\PGL}{PGL}

\DeclareMathOperator{\Ind}{Ind}
\DeclareMathOperator{\Stab}{Stab}
\DeclareMathOperator{\Deck}{Deck}

\DeclareMathOperator{\Tr}{Tr}
\DeclareMathOperator{\Fr}{Fr}
\DeclareMathOperator{\ord}{ord}
\DeclareMathOperator{\im}{im}
\newcommand{\bdot}{{\raisebox{0.12ex}{\scalebox{0.62}{$\scriptstyle\bullet$}}}}
\DeclareMathOperator{\wt}{wt}

\DeclareMathOperator{\adj}{adj}
\DeclareMathOperator{\id}{id}
\DeclareMathOperator{\Nrd}{Nrd}

\newcommand{\ket}[1]{\lvert #1\rangle}

\newcommand{\one}{\mathbf{1}}
\newcommand{\CP}{\mathbb{CP}^{\smash[t]{2^{\ell\mkern-1.5mu-\mkern-1.5mu 1}}}\mkern-3mu}

\hypersetup{
  pdftitle={Addressable T Gates on Good Quantum LDPC Codes via p-adic Chern-Simons Theory},
  pdfauthor={}
}

\title[Addressable $T$ Gates via $\lowercase{p}$-adic Chern--Simons Theory]{Addressable $T$ Gates on Good Quantum LDPC Codes\\ via $p$-adic Chern--Simons Theory}
\author[Y. Li]{Yiming Li\textsuperscript{1}}
\author[Z. Li]{Zimu Li\textsuperscript{1}}
\author[Z. Han]{Zhengyi Han\textsuperscript{1}}
\author[H. Zheng]{Han Zheng\textsuperscript{2}}
\author[Z.-W. Liu]{Zi-Wen Liu\textsuperscript{1}}

\AddToHook{cmd/@setauthors/after}{%
  \begingroup
  \centering\footnotesize
  \textsuperscript{1}\,Yau Mathematical Sciences Center,
  Tsinghua University\\
  \textsuperscript{2}\,Department of Computer Science,
  The University of Chicago\par
  \endgroup
}
\date{}

\begin{document}

\begin{abstract}
We construct asymptotically good quantum LDPC and quantum locally testable codes supporting a linear number of parallelizable and addressable transversal $R_\ell$ phase gates at any level $\ell \ge 2$ of the Clifford hierarchy.

Conceptually, the construction realizes a non-Archimedean abelian Chern--Simons theory with Kaluza--Klein compactification. Taking a compact Bott tower carrying the odd self-intersection of $\CP$ as the internal space, we fiber it over a Ramanujan cubical complex and tensor with a sheaf of $\SL_2$ spin representations, importing the self-intersection into the code complex. Iterated Pontryagin squaring realizes this self-intersection as a modulo-$2^\ell$ phase, yielding a single logical $R_\ell$ gate on a fixed base complex. We then amplify this gate using congruence covers of increasing degree: covering symmetries supply global sections on the cover, and decoupling the induced phases gives linearly many independently addressable logical $R_\ell$ gates.
\end{abstract}

\maketitle

\vspace{-18pt}
{\linespread{1.02}\selectfont\setlength{\parskip}{0pt}\tableofcontents}

\section{Introduction}\label{sec:intro}

To achieve fault-tolerant quantum computation with low space and time overhead~\cite{Gottesman2013,Fawzi2018PolyTime,Tamiya2024PolylogTime,Nguyen2025FT,Han2026FT}, a major route builds on quantum low-density parity-check (qLDPC) codes~\cite{Gottesman2013,LDPC2021} and quantum locally testable codes (qLTCs)~\cite{AharonovEldar2015QLTC} with the strongest possible parameters.
Recent breakthroughs have achieved optimal asymptotic parameters: asymptotically good qLDPC codes~\cite{PK22,QuantumTanner2022,DHLV2022,losslessQLDPC} achieve constant encoding rate and linear distance with bounded check weight and degree, and asymptotically good qLTCs~\cite{GJ,BLN,CHLT,Cohen2026qLTC_lossless} further attain constant soundness.
Universal computation also requires fault-tolerant non-Clifford operations.
In particular, transversal implementations consist of a single layer of physical gates acting on most one qubit per code block, preventing errors from spreading within a block and thus providing naturally fault-tolerant computation primitives through magic state distillation~\cite{BK05,BH,HastingsHaah,Krishna_Tillich2019,Wills2024magic,GG,Nguyen2025CCZ} and direct low-overhead logical action~\cite{Han2026FT}.
However, realizing transversal gates demands rigid global algebraic structure, which stands in tension with the local sparsity and good parameters of asymptotically good qLDPC codes and qLTCs. Understanding which transversal non-Clifford operations these codes can support therefore constitutes a fundamental question.

For efficient execution of general quantum circuits, \emph{parallelizable} and \emph{addressable} control is desirable because it allows many logical gates to act simultaneously on independently chosen targets~\cite{ZSCB,HVWZAddressable,Guemard,GasnierGuemard2026,ZZJX26,CCZ,GTZ,LWC,Mei,CG2,WLC}.
Previous work has achieved transversal $\mathrm{C}\mathrm{C}Z$ gates with parallelism and addressability, together with optimal code parameters~\cite{CCZ}.
Another standard non-Clifford primitive for universal computation is the single-qubit $T$ gate, namely a $Z$-phase rotation by $\pi/4$. Unlike $\mathrm{C}\mathrm{C}Z$, which has order $2$, $T$ has order $8$, fundamentally changing the algebraic conditions for transversality and demanding genuinely different mathematical structure.
Whether transversal $T$ can similarly be achieved on qLDPC codes with optimal parameters has remained open.

For each integer $\ell \ge 1$, define the phase gate
\begin{align}
  R_\ell \;\coloneqq\; \operatorname{diag}\bigl(1,\exp(2\pi i / 2^\ell)\bigr),
\end{align}
so that $R_1 = Z$, $R_2 = S$, and $R_3 = T$.  All implicit constants in $\Theta_\ell(\cdot)$ and $\Omega_\ell(\cdot)$ may depend on $\ell$ but never on the code block length $N$.
Here we resolve the above problem for $T$ and, more generally, for the entire family of phase gates $R_\ell$.

\begin{theorem}\label{thm:main}
For any integer $\ell \ge 2$, there exist
\begin{itemize}
\item $\llbracket N, \Theta(N), \Theta(N)\rrbracket$ quantum LDPC codes
\item $\llbracket N, \Theta(N), \Theta(N)\rrbracket$ quantum locally testable codes with soundness $\Theta(1)$
\end{itemize}
that support $k_{R_\ell} = \Theta(N)$ parallelizable and addressable nontrivial transversal logical $R_\ell$ gates.
\end{theorem}

Our construction links addressable transversal gates on good qLDPC codes to $p$-adic Chern--Simons theory.
Drawing on Kaluza--Klein compactification, we separate the topology that generates logical phases from the expansion that protects the encoded information.


\paragraph{Previous work.}

Global expansion of high-dimensional cubical complexes together with product expansion of local codes~\cite{DHLV2022,KP22,DLV,Panteleev2024,KP2025Extendable} provides the foundation for (almost) good qLDPC codes and qLTCs~\cite{GJ,BLN,CHLT}. From the sheaf code perspective~\cite{LSWLL}, realizing transversal non-Clifford gates via cup products combines these expansion properties with a compatible multiplicative structure on the local codes. Ref.~\cite{LLL} develops a covering space framework for sheaf code cup products and establishes product-expanding punctured Reed--Solomon local codes to supply this multiplicative structure. On the cubical sheaf complex of~\cite{DLV}, this construction yields nontrivial transversal logical $\mathrm{C}\mathrm{C}Z$ and $\mathrm{C}^{r-1}Z$ gates on almost-good qLDPC codes and qLTCs, with polylogarithmic losses in distance and soundness. On asymptotically good qLTCs~\cite{GJ,BLN,CHLT}, the underlying arithmetic identifications disrupt the product structure used to evaluate cup products. Ref.~\cite{CCZ} nonetheless constructs a nonvanishing $\mathbb{Z}/2$-valued logical cup product pairing directly in this arithmetic setting and amplifies it via covering space symmetries into linearly many independent pairings. Across three blocks of good qLTCs, these pairings yield parallelizable and addressable transversal logical $\mathrm{C}\mathrm{C}Z$ gates that apply $(-1)^{\sum_{j\in S}a_j b_j c_j}$ on logical basis states for any subset $S$ of $\Theta(N)$ logical triples. Because the cup products in~\cite{LLL,CCZ} are $\mathbb{Z}/2$-valued, they produce only $\pm 1$ phases: identifying the three blocks ($a_j = b_j = c_j$) collapses the $\mathrm{C}\mathrm{C}Z$ phase to $(-1)^{\sum_{j\in S} b_j^3} = (-1)^{\sum_{j\in S} b_j}$, a layer of Clifford $Z$ gates. By contrast, addressable single-block $R_\ell$ gates apply finer phases $\exp(2\pi i\sum_j m_j b_j/2^\ell)$ with $m_j \in \mathbb{Z}/2^\ell$ (for instance, modulo $8$ for $T$). To realize these finer phases within the sheaf code framework, we need to lift the cohomology invariants from $\mathbb{Z}/2$ to $\mathbb{Z}/2^\ell$.

On the transversal $T$ side, early constructions centered on triorthogonal codes~\cite{BH}, which introduced triple-overlap orthogonality as an algebraic criterion for such gates and yielded constant-distance families for magic state distillation. In parallel, topological codes such as three-dimensional color codes and their generalizations~\cite{Bombin_2007,Bombin_2013,Kubica2015,PinCode}, together with quantum Reed--Muller codes and their extensions~\cite{BCHK,Coble_2026Coxeter}, realize transversal $T$ and higher-level phase gates with sublinear distance or vanishing rate. Non-LDPC algebraic constructions have pushed these transversal phase gates to asymptotically good parameters~\cite{WillsT,SJ} and to full independent addressability across all logical qubits~\cite{LWC,Mei,WLC}. Imposing the LDPC condition introduces a substantial additional obstruction: Ref.~\cite{Mei} constructs low-weight Pauli and non-Pauli subsystem codes with transversal $T$ gates at sublinear distance.

\begingroup
\hypersetup{hidelinks}
In Tables~\ref{tab:prior-ccz} and~\ref{tab:prior-t}, we summarize existing results on logical $\mathrm{C}\mathrm{C}Z$ and $T$ gates, respectively. We compare the number of individually addressable positions with the number of gates that can act in parallel. We count disjoint triples for $\mathrm{C}\mathrm{C}Z$ and individual logical qubits for $T$, including implementations by bounded-depth circuits. Here $N$ denotes the code length, $k$ the number of logical qubits or qudits, $d$ the distance, and $\rho$ the soundness. For subsystem codes, $k$ and $d$ refer to the protected subsystem. A dash means that we quote no guarantee. Boldface indicates optimality in each property (LDPC checks, $\Theta(N)$ for $k$, $d$, or either gate count, and $\Theta(1)$ for $\rho$).

\newcommand{\optcell}{\boldmath\bfseries}
\newcommand{\tabmark}[1]{\textsuperscript{\normalfont #1}}
\newcommand{\tabnote}[2]{\par\noindent\hangindent=1.05em\hangafter=1\makebox[1.05em][l]{\tabmark{#1}}#2\par}

\begin{table}[!htbp]
\caption{Parameters of quantum codes with logical $\mathrm{C}\mathrm{C}Z$ gates}
\label{tab:prior-ccz}
\centering\scriptsize
\setlength{\tabcolsep}{1.5pt}
\renewcommand{\arraystretch}{1.17}
\newcommand{\workgroup}[1]{\multicolumn{7}{@{}l}{\itshape #1}\\[1pt]}
\begin{tabular*}{\linewidth}{@{\extracolsep{\fill}}lcccccc}
\toprule
Construction & Checks & $k$ & $d$ & $\rho$ & Addressable & Parallel \\
\midrule
\workgroup{Topological codes}
\quad Vasmer and Browne~\cite{VBsurface} & \optcell LDPC & $3$ & $\Theta(N^{1/3})$ & --- & $1$ & $1$ \\
\quad Zhu et al.~\cite{ZSCB}, fiber bundle & \optcell LDPC & $\Omega(N/\sqrt{\log N})$ & $\Omega(\sqrt{\log N})$ & --- & $\Omega(N/\sqrt{\log N})$\tabmark{a} & $\Omega(1)$ \\
\quad Breuckmann et al.~\cite{CG1} & \optcell LDPC & $9$ & $\Theta(N^{1/3})$ & --- & --- & $\Theta(1)$ \\
\quad Sahay et al.~\cite{SLKchain}, one block & \optcell LDPC & $3$ & $\Theta(N^{1/3})$ & --- & $1$ & $1$ \\
\addlinespace[3pt]
\workgroup{Rainbow and Tanner color codes}
\quad Scruby et al.~\cite{SPW} & \optcell LDPC & \optcell $\Theta(N)$ & $\Theta(\log N)$ & --- & --- & $\Omega(1)$ \\
\quad Gulshen and Kaufman~\cite{qtannercolor}\tabmark{b} & \optcell LDPC & --- & --- & --- & --- & --- \\
\addlinespace[3pt]
\workgroup{Thickened products}
\quad Zhu~\cite{ZhuA}, $15$-manifold & Subsystem & \optcell $\Theta(N)$ & $\Omega(N^{1/2})$ & --- & --- & $\Omega(N^{1/2})$ \\
\quad Zhu~\cite{ZhuB}, $33$-manifold & Subsystem & $\Theta(N^{2/3})$ & --- & --- & --- & $\Omega(N^{1/3})$ \\
\addlinespace[3pt]
\workgroup{Hypergraph and balanced product codes}
\quad Li et al.~\cite{LSWLL}, high girth & \optcell LDPC & $\Theta(N^{1/3})$ & $\Theta(\log N)$ & --- & $\Theta(N^{1/3})$ & $\Theta(N^{1/3})$ \\
\quad Golowich et al.~\cite{GTZ} & Subsystem & $\Omega(N^{1-\varepsilon})$ & $\Omega(N^{(1-\varepsilon)/3})$ & --- & $\Omega(N^{1-\varepsilon})$ & $\Omega(N^{1-\varepsilon})$ \\
\quad Breuckmann et al.~\cite{CG2}, folded & Subsystem & $\Omega(N^{1-\varepsilon})$ & $\Omega(N^{(1-\varepsilon)/3})$ & --- & $\Omega(N^{1-\varepsilon})$ & $\Omega(N^{1-\varepsilon})$ \\
\quad Tan and Zhu~\cite{TanZhu} & \optcell LDPC & $\Omega(N^{1-\varepsilon})$ & $\Omega(N/\log^2 N)$ & --- & $\Omega(N^{1-\varepsilon})$ & $\Omega(N^{1-\varepsilon})$ \\
\addlinespace[3pt]
\workgroup{Products of algebraic codes with growing check weight}
\quad Golowich and Lin~\cite{GLProducts} & $\widetilde O(1)$ & $\Omega(N^{1-\varepsilon})$ & $\widetilde\Omega(N^{1/3})$ & --- & --- & $\Omega(N^{1-\varepsilon})$ \\
\quad Golowich and Guruswami~\cite{GGSublinear} & $O(\sqrt N\log^{3/2}N)$ & $\Theta(N/\log^2 N)$ & $\Omega(N/\log^3 N)$ & --- & --- & $\Omega(N/\log^3 N)$ \\
\quad Golowich et al.~\cite{GTZ}, constant rate & $O(N^\varepsilon)$ & \optcell $\Theta(N)$ & $\Omega(N^{1/3})$ & --- & \optcell $\Theta(N)$ & \optcell $\Theta(N)$ \\
\addlinespace[3pt]
\workgroup{Quantum Reed--Muller and tensor network codes}
\quad Barg et al.~\cite{BCHK} & Non-LDPC & $\log_2 N$ & $2$ & --- & $\Theta(\log N)$ & $\Theta(\log N)$ \\
\quad Cao and Lackey~\cite{CaoLackey} & Non-LDPC & $\Theta(N^{\log_{135}3})$ & $\Omega(N^{\log_{135}3})$ & --- & $\Theta(N^{\log_{135}3})$ & $\Theta(N^{\log_{135}3})$ \\
\addlinespace[3pt]
\workgroup{Algebraic geometry and quantum group codes}
\quad Golowich and Guruswami~\cite{GG} & Non-LDPC & \optcell $\Theta(N)$ & \optcell $\Theta(N)$ & --- & --- & \optcell $\Theta(N)$ \\
\quad Nguyen~\cite{Nguyen} & Non-LDPC & \optcell $\Theta(N)$ & \optcell $\Theta(N)$ & --- & --- & \optcell $\Theta(N)$ \\
\quad He et al.~\cite{HVWZAddressable}, Reed--Solomon & Non-LDPC & $\Omega(N/\log^3 N)$ & $\Omega(N/\log^3 N)$ & --- & $\Omega(N/\log^3 N)$ & $\Omega(1)$ \\
\quad He et al.~\cite{HVWZAddressable}, fixed triples & Non-LDPC & \optcell $\Theta(N)$ & \optcell $\Theta(N)$ & --- & \optcell $\Theta(N)$ & \optcell $\Theta(N)$ \\
\quad He et al.~\cite{HVWZAddressable}, any triple & Non-LDPC & \optcell $\Theta(N)$ & \optcell $\Theta(N)$ & --- & \optcell $\Theta(N)$ & $\Omega(1)$ \\
\quad Gu\'emard~\cite{Guemard}, qudits & Non-LDPC & \optcell $\Theta(N)$ & \optcell $\Theta(N)$ & --- & \optcell $\Theta(N)$ & \optcell $\Theta(N)$ \\
\quad Gasnier and Gu\'emard~\cite{GasnierGuemard} & Non-LDPC & \optcell $\Theta(N)$ & \optcell $\Theta(N)$ & --- & \optcell $\Theta(N)$ & \optcell $\Theta(N)$ \\
\addlinespace[3pt]
\workgroup{Cubical sheaf codes}
\quad Li et al.~\cite{LLL}, qLTC & \optcell LDPC & \optcell $\Theta(N)$ & $\Theta(N/\log^5 N)$ & $\Theta(\log^{-5}N)$ & --- & $\Omega(1)$ \\
\quad Li et al.~\cite{CCZ}, qLTC & \optcell LDPC & \optcell $\Theta(N)$ & \optcell $\Theta(N)$ & \optcell $\Theta(1)$ & \optcell $\Theta(N)$ & \optcell $\Theta(N)$ \\
\bottomrule
\end{tabular*}
\par\smallskip
\begin{minipage}{\linewidth}
\footnotesize\raggedright
\tabnote{a}{Addressability requires ancilla   and measurements.}
\tabnote{b}{Simplicial sheaf framework for transversal $\mathrm{C}\mathrm{C}Z$; asymptotic code and gate parameters remain open.}
\par
\end{minipage}
\end{table}

\begin{table}[!htbp]
\caption{Parameters of quantum codes with logical $T$ gates}
\label{tab:prior-t}
\centering\footnotesize
\setlength{\tabcolsep}{1.7pt}
\renewcommand{\arraystretch}{1.17}
\newcommand{\workgroup}[1]{\multicolumn{7}{@{}l}{\itshape #1}\\[1pt]}
\begin{tabular*}{\linewidth}{@{\extracolsep{\fill}}lcccccc}
\toprule
Construction & Checks & $k$ & $d$ & $\rho$ & Addressable & Parallel \\
\midrule
\workgroup{Topological codes}
\quad Bomb\'in and Martin-Delgado~\cite{Bombin_2007} & \optcell LDPC & $1$ & $\Theta(N^{1/3})$ & --- & $1$ & $1$ \\
\quad Dastbasteh et al.~\cite{Dastbasteh2026} & --- & $1$ & $\Theta(N^{1/3})$ & --- & $1$ & $1$ \\
\quad Barkeshli et al.~\cite{BHK24}\tabmark{a} & \optcell LDPC & $1$ & $\Theta(N^{1/3})$ & --- & --- & $1$ \\
\quad Hsin et al.~\cite{HKZ24} & \optcell LDPC & $1$ & $\Theta(N^{1/3})$ & --- & $1$ & $1$ \\
\quad Kobayashi et al.~\cite{KZH26} & Clifford & $1$ & $\Theta(\sqrt N)$ & --- & $1$ & $1$ \\
\quad Breuckmann et al.~\cite{CG2} & \optcell LDPC & $3$ & $\Theta(N^{1/3})$ & --- & $3$ & $1$ \\
\quad Meiburg~\cite{Mei}, quaternion & \optcell LDPC & $2$ & $\Omega(N^{1/3})$ & --- & --- & $2$ \\
\addlinespace[4pt]
\workgroup{Reed--Muller, triorthogonal, and divisible codes}
\quad Bravyi and Haah~\cite{BH}\tabmark{b} & Non-LDPC & \optcell $\Theta(N)$ & $2$ & --- & --- & \optcell $\Theta(N)$ \\
\quad Haah and Hastings~\cite{HaahHastings}\tabmark{b} & Non-LDPC & $\Theta(\sqrt N)$ & $\Omega(\sqrt N/\log N)$ & --- & --- & $\Theta(\sqrt N)$ \\
\quad Hastings and Haah~\cite{HastingsHaah}\tabmark{c} & Non-LDPC & $N^{H_2(1/6)+o(1)}$ & $\Theta(N^{1/3})$ & --- & --- & $N^{H_2(1/6)+o(1)}$ \\
\quad Haah~\cite{HaahTowers} & Non-LDPC & $\Omega(\sqrt N)$ & $\Omega(\sqrt N)$ & --- & --- & $\Omega(\sqrt N)$ \\
\quad Wills~\cite{WillsT}\tabmark{d} & Non-LDPC & \optcell $\Theta(N)$ & $\Omega(2^{c\sqrt{\log N}})$ & --- & --- & \optcell $\Theta(N)$ \\
\addlinespace[4pt]
\workgroup{Tensor networks and code extensions}
\quad Cao and Lackey~\cite{CaoLackey} & Non-LDPC & $\Theta(N^{\log_{135}3})$ & $\Omega(N^{\log_{135}3})$ & --- & $\Theta(N^{\log_{135}3})$ & $\Theta(N^{\log_{135}3})$ \\
\quad Reddy and Kashyap~\cite{ReddyKashyap} & Non-LDPC & $\Omega(N^{1/3-o(1)})$ & $\Omega(N^{1/3-o(1)})$ & --- & $\Omega(N^{1/3-o(1)})$ & $\Omega(N^{1/3-o(1)})$ \\
\addlinespace[4pt]
\workgroup{Algebraic geometry codes}
\quad San-Jos\'e~\cite{SJ} & Non-LDPC & \optcell $\Theta(N)$ & \optcell $\Theta(N)$ & --- & \optcell $\Theta(N)$ & \optcell $\Theta(N)$ \\
\quad Lin et al.~\cite{LWC} & Non-LDPC & \optcell $\Theta(N)$ & \optcell $\Theta(N)$ & --- & \optcell $\Theta(N)$ & \optcell $\Theta(N)$ \\
\quad Meiburg~\cite{Mei}, CSS & Non-LDPC & \optcell $\Theta(N)$ & \optcell $\Theta(N)$ & --- & \optcell $\Theta(N)$ & \optcell $\Theta(N)$ \\
\quad Wu et al.~\cite{WLC} & Non-LDPC & \optcell $\Theta(N)$ & \optcell $\Theta(N)$ & --- & \optcell $\Theta(N)$ & \optcell $\Theta(N)$ \\
\addlinespace[4pt]
\workgroup{Constant-rate codes with sparse checks}
\quad Meiburg~\cite{Mei}, subsystem\tabmark{e} & Projectors & \optcell $\Theta(N)$ & $\Omega(\sqrt N)$ & --- & \optcell $\Theta(N)$ & \optcell $\Theta(N)$ \\
\midrule
\textbf{This work} (Theorem~\ref{thm:main}) & \optcell LDPC & \optcell $\Theta(N)$ & \optcell $\Theta(N)$ & \optcell $\Theta(1)$ & \optcell $\Theta(N)$ & \optcell $\Theta(N)$ \\
\bottomrule
\end{tabular*}
\par\smallskip
\begin{minipage}{\linewidth}
\footnotesize\raggedright
\tabnote{a}{A Clifford correction is allowed.\quad\tabmark{b}\,$H_2$ is binary entropy.\quad\tabmark{c}\,$c>0$ depends on the coding rate.}
\par
\end{minipage}
\end{table}
\endgroup

\subsection{Overview of the construction}

In a binary CSS code defined by a cochain complex ${C^1 \xrightarrow{\delta_1} C^2 \xrightarrow{\delta_2} C^3}$, physical computational basis states $\ket{y}$ are indexed by cochains $y \in C^2$, while logical computational basis states $\ket{[y]}$ are uniform superpositions over all representatives of a cohomology class $[y] \in H^2$. Consequently, any function $\Phi : C^2 \to \mathbb{Z}/2^\ell$ whose value on cocycles depends only on the cohomology class $[y]$ defines a diagonal unitary
\begin{align}
  U_\Phi \ket{y} \;=\; \exp\bigl(2\pi i\,\Phi(y)/2^\ell\bigr)\,\ket{y}
\end{align}
that preserves the code space and acts logically as $\ket{[y]} \mapsto \exp\bigl(2\pi i\,\Phi([y])/2^\ell\bigr)\,\ket{[y]}$. When $\Phi$ is sparse, i.e., each term depends on $O(1)$ bits and each bit appears in $O(1)$ terms, $U_\Phi$ implements a constant-depth logical phase gate, which can be implemented via bounded-overhead parity checks as a strictly transversal single-qubit gate.

Earlier realizations of addressable $\mathrm{C}^{r-1}Z$ gates~\cite{CCZ} rely on $\mathbb{Z}/2$-valued cup products, which only produce $\pm 1$ phases. To realize higher-level phase gates $R_\ell$ ($\ell \ge 2$) on a binary CSS code, one needs finer $\mathbb{Z}/2^\ell$-valued cohomology invariants defined on mod-$2$ cohomology classes.

This exact need for finer invariants has a classic precedent in algebraic topology. On a non-orientable manifold $M$, the lack of an integral orientation forces one to work with mod-$2$ cohomology, yet reducing modulo $2$ erases nonlinear information. For instance, the squaring map $a\mapsto a^2$ becomes linear since $(a+b)^2 = a^2 + b^2 \pmod{2}$. To recover this lost topological information, Pontryagin introduced a finer $\mathbb{Z}/4$-valued invariant, the \emph{Pontryagin square} $\mathfrak{P} : H^{2r}(M;\mathbb{Z}/2) \to H^{4r}(M;\mathbb{Z}/4)$, given at the cochain level by
\begin{align}
  \mathfrak{P}(x) \;=\; \widetilde{x} \smile \widetilde{x} + \widetilde{x} \smile_1 \delta\widetilde{x} \pmod{4},
\end{align}
where $\widetilde{x} \in C^{2r}(M;\mathbb{Z})$ is any integral cochain lifting $x$ (for instance, viewing each $\{0,1\}$ entry of $x$ as an integer $0$ or $1$). Since $\delta\widetilde{x}$ vanishes only modulo $2$ rather than over $\mathbb{Z}$, the naive cup square $\widetilde{x} \smile \widetilde{x} \pmod{4}$ fails to be a cocycle, and Steenrod's $\smile_1$ correction restores both the cocycle condition and independence of the chosen lift and representative. Unlike the mod-$2$ cup square, $\mathfrak{P}$ is genuinely quadratic, satisfying $\mathfrak{P}(x+y) = \mathfrak{P}(x) + \mathfrak{P}(y) + 2\,x \smile y \pmod{4}$, and captures modulo-$4$ self-intersection. Iterating this operation $\ell - 1$ times yields a map $\mathfrak{P}^{\ell-1} : H^2(M;\mathbb{Z}/2) \to H^{2^\ell}(M;\mathbb{Z}/2^\ell)$ whose leading term on closed lifts is the $2^{\ell-1}$-fold self-intersection $\widetilde{x}^{2^{\ell-1}} \pmod{2^\ell}$. On manifold-based topological codes, pairing these higher Pontryagin operations with the fundamental class of $M$ already yields transversal logical $S$, $T$, and higher $R_\ell$ phase gates~\cite{BHK24,HKZ24,KZH26,CG2}.

Bringing this Pontryagin self-intersection mechanism from manifolds into asymptotically good quantum LDPC and locally testable codes is the core challenge of the paper. Unlike a closed manifold, a good qLTC is built from a cellular sheaf of local codes over a characteristic-$2$ field on a high-dimensional expander, an object engineered for global spectral and local coboundary expansion, with neither an integral orientation nor a ready-made odd self-intersection. Rather than trying to force a high-dimensional expander to mimic the topology of a manifold, we borrow an idea from Kaluza--Klein compactification: place the topology inside a small compact internal space $F$ and keep the expansion on a macroscopic base, combining the two in the diagram
\[
\begin{tikzcd}[column sep=large,row sep=normal]
  & & X_{\mathfrak{p}} = B_{\mathfrak{p}} \times_{I^{2^\ell}} F \arrow[dl, "p_B"'] \arrow[dr, "p_F"] & & \\
  B_0 & B_{\mathfrak{p}} \arrow[l, "\pi_{\mathfrak{p}}"'] \arrow[dr, "\tau_B"'] & & F \arrow[dl, "\tau_F"] \arrow[r, "\phi"] & \CP \\
  & & I^{2^\ell} & &
\end{tikzcd}
\]
which unfolds from right to left across three stages.

\paragraph{Internal topology (Section~\ref{sec:fiber}).}
The simplest space with an odd $2^{\ell-1}$-fold self-intersection is complex projective space $\CP$, where the hyperplane class $c_1\bigl(\mathcal{O}_{\CP}(1)\bigr) \in H^2(\CP;\mathbb{Z})$ has $2^{\ell-1}$-fold self-intersection $1$. To couple this geometry with a $2^\ell$-dimensional cubical expander, we discretize $\CP$ into a constant-size $2^\ell$-dimensional cubical complex $F$ equipped with a map $\phi : F \to \CP$ that induces an injection of cohomology rings $\phi^* : H^*(\CP;\mathbb{Z}/2^\ell) \hookrightarrow H^*(F;\mathbb{Z}/2^\ell)$, preserving the unit self-intersection modulo $2^\ell$ while keeping all check weights bounded when $F$ is attached to the base.

\paragraph{Coupling two line bundles to build an $R_\ell$ seed (Section~\ref{sec:base}).}
Fix a finite $2^\ell$-dimensional arithmetic quotient $B_0$ of a product of Bruhat--Tits trees. Since $B_0$ and $F$ are both $2^\ell$-dimensional cubical complexes mapped to the standard cube $I^{2^\ell}$, we attach $F$ as an internal fiber over $B_0$ by pairing cells of matching coordinate types into the fiber product $X_0 = B_0 \times_{I^{2^\ell}} F$. Unlike a Cartesian product, this synchronized pairing preserves sparsity and keeps the dimension equal to $2^\ell$, with canonical projections to both $B_0$ and $F$. Over $B_0$, an arithmetic line bundle $\mathcal{L}_{B_0}(1)$ over a characteristic-$2$ finite field $\mathbb{E}$, arising from $\SL_2$ spin representations, supplies local coboundary expansion. Extending it across the fiber gives a sheaf $\mathcal{L}_{X_0}(1)$ on $X_0$ equipped with tensor powers $\mathcal{L}_{X_0}(d)$, which provides the multiplicative structure needed to form cup products of cochains. Just as $\mathfrak{P}^{\ell-1}$ on $\mathbb{Z}/2$-cocycles lifts coefficients from $\mathbb{Z}/2$ to $\mathbb{Z}/2^\ell$ to track binary carries, lifting $\mathbb{E}$ to its characteristic-$2^\ell$ Witt ring $W_\ell(\mathbb{E})$ turns tensor-power multiplication into a cohomology operation
\begin{align}
  \mathfrak{P}^{\ell-1} : H^2\bigl(X_0, \mathcal{L}_{X_0}(1)\bigr) \longrightarrow H^{2^\ell}\bigl(X_0, W_\ell\mathcal{L}_{X_0}(2^{\ell-1})\bigr).
\end{align}

A Kaluza--Klein separation of variables explains how the odd self-intersection on $F$ survives the passage to $X_0$.
The zero-mode embedding sends a global section $\varphi$ on $B_0$ to a degree-$0$ section $s=\iota_0(\varphi)$ on $X_0$ that is constant along the fiber.
We form the cup product $p_F^*\omega_F \smile s$, where $\omega_F$ is an integral cocycle representing the hyperplane class $\phi^*c_1\bigl(\mathcal{O}_{\CP}(1)\bigr)$ on $F$.
Replacing $s$ by its Teichm\"uller lift $\widehat{s}$ gives a closed Witt lift of the product, so applying $\mathfrak{P}^{\ell-1}$ amounts to taking the $2^{\ell-1}$-fold cup power of that lift.
The hyperplane class contributes its self-intersection $1 \pmod{2^\ell}$ on the distinguished top cycle $[F]$, while the degree-$0$ section contributes only the pointwise power $\widehat{s}^{2^{\ell-1}}$.
For a suitable choice of $\varphi$, the remaining integral over $B_0$ is a unit in $W_\ell(\mathbb{E})$, so the iterated Pontryagin square has additive order $2^\ell$ and yields a single logical $R_\ell$ seed on $X_0$.

\paragraph{Expansion and linear amplification via congruence covers (Section~\ref{sec:amplification}).}
To pass from one seed on a fixed complex to an asymptotically good family with linearly many gates, we pull $X_0$ back along a growing tower of congruence covers $\pi_{\mathfrak{p}} : B_{\mathfrak{p}} \to B_0$, extending the amplification strategy of~\cite{CCZ} to modulo-$2^\ell$ cohomology. Since the covers $\{B_{\mathfrak{p}}\}$ are arithmetic quotients of the same product of Bruhat--Tits trees, they form a family of Ramanujan high-dimensional expanders with uniform global spectral expansion, while every local link, and hence local coboundary expansion, remains unchanged. This directly ensures linear distance and constant-soundness local testability.

At the same time, passing from the fixed base $B_0$ to the growing covers $B_{\mathfrak{p}}$ multiplies the supply of degree-$0$ sections linearly with the block length. Under the action of the deck group, the pushforward sheaf $\pi_{\mathfrak{p},*}\mathcal{O}_{B_{\mathfrak{p}}}$ splits into character eigenspaces spanning $\Theta(N)$ dimensions, and sampling global sections across these eigenspaces produces a $\Theta(N)$-dimensional algebra $A_{\mathfrak{p}}$ of degree-$0$ sections on $B_{\mathfrak{p}}$. Taking the cup product of each element of $A_{\mathfrak{p}}$ with the same internal hyperplane class on $F$ injects $\Theta(N)$ logical $2$-cocycles into $H^2\bigl(X_{\mathfrak{p}}, \mathcal{L}_{X_{\mathfrak{p}}}(1)\bigr)$. By the same Kaluza--Klein separation of variables, applying $\mathfrak{P}^{\ell-1}$ leaves all topological self-intersection inside $F$ and acts on $B_{\mathfrak{p}}$ simply by taking $2^{\ell-1}$-th powers in the modulo-$2^\ell$ Witt ring $W_\ell(A_{\mathfrak{p}})$. Using algebraic-geometry codes over $\mathbb{E}$ to construct a coordinatewise multiplicative decoder on $A_{\mathfrak{p}}$ and lifting it to $W_\ell(A_{\mathfrak{p}})$ splits these $2^{\ell-1}$\nobreakdash-th powers into $k_{R_\ell} = \Theta(N)$ decoupled coordinates. The corresponding logical classes are therefore linearly independent, yielding parallelizable and addressable $R_\ell$ gates and establishing constant rate for our $\llbracket N, \Theta(N), \Theta(N)\rrbracket$ qLTCs.

\paragraph{Physical correspondence with $p$-adic Chern--Simons theory (Section~\ref{sec:physics}).}
This algebraic construction admits a natural physical interpretation, which lies behind the terminology in our title. Just as compactifying an abelian Chern--Simons theory on a compact internal manifold integrates out internal intersection numbers to leave discrete topological phases on the macroscopic base, our construction realizes a non-Archimedean counterpart: the $p$-adic Bruhat--Tits quotients $B_{\mathfrak{p}}$ form the macroscopic spacetime, the modulo-$2^\ell$ iterated Pontryagin functional acts as a discrete Chern--Simons action, and integrating along the internal fiber $F$ induces the effective logical $R_\ell$ phase gates on the code.

\section{Preliminaries}\label{sec:prelim}

\subsection{Quantum CSS codes}
A binary \emph{CSS code} on $N$ physical qubits is specified by a $3$-term cochain complex over $\mathbb{F}_2$,
\begin{align}
  C^1 \xrightarrow{\;\delta_1\;} C^2 \xrightarrow{\;\delta_2\;} C^3,
  \qquad \delta_2 \circ \delta_1 = 0,
\end{align}
with $C^2 \cong \mathbb{F}_2^N$, parity-check matrices $H_Z \coloneqq \delta_2$ and $H_X \coloneqq \delta_1^{\top}$, cocycles $\mathcal{Z} \coloneqq \ker \delta_2$, and coboundaries $\mathcal{B} \coloneqq \im \delta_1 \subseteq \mathcal{Z}$. The code space is spanned by the logical computational basis states
\begin{align}
  \ket{[y]}_L \;\coloneqq\; \lvert\mathcal{B}\rvert^{-1/2} \sum_{v \in \mathcal{B}} \ket{y + v},
  \qquad [y] \in H^2 \coloneqq \mathcal{Z}/\mathcal{B},
\end{align}
encoding $k = \dim_{\mathbb{F}_2} H^2$ logical qubits. Writing $|u|$ for Hamming weight, the two distances are
\begin{align}
  d_X \;=\; \min_{u \in \mathcal{Z}\setminus\mathcal{B}} |u|,
  \qquad
  d_Z \;=\; \min_{u \in \ker\delta_1^{\top}\setminus\im\delta_2^{\top}} |u|,
\end{align}
and the code distance is $d = \min\{d_X, d_Z\}$. A family of CSS codes is \emph{LDPC} if all rows and columns of $H_X$ and $H_Z$ have $O(1)$ weight, and \emph{asymptotically good} if $k = \Theta(N)$ and $d = \Theta(N)$. Writing $\{\Pi_i\}$ for the $m_X + m_Z$ check projectors and $D_{\mathcal{C}}$ for the distance operator measuring the minimum Pauli weight required to reach the code space, a CSS code is a \emph{quantum locally testable code (qLTC)} with soundness $\rho$ if $\frac{1}{m_X + m_Z}\sum_i (I - \Pi_i) \succeq \frac{\rho}{N}\, D_{\mathcal{C}}$~\cite{AharonovEldar2015QLTC}.

A function $\Phi : C^2 \to \mathbb{Z}/2^\ell$ is a \emph{cohomology invariant} if $\Phi(y + v) = \Phi(y)$ for all $y \in \mathcal{Z}$ and $v \in \mathcal{B}$~\cite{CG1,LSWLL}. The diagonal unitary $U_\Phi\ket{y} = \exp\bigl(2\pi i\,\Phi(y)/2^\ell\bigr)\,\ket{y}$ then preserves the code space and acts logically as $\ket{[y]}_L \mapsto \exp\bigl(2\pi i\,\Phi([y])/2^\ell\bigr)\,\ket{[y]}_L$. A subset of $k_{R_\ell}$ logical qubits supports \emph{parallelizable and addressable} transversal logical $R_\ell$ gates if for every phase mask $\mathbf{m} = (m_1,\dots,m_{k_{R_\ell}}) \in (\mathbb{Z}/2^\ell)^{k_{R_\ell}}$, the logical gate $\bigotimes_{j=1}^{k_{R_\ell}} R_\ell^{m_j}$ on those $k_{R_\ell}$ logical qubits (with the complementary logical qubits fixed in $\ket{0}$) is realized by a single layer of physical single-qubit diagonal gates on one fixed encoding.

\subsection{Cubical complexes, cellular sheaves, and cup products}\label{subsec:cubical}
Let $I = [0,1]$ be the unit interval with endpoints $0,1$ and oriented $1$-cell $*$. The $i$-dimensional faces ($i$-cells, or $i$-cubes) of the standard $2^\ell$-cube $I^{2^\ell}$ are indexed by \emph{types} in $\{0,1,*\}^{2^\ell}$ with exactly $i$ entries equal to $*$, marking the \emph{active axes} along which the coordinate varies over $[0,1]$ while the remaining coordinates are fixed at $0$ or $1$. A \emph{$2^\ell$-dimensional cubical complex} $X$ is a topological space with a cell decomposition obtained by gluing copies of standard cubes $I^i$ for $0 \le i \le 2^\ell$ along faces, and we write $X(i)$ for its set of $i$-cells. A \emph{type map} on $X$ is a cubical map $\tau_X : X \to I^{2^\ell}$ whose restriction to every closed $i$-cell $\sigma \in X(i)$ is a cubical isomorphism onto an $i$-cell $\tau_X(\sigma)$ of $I^{2^\ell}$, and a complex equipped with such a map is a \emph{typed cubical complex}. Every $i$-cell $\sigma \in X(i)$ is canonically oriented by the increasing order of its $i$ active axes in $\{1,\dots,2^\ell\}$.

A \emph{cellular sheaf} $\mathcal{F}$ on $X$ assigns an abelian group $\mathcal{F}_\sigma$ to each cell $\sigma$ (its stalk in the Alexandrov topology on the face poset) and a restriction homomorphism $\mathcal{F}_{\sigma,\sigma'} : \mathcal{F}_\sigma \to \mathcal{F}_{\sigma'}$ to each face inclusion $\sigma \subseteq \sigma'$, satisfying $\mathcal{F}_{\sigma,\sigma} = \id_{\mathcal{F}_\sigma}$ and $\mathcal{F}_{\sigma',\sigma''} \circ \mathcal{F}_{\sigma,\sigma'} = \mathcal{F}_{\sigma,\sigma''}$ whenever $\sigma \subseteq \sigma' \subseteq \sigma''$. Its cochain groups are $C^i(X, \mathcal{F}) \coloneqq \prod_{\sigma \in X(i)} \mathcal{F}_\sigma$, with coboundary maps $\delta^i : C^i(X, \mathcal{F}) \to C^{i+1}(X, \mathcal{F})$ (often written simply $\delta$) defined for $z \in C^i(X, \mathcal{F})$ and $\sigma \in X(i+1)$ by
\begin{align}
  (\delta^i z)(\sigma) \;\coloneqq\; \sum_{j=1}^{i+1} (-1)^{j-1}\bigl(\mathcal{F}_{\sigma_j^+,\sigma}z(\sigma_j^+) - \mathcal{F}_{\sigma_j^-,\sigma}z(\sigma_j^-)\bigr),
\end{align}
where $\sigma_j^+$ and $\sigma_j^-$ are obtained from $\sigma$ by specializing its $j$-th active axis to $1$ and $0$, respectively. Reversing the order of specializing two distinct axes introduces opposite signs, so $\delta^{i+1}\circ\delta^i = 0$. Write $Z^i(X,\mathcal{F}) \coloneqq \ker\delta^i$, $B^i(X,\mathcal{F}) \coloneqq \im\delta^{i-1}$, and $H^i(X,\mathcal{F}) \coloneqq Z^i(X,\mathcal{F})/B^i(X,\mathcal{F})$. Throughout the paper we fix a finite base field $\mathbb{E}$ of characteristic $2$, and define the \emph{structure sheaf} $\mathcal{O}_X$ on $X$ to be the constant sheaf with $(\mathcal{O}_X)_\sigma = \mathbb{E}$ for every cell $\sigma$ of $X$ and identity restriction maps.

If $q : X \to Y$ is a \emph{type-preserving} cubical map between typed cubical complexes, meaning $\tau_Y \circ q = \tau_X$, the \emph{cellular pushforward} $q_*\mathcal{F}$ on $Y$ is defined on stalks by
\begin{align}
  (q_*\mathcal{F})_\eta \;\coloneqq\; \prod_{q(\sigma)=\eta} \mathcal{F}_\sigma,
\end{align}
with restriction along $\eta \subseteq \eta'$ acting on each component over $\sigma' \in q^{-1}(\eta')$ via $\mathcal{F}_{\sigma,\sigma'}$ from the unique face $\sigma \subseteq \sigma'$ of type $\tau_Y(\eta)$. Regrouping factors yields a canonical isomorphism of cochain complexes
\begin{equation}\label{eq:pushforward-iso}
  C^\bdot(Y, q_*\mathcal{F}) \;\xrightarrow{\;\sim\;}\; C^\bdot(X, \mathcal{F}).
\end{equation}

Suppose now that a sequence of sheaves $\{\mathcal{F}(d)\}_{d \ge 0}$ carries a bilinear, commutative, associative multiplication $\mathcal{F}(d_1)_\sigma \times \mathcal{F}(d_2)_\sigma \to \mathcal{F}(d_1+d_2)_\sigma$ compatible with restrictions:
\begin{align}
  \mathcal{F}(d_1+d_2)_{\sigma,\sigma'}(x \cdot y)
  \;=\;
  \mathcal{F}(d_1)_{\sigma,\sigma'}(x) \cdot \mathcal{F}(d_2)_{\sigma,\sigma'}(y),
  \qquad \sigma \subseteq \sigma',\; x \in \mathcal{F}(d_1)_\sigma,\; y \in \mathcal{F}(d_2)_\sigma.
\end{align}

Now we define the cubical cup product $\smile$ and Steenrod's cup-$1$ product $\smile_1$~\cite{Chen_2023}. Let $C_\bdot(I;\mathbb{Z})$ be the integer cellular chain complex of the interval $I$, with basis $v_0, v_1 \in C_0(I;\mathbb{Z})$ and $e \in C_1(I;\mathbb{Z})$ and boundary map $\partial : C_1(I;\mathbb{Z}) \to C_0(I;\mathbb{Z})$ given by $\partial e = v_1 - v_0$. Define the diagonal chain map $\Delta_I : C_\bdot(I;\mathbb{Z}) \to C_\bdot(I;\mathbb{Z})^{\otimes 2}$ and chain homotopy $K_I : C_\bdot(I;\mathbb{Z}) \to C_\bdot(I;\mathbb{Z})^{\otimes 2}$ by
\begin{align}
  \Delta_I v_i = v_i \otimes v_i, \quad
  \Delta_I e = v_0 \otimes e + e \otimes v_1, \quad
  K_I v_i = 0, \quad
  K_I e = e \otimes e
  \qquad (i \in \{0,1\}).
\end{align}
Let $\tau : C_\bdot(I;\mathbb{Z})^{\otimes 2} \to C_\bdot(I;\mathbb{Z})^{\otimes 2}$ be the graded flip $\tau(x \otimes y) = (-1)^{|x||y|} y \otimes x$. One checks directly on $v_0, v_1, e$ that $\partial K_I + K_I\partial = (\tau - 1)\Delta_I$. On a $k$-cube $I^k$ with $C_\bdot(I^k;\mathbb{Z}) = C_\bdot(I;\mathbb{Z})^{\otimes k}$, define the chain map $\Delta : C_\bdot(I^k;\mathbb{Z}) \to C_\bdot(I^k;\mathbb{Z})^{\otimes 2}$ and chain homotopy $K : C_\bdot(I^k;\mathbb{Z}) \to C_\bdot(I^k;\mathbb{Z})^{\otimes 2}$ by
\begin{align}
  \Delta \;\coloneqq\; \Delta_I^{\otimes k},
  \qquad
  K \;\coloneqq\; \sum_{i=1}^k (\tau\Delta_I)^{\otimes(i-1)} \otimes K_I \otimes \Delta_I^{\otimes(k-i)},
\end{align}
acting on tensor products and reordering left tensor factors before right factors according to the Koszul sign rule. Telescoping gives $\partial K + K\partial = (\tau - 1)\Delta$, where $\tau : C_\bdot(I^k;\mathbb{Z})^{\otimes 2} \to C_\bdot(I^k;\mathbb{Z})^{\otimes 2}$ is the graded flip.

For any $k$-cell $\sigma \in X(k)$, identifying $\sigma$ with $I^k$ via the increasing order of its active axes transfers $\Delta$ and $K$ to faces of $\sigma$. Write
\begin{align}
  \Delta(\sigma) \;=\; \sum_{\sigma_1,\sigma_2 \subseteq \sigma} c_\Delta(\sigma;\sigma_1,\sigma_2)\,\sigma_1 \otimes \sigma_2,
  \qquad
  K(\sigma) \;=\; \sum_{\sigma_1,\sigma_2 \subseteq \sigma} c_K(\sigma;\sigma_1,\sigma_2)\,\sigma_1 \otimes \sigma_2,
\end{align}
with coefficients in $\{0,\pm 1\}$. The cup product
\begin{align}
  \smile \;:\; C^i(X,\mathcal{F}(d_1)) \times C^j(X,\mathcal{F}(d_2)) \longrightarrow C^{i+j}(X,\mathcal{F}(d_1+d_2))
\end{align}
is defined for $\alpha \in C^i(X,\mathcal{F}(d_1))$, $\beta \in C^j(X,\mathcal{F}(d_2))$, and $\sigma \in X(i+j)$ by
\begin{align}
  (\alpha \smile \beta)(\sigma)
  \;\coloneqq\;
  \sum_{\substack{\sigma_1,\sigma_2 \subseteq \sigma \\ \dim\sigma_1=i,\;\dim\sigma_2=j}}
  c_\Delta(\sigma;\sigma_1,\sigma_2)\,\mathcal{F}(d_1)_{\sigma_1,\sigma}\bigl(\alpha(\sigma_1)\bigr) \cdot \mathcal{F}(d_2)_{\sigma_2,\sigma}\bigl(\beta(\sigma_2)\bigr)
\end{align}
(also written simply $\alpha\beta$), and Steenrod's cup-$1$ product
\begin{align}
  \smile_1 \;:\; C^i(X,\mathcal{F}(d_1)) \times C^j(X,\mathcal{F}(d_2)) \longrightarrow C^{i+j-1}(X,\mathcal{F}(d_1+d_2))
\end{align}
is defined on $\sigma \in X(i+j-1)$ by
\begin{align}
  (\alpha \smile_1 \beta)(\sigma)
  \;\coloneqq\;
  \sum_{\substack{\sigma_1,\sigma_2 \subseteq \sigma \\ \dim\sigma_1=i,\;\dim\sigma_2=j}}
  c_K(\sigma;\sigma_1,\sigma_2)\,\mathcal{F}(d_1)_{\sigma_1,\sigma}\bigl(\alpha(\sigma_1)\bigr) \cdot \mathcal{F}(d_2)_{\sigma_2,\sigma}\bigl(\beta(\sigma_2)\bigr).
\end{align}
Coassociativity of $\Delta$ makes the cup product strictly associative, and the chain identities for $\Delta$ and $K$ dualize to
\begin{gather}
  \delta(\alpha \smile \beta) \;=\; \delta\alpha \smile \beta + (-1)^i \alpha \smile \delta\beta, \label{eq:cup-leibniz}\\
  \delta(\alpha \smile_1 \beta) \;=\; (-1)^{ij} \beta \smile \alpha - \alpha \smile \beta - \delta\alpha \smile_1 \beta - (-1)^i \alpha \smile_1 \delta\beta. \label{eq:cup1}
\end{gather}
Since these operations are evaluated cube by cube using only face types, the pushforward isomorphism \eqref{eq:pushforward-iso} preserves both $\smile$ and $\smile_1$.

\subsection{Witt lifting}\label{subsec:witt}
For a prime $p$, a commutative ring $R$ of characteristic $p$, and an integer $s \ge 1$, there is a functorial construction $W_s$, called \emph{Witt lifting}, that lifts $R$ to a commutative ring $W_s(R)$ of characteristic $p^s$, the ring of length-$s$ Witt vectors over $R$, generalizing the lift of $\mathbb{Z}/p$ to $\mathbb{Z}/p^s$. As a set, $W_s(R) = R^s$. Its addition and multiplication are given by universal integer polynomials uniquely determined by requiring the \emph{ghost map} $w = (w_0,\dots,w_{s-1})$ with components
\begin{align}
  w_i(x_0,\dots,x_{s-1}) \;\coloneqq\; \sum_{j=0}^i p^j x_j^{p^{i-j}}, \qquad 0 \le i < s,
\end{align}
to be a ring homomorphism to componentwise operations for every commutative ring; these universal polynomials are then evaluated in $R$.

We use four standard maps associated with $W_s(R)$:
\[
\begin{alignedat}{3}
  &\text{\emph{Teichm\"uller lift}:} &\qquad R &\longrightarrow W_s(R), &\qquad a &\longmapsto \widehat{a} \coloneqq (a,0,\dots,0), \\[3pt]
  &\text{\emph{Verschiebung map}:} &\qquad V : W_s(R) &\longrightarrow W_s(R), &\qquad (z_0,\dots,z_{s-1}) &\longmapsto (0,z_0,\dots,z_{s-2}), \\[3pt]
  &\text{\emph{Frobenius map}:} &\qquad \Fr : W_s(R) &\longrightarrow W_s(R), &\qquad (z_0,\dots,z_{s-1}) &\longmapsto (z_0^p,\dots,z_{s-1}^p), \\[3pt]
  &\text{\emph{Truncation map}:} &\qquad \operatorname{pr}_{s-1} : W_s(R) &\longrightarrow W_{s-1}(R), &\qquad (z_0,\dots,z_{s-1}) &\longmapsto (z_0,\dots,z_{s-2}),
\end{alignedat}
\]
where the Teichm\"uller lift is multiplicative ($\widehat{ab} = \widehat{a}\,\widehat{b}$), $V$ is additive, $\Fr$ is a ring endomorphism, and for $s \ge 2$ the truncation map $\operatorname{pr}_{s-1}$ is a surjective ring homomorphism whose kernel $V^{s-1}W_s(R)$ satisfies $p\,V^{s-1}W_s(R) = 0$ and $\bigl(V^{s-1}W_s(R)\bigr)^2 = 0$. Moreover, for any $\lambda \in R$ we have the scaling law
\begin{align}
  \widehat{\lambda}\cdot(x_0, x_1, \dots, x_{s-1}) \;=\; (\lambda x_0,\, \lambda^p x_1,\, \dots,\, \lambda^{p^{s-1}} x_{s-1}).
\end{align}
Consequently, if $R = \bigoplus_{d \ge 0} R(d)$ is a graded ring, the subsets $W_s R(d) \coloneqq \{(x_0,\dots,x_{s-1}) \in W_s(R) : x_i \in R(p^i d)\}$ form additive subgroups of $W_s(R)$, and multiplication restricts to $W_s R(d_1) \times W_s R(d_2) \to W_s R(d_1+d_2)$. Applying this stalkwise to a multiplicative sequence of sheaves $\{\mathcal{F}(d)\}_{d \ge 0}$ whose stalks form graded commutative rings $R_\sigma = \bigoplus_{d \ge 0} \mathcal{F}(d)_\sigma$ of characteristic $p$ yields the \emph{Witt-lifted sheaves} $W_s\mathcal{F}(d)$, with stalks
\begin{align}
  \bigl(W_s\mathcal{F}(d)\bigr)_\sigma
  \;\coloneqq\;
  W_s R_\sigma(d)
  \;=\;
  \bigl\{(z_0,\dots,z_{s-1}) : z_i \in \mathcal{F}(p^i d)_\sigma,\; 0 \le i < s\bigr\}
\end{align}
and coordinatewise restriction maps. The sequence $\{W_s\mathcal{F}(d)\}_{d \ge 0}$ again carries a restriction-compatible multiplication, so the cup and cup-$1$ products of Section~\ref{subsec:cubical} apply directly.

\subsection{Spectral and product expansion}\label{subsec:blackbox}
Our distance and local-testability bounds in Section~\ref{sec:code} combine global spectral expansion of Ramanujan cubical complexes with local product expansion of Reed--Solomon codes.

Let $X$ be a finite typed cubical complex in which every cell extends in $n_i$ ways along each inactive axis $i \in \{1,\dots,2^\ell\}$. Fix a proper subset of active axes $J \subsetneq \{1,\dots,2^\ell\}$, a stepping direction $i \notin J$, and vertex types in $\{0,1\}$ on the remaining inactive axes. The associated \emph{parallel-face graph} along direction $i$ is the bipartite $n_i$-regular graph whose two vertex sides are the $J$-faces of $X$ with axis-$i$ type $0$ and $1$, joined by an edge for each $(J\cup\{i\})$-face containing both. Its bipartite random walk steps from a $J$-face across a uniformly random incident $(J\cup\{i\})$-face to the opposite parallel $J$-face, and has normalized transition operator with trivial singular value $1$. We call $X$ a \emph{Ramanujan cubical complex} if every connected component of every direction-$i$ parallel-face graph is an optimal spectral expander, meaning that all nontrivial singular values of its normalized random-walk operator are at most $2\sqrt{n_i - 1}/n_i$ (equivalently, every nontrivial adjacency eigenvalue $\mu \ne \pm n_i$ satisfies $|\mu| \le 2\sqrt{n_i - 1}$). Congruence quotients of products of Bruhat--Tits trees of degrees $n_i = q_i + 1$ form families of Ramanujan cubical complexes~\cite{JL2000,LSV,RSV,CHLT}, as detailed in Section~\ref{sec:base}.

For the local codes on vertex stars, let $A_i \subseteq \mathbb{E}^{\Omega_i}$ ($1 \le i \le m$) be scalar linear codes of lengths $n_i = |\Omega_i|$ over a finite field $\mathbb{E}$. For any nonempty subset $I \subseteq \{1,\dots,m\}$, identify each tensor $z \in \bigotimes_{i\in I}\mathbb{E}^{\Omega_i}$ with an array on the product grid $\prod_{i\in I}\Omega_i$, and let $|z|$ denote its Hamming weight (the number of nonzero entries). An \emph{axis-$i$ line} in $\prod_{i\in I}\Omega_i$ is obtained by fixing all coordinates $x_j$ ($j \in I\setminus\{i\}$) and letting $x_i$ vary over $\Omega_i$, containing $n_i$ grid points. Consider the \emph{dual tensor sum}
\begin{align}
  \mathcal{D}_I \;\coloneqq\; \sum_{i\in I} A_i \otimes \bigotimes_{j\in I\setminus\{i\}} \mathbb{E}^{\Omega_j},
\end{align}
whose elements are sums of arrays lying in $A_i$ along each axis-$i$ line. We say that $\{A_i\}$ has \emph{product expansion} with constant $\kappa > 0$ if every $z \in \mathcal{D}_I$ admits a decomposition $z = \sum_{i\in I} z_i$, with $z_i \in A_i \otimes \bigotimes_{j\in I\setminus\{i\}} \mathbb{E}^{\Omega_j}$, such that each $z_i$ is supported on a collection $\mathcal{P}_i$ of axis-$i$ lines satisfying
\begin{align}
  \sum_{i\in I} n_i |\mathcal{P}_i| \;\le\; \kappa^{-1} |z|.
\end{align}
Product expansion of local codes on vertex stars translates directly into local coboundary expansion on cubical complexes, as in~\cite{PK22,KP22} and the higher-dimensional extension~\cite{DLV}.

Recall that for a finite evaluation set $\Omega \subseteq \mathbb{E}$, the \emph{Reed--Solomon (RS) code} of degree $r$ is $\{(f(z))_{z\in\Omega} : f \in \mathbb{E}[t],\, \deg f \le r\} \subseteq \mathbb{E}^\Omega$~\cite{KP22,kalachev2023ProductExpansion,LLL}. For a chosen set of homogeneous representatives $(x_0,x_1) \in \mathbb{F}_q^2\setminus\{0\}$ of the points of $\mathbb{P}^1(\mathbb{F}_q)$, the \emph{projective Reed--Solomon (PRS) code} of degree $r$ is $\{(F(x_0,x_1)) : F \in \mathbb{E}[X_0,X_1]_{r}\} \subseteq \mathbb{E}^{\mathbb{P}^1(\mathbb{F}_q)}$, formed by evaluating homogeneous polynomials of degree $r$~\cite{GJ,BLN,CHLT,CCZ}. In our construction, the $q+1$ edges incident to a vertex along a Bruhat--Tits tree axis are parametrized by $\mathbb{P}^1(\mathbb{F}_q)$ with its natural $\SL_2(\mathbb{F}_q)$-action, and the space $\mathbb{E}[X_0,X_1]_{r} = H^0(\mathbb{P}^1, \mathcal{O}_{\mathbb{P}^1}(r)) \cong \operatorname{Sym}^{r}(\mathbb{E}^2)$ is the degree-$r$ symmetric-power representation of $\SL_2$, the characteristic-two analogue of the spin-$r/2$ representation. Under a M\"obius bijection between $\mathbb{P}^1(\mathbb{F}_q)$ and the norm-$1$ multiplicative subgroup $\Omega = \{z \in \mathbb{F}_{q^2} : z^{q+1} = 1\}$, these PRS codes identify up to nonzero coordinate scalings with ordinary Reed--Solomon codes on $\Omega$, for which we invoke the following quantitative theorem.

\begin{theorem}[Product expansion of Reed--Solomon codes~{\cite[Theorem~11.1.4]{GJ}}]\label{thm:ext-gj}
Let $q_1 < \cdots < q_{2^\ell}$ be powers of $2$ with ratio $q_{2^\ell}/q_1 \le K_0$, and let $\Omega_i = \{z \in \mathbb{F}_{q_i^2} : z^{q_i+1} = 1\}$. Let $\mathbb{E}$ be any finite field containing all $\mathbb{F}_{q_i^2}$. For any $\varepsilon \in (0,1/2)$, Reed--Solomon codes on $\Omega_i$ with relative dimensions in $[\varepsilon, 1-\varepsilon]$ have product expansion over all subtuples of directions (including independent dualizations, coordinate permutations, and nonzero coordinate scalings), and over any finite extension of $\mathbb{E}$, with a common constant $\kappa_* > 0$ satisfying $\kappa_*^{-1} \le C_0 (K_0 \varepsilon^{-1})^{c_0}$, where $C_0, c_0 > 0$ depend only on $\ell$.
\end{theorem}

\section{Self-intersection on the internal fiber}\label{sec:fiber}

In this section we construct the finite $2^\ell$-dimensional typed cubical complex $F$ carrying a unit self-intersection modulo $2^\ell$.

\subsection{Bott tower}
A complex line $L \subseteq \mathbb{C}^r$ is said to have \emph{finite phase} if it is spanned by a nonzero vector all of whose nonzero coordinates lie in $\mathbb{R}_{>0}\langle\zeta\rangle$, where $\zeta \coloneqq e^{2\pi\mathrm{i}/2^\ell}$.

\begin{definition}[Finite-phase Bott tower]\label{def:bott}
Let $\mathbf{e}_0,\dots,\mathbf{e}_{2^\ell}$ be the standard basis of $\mathbb{C}^{2^\ell+1}$, let $\mathbb{CP}^{2^\ell}$ be the complex projective space of $1$-dimensional subspaces (lines) of $\mathbb{C}^{2^\ell+1}$, and set $L_0 \coloneqq \mathbb{C}\mathbf{e}_0$. For $0 \le m \le 2^\ell$, define $F_m \subseteq (\mathbb{CP}^{2^\ell})^m$ to be the topological subspace of $m$-tuples $(L_1,\dots,L_m)$ of finite-phase lines satisfying
\begin{align}
  L_i \;\subseteq\; L_{i-1} \oplus \mathbb{C}\mathbf{e}_i
  \qquad (1 \le i \le m),
\end{align}
with $F_0 \coloneqq \{\ast\}$ and $F \coloneqq F_{2^\ell}$. Let $\mathcal{O}_{F_m}(-1) \coloneqq \bigl\{((L_1,\dots,L_m), v) \in F_m \times \mathbb{C}^{2^\ell+1} : v \in L_m\bigr\}$ be the tautological complex line bundle over $F_m$, equipped with the projection onto the first factor, and let $\mathcal{O}_{F_m}(1) \coloneqq \mathcal{O}_{F_m}(-1)^\vee$ be its dual line bundle.
\end{definition}

Forgetting the last line $(L_1,\dots,L_i) \mapsto (L_1,\dots,L_{i-1})$ at each stage assembles these spaces into a tower of fibrations
\begin{align}
  F = F_{2^\ell} \longrightarrow F_{2^\ell-1} \longrightarrow \cdots \longrightarrow F_i \longrightarrow F_{i-1} \longrightarrow \cdots \longrightarrow F_1 \longrightarrow F_0 = \{\ast\}.
\end{align}
Dropping the finite-phase condition in Definition~\ref{def:bott} recovers a smooth Bott tower of iterated $\mathbb{CP}^1$-bundles~\cite{GK94,Civan}, where the fiber of $F_i \to F_{i-1}$ over $(L_1,\dots,L_{i-1})$ is the full projective line $\mathbb{P}(L_{i-1}\oplus\mathbb{C}\mathbf{e}_i) \cong \mathbb{CP}^1$. Requiring $L_i$ to have finite phase restricts this $\mathbb{CP}^1$ fiber to $2^\ell$ meridians joining $L_{i-1}$ to $\mathbb{C}\mathbf{e}_i$: given a unit vector $v_{i-1} \in L_{i-1}$ whose nonzero coordinates lie in $\mathbb{R}_{>0}\langle\zeta\rangle$, every finite-phase line $L_i \subseteq L_{i-1}\oplus\mathbb{C}\mathbf{e}_i$ is spanned by a unit vector
\begin{equation}\label{eq:meridian}
  v_i \;=\; \sqrt{1 - t_i}\, v_{i-1} + \zeta^{a_i}\sqrt{t_i}\, \mathbf{e}_i,
  \qquad t_i \in [0,1], \quad a_i \in \mathbb{Z}/2^\ell.
\end{equation}
For a fixed meridian, replacing $v_{i-1}$ by $\zeta^g v_{i-1}$, where $g \in \mathbb{Z}/2^\ell$, changes its coordinate from $a_i$ to $a_i + g$, since
\begin{align}
  \sqrt{1 - t_i}\,\zeta^g v_{i-1} + \zeta^{a_i + g}\sqrt{t_i}\,\mathbf{e}_i
  \;=\; \zeta^g\bigl(\sqrt{1 - t_i}\,v_{i-1} + \zeta^{a_i}\sqrt{t_i}\,\mathbf{e}_i\bigr).
\end{align}

We compare $F$ with complex projective space $\CP$ via the projective map $\phi : F \to \CP$ defined by
\begin{equation}\label{eq:phi-map}
  \phi(L_1,\dots,L_{2^\ell})
  \;\coloneqq\;
  \bigl[z_0 + \zeta^{1/2} z_1 : z_2 + \zeta^{1/2} z_3 : \cdots : z_{2^\ell-2} + \zeta^{1/2} z_{2^\ell-1} : z_{2^\ell}\bigr],
\end{equation}
where $\zeta^{1/2} \coloneqq e^{\pi\mathrm{i}/2^\ell}$ and $(z_0,\dots,z_{2^\ell}) \in L_{2^\ell}\setminus\{0\}$. Since the ratio of any two nonzero coordinates of $(z_0,\dots,z_{2^\ell})$ lies in $\mathbb{R}_{>0}\langle\zeta\rangle$, its $2^\ell$-th power is positive real, whereas $(-\zeta^{1/2})^{2^\ell} = -1$. Hence no pair $z_{2i-2} + \zeta^{1/2} z_{2i-1}$ with $1 \le i \le 2^{\ell-1}$ can vanish unless $z_{2i-2} = z_{2i-1} = 0$. Therefore this linear projection is injective on every fiber $L_{2^\ell}$, giving a well-defined continuous map $\phi : F \to \CP$ that pulls back the tautological line bundle $\mathcal{O}_{\CP}(-1)$ to $\mathcal{O}_F(-1)$. Dualizing yields a canonical isomorphism
\begin{equation}\label{eq:phi-pullback}
  \phi^*\mathcal{O}_{\CP}(1) \;\cong\; \mathcal{O}_F(1),
\end{equation}
where $\mathcal{O}_{\CP}(1) \coloneqq \mathcal{O}_{\CP}(-1)^\vee$ is the hyperplane line bundle on $\CP$.

We now endow each space $F_m$ with the structure of a typed cubical complex. Let $K_{2^\ell,2^\ell}$ be the complete bipartite graph with type-$0$ left vertices $l_i \in \mathbb{Z}/2^\ell$ and type-$1$ right vertices $r_i \in \mathbb{Z}/2^\ell$, oriented from left to right. Setting $g_0 \coloneqq 0$, an element $g = (g_1,\dots,g_m) \in (\mathbb{Z}/2^\ell)^m$ acts on the vertices of $(K_{2^\ell,2^\ell})^m$ by
\begin{equation}\label{eq:bott-action}
  l_i \;\longmapsto\; l_i + g_i - g_{i-1},
  \qquad
  r_i \;\longmapsto\; r_i + g_i
  \qquad (1 \le i \le m).
\end{equation}
If $g_i$ is the first nonzero entry, both left and right vertices in factor $i$ move, so this cellular action is free and preserves left/right types. On the product $(K_{2^\ell,2^\ell})^m$, set $v_0 \coloneqq \mathbf{e}_0$ and define unit vectors inductively along each edge $(l_i, r_i)$ with coordinate $t_i \in [0,1]$ by
\begin{align}
  v_i \;\coloneqq\; \zeta^{l_i}\sqrt{1 - t_i}\,v_{i-1} + \zeta^{r_i}\sqrt{t_i}\,\mathbf{e}_i
  \qquad (1 \le i \le m).
\end{align}
At either endpoint $t_i \in \{0,1\}$ the unused vertex label drops out, so each $v_i$ is continuous globally on $(K_{2^\ell,2^\ell})^m$, and \eqref{eq:bott-action} gives $v_i(g\cdot x) = \zeta^{g_i} v_i(x)$ by induction. Sending $x$ to $(\mathbb{C} v_1(x),\dots,\mathbb{C} v_m(x))$ therefore identifies $F_m$ homeomorphically with the quotient cubical complex $(\mathbb{Z}/2^\ell)^m \backslash (K_{2^\ell,2^\ell})^m$. Its cellular cohomology $H^\bdot(F_m;R)$ coincides with its singular cohomology.

Sending left vertices to $0$ and right vertices to $1$ on each factor equips $F_m$ with a type map to $I^m$, denoted $\tau_F : F \to I^{2^\ell}$ when $m = 2^\ell$. Thus $F_m$ is a typed cubical complex with $(2^\ell)^k$ cells of each $k$-dimensional type and a unique vertex of each type in $\{0,1\}^m$. Every top cube of $(K_{2^\ell,2^\ell})^{2^\ell}$ is a product of edges $(l_i, r_i)$ for $1 \le i \le 2^\ell$, and the invariants
\begin{align}
  n_i \;\coloneqq\; r_i - l_i - r_{i-1} \;\in\; \mathbb{Z}/2^\ell,
\end{align}
where $r_0 \coloneqq 0$ and $1 \le i \le 2^\ell$, are preserved by \eqref{eq:bott-action} and uniquely label each top cube $\sigma^F_{\mathbf{n}} \in F(2^\ell)$ by $\mathbf{n} = (n_1,\dots,n_{2^\ell}) \in (\mathbb{Z}/2^\ell)^{2^\ell}$, with canonical lift $l_i = 0$ and $r_i = n_1 + \cdots + n_i$.

\subsection{First Chern class and self-intersection}
Recall that for a complex line bundle $\mathcal{L}$ over a cubical complex $Y$, its \emph{first Chern class} $c_1(\mathcal{L}) \in H^2(Y;\mathbb{Z})$ is represented cellularly by choosing a nowhere-vanishing section $s$ of $\mathcal{L}$ over the $1$-skeleton of $Y$. On each oriented $2$-cell $f \in Y(2)$, trivializing $\mathcal{L}|_f$ by a nowhere-vanishing section $v_f$ writes $s|_{\partial f} = u\,v_f|_{\partial f}$ for a map $u : \partial f \to \mathbb{C}^\times$. The winding number $\deg(u) \in \mathbb{Z}$ along the positively oriented boundary $\partial f$ defines a $2$-cocycle representing $c_1(\mathcal{L})$, independent of the choices of $s$ and $v_f$. This class is natural under pullback and satisfies $c_1(\mathcal{L}^\vee) = -c_1(\mathcal{L})$. In particular, suppose $\mathcal{L}$ is a flat $U(1)$-bundle equipped with a unit framing at the vertices whose phase changes by $e^{2\pi\mathrm{i}\alpha(e)}$ relative to a flat frame along each oriented edge $e$, where $\alpha \in C^1(Y;\mathbb{R})$ lifts the $1$-cocycle $e^{2\pi\mathrm{i}\alpha} \in Z^1(Y; U(1))$. Interpolating $s$ along $e$ by phase $e^{2\pi\mathrm{i} t\,\alpha(e)}$ yields winding number $(\delta^1\alpha)(f)$ on each $2$-cell $f$. Thus $c_1(\mathcal{L}) = [\delta^1\alpha]$ coincides with the image of $[e^{2\pi\mathrm{i}\alpha}] \in H^1(Y; U(1))$ under the connecting homomorphism $H^1(Y; U(1)) \to H^2(Y; \mathbb{Z})$ of the exponential exact sequence
\begin{align}
  0 \longrightarrow \mathbb{Z} \longrightarrow \mathbb{R} \xrightarrow{\;e^{2\pi\mathrm{i}(\cdot)}\;} U(1) \longrightarrow 1.
\end{align}

We now construct an explicit cellular $2$-cocycle representing $c_1\bigl(\mathcal{O}_{F_m}(1)\bigr)$ for each $1 \le m \le 2^\ell$. At any lifted vertex $x$ of $(K_{2^\ell,2^\ell})^m$, let $k$ be the largest axis at its right endpoint, or $k = 0$ if none, with $r_0 \coloneqq 0$. By this recursion, the unit vector $v_m(x)$ in $L_m$ is $\zeta^{\psi_m(x)}\mathbf{e}_k$, where $\psi_m(x) \coloneqq r_k + \sum_{i > k} l_i \in \mathbb{Z}/2^\ell$. Under the action \eqref{eq:bott-action}, this phase telescopes as $\psi_m(g\cdot x) = \psi_m(x) + g_m$. Hence, for every oriented edge $e \in F_m(1)$ lifted to an edge $x \to x'$ of $(K_{2^\ell,2^\ell})^m$, the phase difference $\theta_m(e) \coloneqq \psi_m(x') - \psi_m(x)$ is independent of the lift and defines a $1$-cocycle $\theta_m \in Z^1(F_m;\mathbb{Z}/2^\ell)$. Let $\widetilde{\theta}_m \in C^1(F_m;\mathbb{Z})$ be the integer lift taking values in $\{0,1,\dots,2^\ell-1\}$ on every edge $e \in F_m(1)$. Since $\delta^1\widetilde{\theta}_m \equiv \delta^1\theta_m = 0 \pmod{2^\ell}$, dividing by $2^\ell$ defines an integral $2$-cocycle
\begin{align}
  \omega_m \;\coloneqq\; \frac{1}{2^\ell}\,\delta^1\widetilde{\theta}_m \;\in\; Z^2(F_m;\mathbb{Z}),
  \qquad
  \omega_F \;\coloneqq\; \omega_{2^\ell} \;\in\; Z^2(F;\mathbb{Z}).
\end{align}

\begin{lemma}\label{lem:carry}
For every $2$-cell $f \in F_m(2)$ whose increasing coordinate path consists of edges $e_1, e_2$,
\begin{align}
  \omega_m(f) \;=\; \left\lfloor \frac{\widetilde{\theta}_m(e_1) + \widetilde{\theta}_m(e_2)}{2^\ell} \right\rfloor.
\end{align}
Moreover, $[\omega_m] = c_1\bigl(\mathcal{O}_{F_m}(1)\bigr) \in H^2(F_m;\mathbb{Z})$, and in particular $[\omega_F] = \phi^*c_1\bigl(\mathcal{O}_{\CP}(1)\bigr)$.
\end{lemma}
\begin{proof}
Let $f$ be active in directions $i < j$ and lift $f$ to $(K_{2^\ell,2^\ell})^m$. Along the increasing path, traversing axis $i$ and then axis $j$, the edge increments are $\widetilde{\theta}_m(e_1), \widetilde{\theta}_m(e_2) \in \{0,\dots,2^\ell-1\}$. Along the reverse path, traversing axis $j$ first places axis $j$ at its right endpoint, so the top edge $e_{\mathrm{top}}$ along axis $i < j$ leaves the largest right-endpoint index $k \ge j$ and all $l_{i'}$ for $i' > k$ unchanged, so $\theta_m(e_{\mathrm{top}}) = 0$ and $\widetilde{\theta}_m(e_{\mathrm{top}}) = 0$. Since $\theta_m$ is closed, the left edge $e_{\mathrm{left}}$ along axis $j$ satisfies $\theta_m(e_{\mathrm{left}}) = \theta_m(e_1) + \theta_m(e_2)$, hence $\widetilde{\theta}_m(e_{\mathrm{left}}) = \bigl(\widetilde{\theta}_m(e_1) + \widetilde{\theta}_m(e_2)\bigr) \bmod 2^\ell$. By the cubical coboundary of Section~\ref{subsec:cubical},
\begin{align}
  (\delta^1\widetilde{\theta}_m)(f)
  \;=\; \widetilde{\theta}_m(e_1) + \widetilde{\theta}_m(e_2) - \widetilde{\theta}_m(e_{\mathrm{left}}) - \widetilde{\theta}_m(e_{\mathrm{top}})
  \;=\; 2^\ell \left\lfloor \frac{\widetilde{\theta}_m(e_1) + \widetilde{\theta}_m(e_2)}{2^\ell} \right\rfloor,
\end{align}
giving the stated formula for $\omega_m(f)$.

For the Chern class identification, the equivariant unit section $v_m$ defined above trivializes the pullback of $\mathcal{O}_{F_m}(-1)$ globally over $(K_{2^\ell,2^\ell})^m$ and transforms under \eqref{eq:bott-action} by the locally constant factor $v_m(g\cdot x) = \zeta^{g_m} v_m(x)$, exhibiting $\mathcal{O}_{F_m}(-1)$ as a flat $U(1)$-bundle. At every lifted vertex $x_0$, the unique standard basis vector in the fiber is $\zeta^{-\psi_m(x_0)} v_m(x_0)$, so along each oriented edge $e$ its phase changes by $\zeta^{-\theta_m(e)} = e^{-2\pi\mathrm{i}\theta_m(e)/2^\ell}$ relative to the flat frame $v_m$. Choosing the real lift $\alpha = -\frac{1}{2^\ell}\widetilde{\theta}_m \in C^1(F_m;\mathbb{R})$, which corresponds to interpolating on the $1$-skeleton by the invariant section $\zeta^{-\psi_m(x_0)} e^{-2\pi\mathrm{i} t\,\widetilde{\theta}_m(e)/2^\ell}\,v_m(t)$, gives winding number $(\delta^1\alpha)(f) = -\omega_m(f)$ on each $2$-cell $f$. Hence $c_1\bigl(\mathcal{O}_{F_m}(-1)\bigr) = -[\omega_m]$, so $c_1\bigl(\mathcal{O}_{F_m}(1)\bigr) = [\omega_m]$, and \eqref{eq:phi-pullback} yields $[\omega_F] = \phi^*c_1\bigl(\mathcal{O}_{\CP}(1)\bigr)$.
\end{proof}

\begin{theorem}[Self-intersection on $F$]\label{thm:fiber-self}
The $2^\ell$-chain
\begin{equation}\label{eq:F-cycle}
  [F] \;\coloneqq\; \sum_{\mathbf{n} \in (\mathbb{Z}/2^\ell)^{2^\ell}} \left(\prod_{i=1}^{2^{\ell-1}} \bigl(\one_{n_{2i}=1} - \one_{n_{2i}=0}\bigr)\right) \sigma^F_{\mathbf{n}}
  \;\in\; C_{2^\ell}(F;\mathbb{Z}/2^\ell),
\end{equation}
is a cycle modulo $2^\ell$, defining a distinguished top-dimensional class $[F] \in Z_{2^\ell}(F;\mathbb{Z}/2^\ell) = H_{2^\ell}(F;\mathbb{Z}/2^\ell)$ whose pairing vanishes on coboundaries for every $2^\ell$-torsion coefficient group and satisfies
\begin{equation}\label{eq:fiber-self}
  \bigl\langle \omega_F^{2^{\ell-1}},\, [F]\bigr\rangle
  \;=\;
  \bigl\langle \phi^*c_1\bigl(\mathcal{O}_{\CP}(1)\bigr)^{2^{\ell-1}},\, [F]\bigr\rangle
  \;\equiv\; 1 \pmod{2^\ell}.
\end{equation}
In particular, $\phi^* : H^\bdot(\CP;\mathbb{Z}/2^\ell) \hookrightarrow H^\bdot(F;\mathbb{Z}/2^\ell)$ is an injective ring homomorphism.
\end{theorem}
\begin{proof}
For each even $m \ge 2$, let $\pi_m : F_m \to F_{m-2}$ be the projection forgetting $(L_{m-1}, L_m)$. The same non-cancellation argument as in \eqref{eq:phi-map} yields an injective morphism of complex vector bundles $\mathcal{O}_{F_m}(-1) \hookrightarrow \pi_m^*\mathcal{O}_{F_{m-2}}(-1) \oplus (F_m \times \mathbb{C})$ over $F_m$, given fiberwise by
\begin{align}
  v + z\mathbf{e}_{m-1} + w\mathbf{e}_m \;\longmapsto\; (v,\, z + \zeta^{1/2} w),
\end{align}
where $v \in L_{m-2}$ and $z, w \in \mathbb{C}$. The quotient line bundle has first Chern class $c_1\bigl(\pi_m^*\mathcal{O}_{F_{m-2}}(-1)\bigr) - c_1\bigl(\mathcal{O}_{F_m}(-1)\bigr)$. Since $c_2\bigl(\pi_m^*\mathcal{O}_{F_{m-2}}(-1) \oplus (F_m\times\mathbb{C})\bigr) = 0$, the Whitney sum formula for Chern classes gives the Bott relation
\begin{equation}\label{eq:bott-rel}
  c_1\bigl(\mathcal{O}_{F_m}(1)\bigr)^2
  \;=\;
  c_1\bigl(\mathcal{O}_{F_m}(1)\bigr) \smile \pi_m^* c_1\bigl(\mathcal{O}_{F_{m-2}}(1)\bigr)
  \;\in\; H^4(F_m;\mathbb{Z}).
\end{equation}

Fix a base point $y \in F_{m-2}$ and a unit vector $v \in L_{m-2}$ whose nonzero coordinates lie in $\mathbb{R}_{>0}\langle\zeta\rangle$. In the fiber $\pi_m^{-1}(y)$, parametrize the $2$-cells $f_{a,b}(v)$ for $a, b \in \mathbb{Z}/2^\ell$ by
\begin{align}
  v' \;=\; \sqrt{1 - t_1}\, v + \zeta^a\sqrt{t_1}\, \mathbf{e}_{m-1},
  \qquad
  v'' \;=\; \sqrt{1 - t_2}\, v' + \zeta^{a+b}\sqrt{t_2}\, \mathbf{e}_m,
\end{align}
with $t_1, t_2 \in [0,1]$, canonically oriented by the axis order $m-1 < m$. The four boundary edges at $t_1 = 0$, $t_1 = 1$, $t_2 = 0$, $t_2 = 1$ depend on $a + b$, $b$, $a$, $a$, respectively. Consider the cellular $2$-chain
\begin{align}
  W \;\coloneqq\; \sum_{a \in \mathbb{Z}/2^\ell} \bigl(f_{a,1}(v) - f_{a,0}(v)\bigr) \;\in\; C_2\bigl(\pi_m^{-1}(y);\,\mathbb{Z}/2^\ell\bigr).
\end{align}
The edges indexed by $a$ cancel for each fixed $a$. The edges indexed by $a + b$ cancel after reindexing $a \mapsto a - 1$ in the first sum. Each remaining edge occurs with coefficient $2^\ell$ or $-2^\ell$. Thus $\partial W = 0$ modulo $2^\ell$. Since $f_{a,b}(\zeta^g v) = f_{a-g,\,b}(v)$, the sum $W$ is independent of the choice of $v$.

Taking the product with $W$ defines a degree-$2$ chain map $C_\bdot(F_{m-2};\mathbb{Z}/2^\ell) \to C_{\bdot+2}(F_m;\mathbb{Z}/2^\ell)$ sending $\sigma \mapsto \sigma \times W$. Over a top cube of $F_{m-2}$ represented by its canonical lift with all $l_j = 0$, taking its last unit vector $v = v_{m-2}$ as the frame identifies the two new meridian exponents on a lifted top cube of $F_m$ as $a = r_{m-1} = r_{m-2} + n_{m-1}$ and $a + b = r_m = r_{m-1} + n_m$, so $b = n_m$. Consequently, multiplying by $W$ appends the factor $\one_{n_m=1} - \one_{n_m=0}$ to the cube coefficient. Starting from the point cycle $[F_0] \coloneqq 1 \in H_0(F_0;\mathbb{Z}/2^\ell)$ and iterating $[F_{2i}] \coloneqq [F_{2i-2}] \times W$ along the even-stage tower lifts this top-dimensional class inductively:
\[
\renewcommand{\arraystretch}{1.45}
\newcommand{\fixto}[1]{\xrightarrow{\makebox[2.2em]{$\scriptstyle #1$}}}
\newcommand{\fixmapsto}{\xmapsto{\makebox[2.2em]{}}}
\begin{array}{c@{\;}c@{\;}c@{\;}c@{\;}c@{\;}c@{\;}c@{\;}c@{\;}c}
  H_0(F_0;\mathbb{Z}/2^\ell)
    & \fixto{\times W}
    & H_2(F_2;\mathbb{Z}/2^\ell)
    & \fixto{\times W}
    & \cdots
    & \fixto{}
    & H_{2^\ell-2}(F_{2^\ell-2};\mathbb{Z}/2^\ell)
    & \fixto{\times W}
    & H_{2^\ell}(F_{2^\ell};\mathbb{Z}/2^\ell)\mathrlap{,} \\
  1 = [F_0]
    & \fixmapsto
    & W = [F_2]
    & \fixmapsto
    & \cdots
    & \fixmapsto
    & [F_{2^\ell-2}]
    & \fixmapsto
    & [F_{2^\ell}] = [F]\mathrlap{.}
\end{array}
\]
At the top stage, $[F_{2^\ell}]$ agrees with the $2^\ell$-chain $[F]$ of \eqref{eq:F-cycle}, proving that $\partial[F] = 0$ modulo $2^\ell$. Hence $[F] \in Z_{2^\ell}(F;\mathbb{Z}/2^\ell) = H_{2^\ell}(F;\mathbb{Z}/2^\ell)$ and pairing with $[F]$ vanishes on every coboundary valued in a $2^\ell$-torsion abelian group.

Dually, the pushforward $(\pi_m)_! : H^\bdot(F_m;\mathbb{Z}/2^\ell) \to H^{\bdot-2}(F_{m-2};\mathbb{Z}/2^\ell)$ satisfies the projection formula $(\pi_m)_!(\alpha \smile \pi_m^*\beta) = \bigl((\pi_m)_!\alpha\bigr) \smile \beta$, because axes $m-1, m$ sit at the end of the coordinate ordering, so the cubical diagonal $\Delta$ splits across $\pi_m$ and $\pi_m^*\beta$ vanishes on faces of positive fiber dimension. To evaluate the resulting degree-zero class $(\pi_m)_! c_1\bigl(\mathcal{O}_{F_m}(1)\bigr)$, work over a vertex of $F_{m-2}$ and choose $v = \mathbf{e}_k$, the standard unit vector on its last line (realized by a lift with $\psi_{m-2} = 0$). Along the increasing path of each fiber square $f_{a,b}(\mathbf{e}_k)$, the three vertices have phases $0$, $a$, and $a + b$, so the increments of $\widetilde{\theta}_m$ are the minimal nonnegative representatives of $a$ and $b$; Lemma~\ref{lem:carry} therefore gives
\begin{align}
  (\pi_m)_! c_1\bigl(\mathcal{O}_{F_m}(1)\bigr)
  \;=\; \sum_{a=0}^{2^\ell-1}\left(\left\lfloor\frac{a+1}{2^\ell}\right\rfloor - \left\lfloor\frac{a}{2^\ell}\right\rfloor\right)
  \;=\; 1 \pmod{2^\ell}.
\end{align}
Iterating \eqref{eq:bott-rel} expresses $c_1\bigl(\mathcal{O}_{F_{2i}}(1)\bigr)^i = c_1\bigl(\mathcal{O}_{F_{2i}}(1)\bigr) \smile \pi_{2i}^* c_1\bigl(\mathcal{O}_{F_{2i-2}}(1)\bigr)^{i-1}$ for every $1 \le i \le 2^{\ell-1}$, and applying $(\pi_{2i})_!$ via the projection formula yields $(\pi_{2i})_!\bigl(c_1(\mathcal{O}_{F_{2i}}(1))^i\bigr) = c_1\bigl(\mathcal{O}_{F_{2i-2}}(1)\bigr)^{i-1}$. Composing these Gysin fiber-integration maps down the even-stage tower gives
\[
\renewcommand{\arraystretch}{1.45}
\newcommand{\fixto}[1]{\xrightarrow{\makebox[2.2em]{$\scriptstyle #1$}}}
\newcommand{\fixmapsto}{\xmapsto{\makebox[2.2em]{}}}
\begin{array}{c@{\;}c@{\;}c@{\;}c@{\;}c@{\;}c@{\;}c@{\;}c@{\;}c}
  H^{2^\ell}(F_{2^\ell};\mathbb{Z}/2^\ell)
    & \fixto{(\pi_{2^\ell})_!}
    & H^{2^\ell-2}(F_{2^\ell-2};\mathbb{Z}/2^\ell)
    & \fixto{}
    & \cdots
    & \fixto{(\pi_4)_!}
    & H^2(F_2;\mathbb{Z}/2^\ell)
    & \fixto{(\pi_2)_!}
    & H^0(F_0;\mathbb{Z}/2^\ell)\mathrlap{,} \\
  c_1\bigl(\mathcal{O}_{F_{2^\ell}}(1)\bigr)^{2^{\ell-1}}
    & \fixmapsto
    & c_1\bigl(\mathcal{O}_{F_{2^\ell-2}}(1)\bigr)^{2^{\ell-1}-1}
    & \fixmapsto
    & \cdots
    & \fixmapsto
    & c_1\bigl(\mathcal{O}_{F_2}(1)\bigr)
    & \fixmapsto
    & 1\mathrlap{.}
\end{array}
\]
By duality, the composite fiber integral $(\pi_2)_!\circ\cdots\circ(\pi_{2^\ell})_!$ is precisely the pairing $\langle -,\, [F]\rangle$, establishing \eqref{eq:fiber-self}. Finally, $H^\bdot(\CP;\mathbb{Z}/2^\ell) \cong (\mathbb{Z}/2^\ell)[x]/(x^{2^{\ell-1}+1})$ with $x = c_1\bigl(\mathcal{O}_{\CP}(1)\bigr)$ in degree $2$. If $r\,\phi^*(x)^i = 0$ in $H^{2i}(F;\mathbb{Z}/2^\ell)$ for some $0 \le i \le 2^{\ell-1}$ and $r \in \mathbb{Z}/2^\ell$, cupping with $\phi^*(x)^{2^{\ell-1}-i}$ and pairing with $[F]$ yields $r \equiv 0 \pmod{2^\ell}$, proving that $\phi^*$ is injective.
\end{proof}

\section{Arithmetic base and seed phase gate}\label{sec:base}

In this section we construct the arithmetic expander base $B_{\mathfrak{p}}$, couple it to the internal fiber $F$ via the fiber product $X_{\mathfrak{p}} = B_{\mathfrak{p}} \times_{I^{2^\ell}} F$, and transfer the order-$2^\ell$ self-intersection of $F$ onto a seed phase gate on $X_0$.

\subsection{Ramanujan complex and spin line bundle}\label{subsec:arith-base}

Let $K = \mathbb{F}_2(x)$ be the function field of the projective line $\mathbb{P}^1_{\mathbb{F}_2}$, with closed points $0 = (x)$ and $\infty = (x^{-1})$, and fix $2^\ell$ pairwise distinct closed points $\mathfrak{p}_1,\dots,\mathfrak{p}_{2^\ell} \in \mathbb{P}^1_{\mathbb{F}_2}\setminus\{0,\infty\}$ of even degrees $m_i \coloneqq \deg \mathfrak{p}_i$, called the \emph{walking places}. Write $\mathbb{F}_{q_i} \coloneqq \mathbb{F}_2[x]/(\mathfrak{p}_i(x))$ for the residue field of size $q_i \coloneqq 2^{m_i}$, $\mathcal{O}_{\mathfrak{p}_i} \cong \mathbb{F}_{q_i}[[\mathfrak{p}_i]]$ and $K_{\mathfrak{p}_i} \cong \mathbb{F}_{q_i}((\mathfrak{p}_i))$ for the local completion at $\mathfrak{p}_i$, and $\mathcal{O}_S \coloneqq \mathbb{F}_2[x, x^{-1}, \mathfrak{p}_1^{-1}, \dots, \mathfrak{p}_{2^\ell}^{-1}]$ for the ring of functions regular away from $S \coloneqq \{0, \infty, \mathfrak{p}_1, \dots, \mathfrak{p}_{2^\ell}\}$.

For each $1 \le i \le 2^\ell$, the Bruhat--Tits tree $\mathcal{T}_i$ of $\PGL_2(K_{\mathfrak{p}_i})$ has vertices given by homothety classes $[L]$ of rank-$2$ $\mathcal{O}_{\mathfrak{p}_i}$-lattices $L = U\mathcal{O}_{\mathfrak{p}_i}^2 \subseteq K_{\mathfrak{p}_i}^2$, with an edge between $[L_0]$ and $[L_1]$ when representatives satisfy $\mathfrak{p}_i L_0 \subsetneq L_1 \subsetneq L_0$. Each $\mathcal{T}_i$ is $(q_i + 1)$-regular and bipartite by $\tau_i([L]) \coloneqq \ord_{\mathfrak{p}_i}(\det U) \bmod 2 \in \{0,1\}$, with incident directions at each vertex identified with $\mathbb{P}^1(\mathbb{F}_{q_i})$. Orienting every edge from type $0$ to type $1$ makes $\widetilde{B} \coloneqq \prod_{i=1}^{2^\ell} \mathcal{T}_i$ a typed $2^\ell$-dimensional cubical complex.

Let $\omega \in \mathbb{F}_4$ satisfy $\omega^2 + \omega + 1 = 0$, and let $a \mapsto \bar{a}$ be the $K$-automorphism of $\mathbb{F}_4(x)$ squaring constants and fixing $x$. Let $D \coloneqq \mathbb{F}_4(x) \oplus \mathbb{F}_4(x) J$, with $J^2 = x$ and $Ja = \bar{a}J$, be the quaternion division algebra over $K$ ramified precisely at $0$ and $\infty$, with reduced norm $\Nrd(a + bJ) = a\bar{a} + x b\bar{b}$ and $\mathcal{O}_S$-order $\mathcal{O}_{D,S} \coloneqq \mathcal{O}_S \oplus \mathcal{O}_S\omega \oplus \mathcal{O}_S J \oplus \mathcal{O}_S\omega J$. At every closed point $v \notin \{0,\infty\}$ of even degree, embedding $\mathbb{F}_4 \hookrightarrow K_v$ gives a local splitting $\iota_v : D \otimes_K K_v \xrightarrow{\sim} M_2(K_v)$ defined by
\begin{align}
  \iota_v(a + bJ) \;=\; \begin{pmatrix} a & b \\ x\bar{b} & \bar{a} \end{pmatrix}.
\end{align}

\begin{definition}[Arithmetic base]\label{def:arith-base}
Let $G_0 \coloneqq \{\gamma \in \mathcal{O}_{D,S}^\times : \Nrd(\gamma) = 1\}$, automatically integral at $0$ and $\infty$, and define the base lattice $\Gamma_0 \coloneqq \{\gamma = a + bJ \in G_0 : a(0) = a(\infty) = 1\}$ and quotient $B_0 \coloneqq \Gamma_0 \backslash \widetilde{B}$. For a growing closed point $\mathfrak{p} \in \mathbb{P}^1_{\mathbb{F}_2} \setminus S$ of even degree $\deg\mathfrak{p}$, put $q_{\mathfrak{p}} \coloneqq 2^{\deg\mathfrak{p}}$ and $\mathbb{F}_{\mathfrak{p}} \coloneqq \mathbb{F}_2[x]/(\mathfrak{p}(x))$. Reducing $\iota_{\mathfrak{p}}$ modulo $\mathfrak{p}$ gives a homomorphism $\rho_{\mathfrak{p}} : \Gamma_0 \twoheadrightarrow \SL_2(\mathbb{F}_{\mathfrak{p}})$, surjective by strong approximation~\cite{Prasad1977,CHLT}. Its congruence subgroup
\begin{align}
  \Gamma_{\mathfrak{p}} \;\coloneqq\; \rho_{\mathfrak{p}}^{-1}\!\left(\Stab_{\SL_2(\mathbb{F}_{\mathfrak{p}})}\!\begin{pmatrix}1\\0\end{pmatrix}\right)
\end{align}
defines, canonically up to isomorphism over $B_0$, the \emph{arithmetic base} $B_{\mathfrak{p}} \coloneqq \Gamma_{\mathfrak{p}} \backslash \widetilde{B}$ together with its covering map $\pi_{\mathfrak{p}} : B_{\mathfrak{p}} \to B_0$.
\end{definition}

We verify directly that $G_0$ acts transitively on all-zero vertices of $\widetilde{B}$ with standard-vertex stabilizer $\mathbb{F}_4^\times$, and that $\Gamma_0$ is torsion-free and acts freely on $\widetilde{B}$ preserving vertex types~\cite{RSV,CHLT}. Let $\mathcal{O}_D \coloneqq \mathbb{F}_4[x] \oplus \mathbb{F}_4[x]J \cong \mathbb{F}_4[J;\Fr]$ be the global $\mathbb{F}_2[x]$-order in $D$. For any all-zero vertex $([L_1], \dots, [L_{2^\ell}])$ with normalized lattices $L_i = U_i\mathcal{O}_{\mathfrak{p}_i}^2$ and $\det U_i \in \mathcal{O}_{\mathfrak{p}_i}^\times$, the local right ideals $U_i M_2(\mathcal{O}_{\mathfrak{p}_i})$ at the walking places and $\mathcal{O}_{D,v}$ at all other finite places define a global fractional right $\mathcal{O}_D$-ideal; clearing denominators at the walking places and using right-Euclideanity of the skew polynomial ring $\mathbb{F}_4[J;\Fr]$ yields a generator $\gamma \in D^\times$ whose reduced norm has valuation $0$ at every finite place, hence $\Nrd(\gamma) = 1$ and $\gamma \in G_0$ maps the standard all-zero vertex to $([L_1], \dots, [L_{2^\ell}])$. The stabilizer in $G_0$ of the standard vertex consists of elements of $\mathcal{O}_D$ of reduced norm $1$, namely $\mathbb{F}_4^\times$, and every vertex stabilizer in $G_0$ has bounded poles at the walking places and is integral elsewhere including $\infty$, hence is finite. Since $\Nrd(\gamma) = 1$ preserves lattice-determinant parity, $\Gamma_0$ preserves vertex types; moreover, at $0$ the condition $a(0) = 1$ embeds $\Gamma_0$ into $1 + J\mathbb{F}_4[[J;\Fr]]$, whose quotients modulo $J^s$ are finite $2$-groups, so any torsion element of $\Gamma_0$ has $2$-power order and must equal $1$ in the characteristic-$2$ division algebra $D$, whence $\Gamma_0$ acts freely on $\widetilde{B}$. Thus $B_0$ and $B_{\mathfrak{p}}$ are finite typed $2^\ell$-dimensional cubical complexes in the covering tower
\begin{align}
  \widetilde{B} = \prod_{i=1}^{2^\ell}\mathcal{T}_i
  \xrightarrow{\makebox[1.4em]{}}
  B_{\mathfrak{p}}
  \xrightarrow{\makebox[1.4em]{$\scriptstyle \pi_{\mathfrak{p}}$}}
  B_0
  \xrightarrow{\makebox[1.4em]{$\scriptstyle \tau_B$}}
  I^{2^\ell},
\end{align}
where $\pi_{\mathfrak{p}}$ has odd degree $q_{\mathfrak{p}}^2 - 1$, and $B_0$ has $[G_0 : \Gamma_0\mathbb{F}_4^\times]$ all-zero vertices, which divides $|(\mathbb{F}_4^\times)^2 / \mathbb{F}_4^\times| = 3$ and is therefore odd. For any $\gamma = a + bJ \in \Gamma_0 \setminus \{1\}$, the trace $\operatorname{tr}(\iota_{\mathfrak{p}}(\gamma)) = a + \bar{a} \in \mathcal{O}_S \cap \mathbb{F}_2(x)$ is nonzero: if $a = \bar{a} \in \mathbb{F}_2(x)$, then $\Nrd(\gamma) = 1$ gives $(a+1)^2 = x b\bar{b}$, which is impossible because the valuation at $x = 0$ is even on the left and odd on the right unless $b = 0$ and $\gamma = 1$. Since every element of the unipotent subgroup $U \subseteq \SL_2(\mathbb{F}_{\mathfrak{p}})$ has trace $0$, once $\deg\mathfrak{p}$ exceeds the numerator degrees of $a + \bar{a}$ on the finitely many $\Gamma_0$-conjugacy classes moving a cell of $\widetilde{B}$ within distance $4$, no such element lies in $\Gamma_{\mathfrak{p}} = \rho_{\mathfrak{p}}^{-1}(U)$. Hence $B_{\mathfrak{p}}$ has injectivity radius greater than $4$, and in particular satisfies the unique common face property. Moreover, by strong approximation along each walking place~\cite[Appendix~A]{CHLT} and the Ramanujan bound for congruence quotients of Bruhat--Tits trees~\cite{JL2000,LSV,RSV,CHLT}, every direction-$i$ parallel-face graph of $B_{\mathfrak{p}}$ of fixed transverse type is connected and has all nontrivial normalized singular values bounded by $2\sqrt{q_i}/(q_i+1)$.

Next we glue the algebraic spin line bundles on the vertex direction spheres of $\mathcal{T}_i$ into a global $\SL_2(K_{\mathfrak{p}_i})$-equivariant cellular line bundle $\mathcal{L}_{\mathcal{T}_i}(d)$. Since $\SL_2(K_{\mathfrak{p}_i})$ preserves $\det$, every type-$0$ vertex $v_0 = [L_0]$ has a unique lattice representative with $\det(L_0) = \mathcal{O}_{\mathfrak{p}_i}$, and every type-$1$ vertex $v_1 = [L_1]$ has a unique representative with $\det(L_1) = \mathfrak{p}_i\mathcal{O}_{\mathfrak{p}_i}$, so each edge $e = (v_0, v_1)$ satisfies $\mathfrak{p}_i L_0 \subsetneq L_1 \subsetneq L_0$. Each $g \in \SL_2(K_{\mathfrak{p}_i})$ sends $L \mapsto gL$ and induces linear isomorphisms $L/\mathfrak{p}_i L \xrightarrow{\sim} gL/\mathfrak{p}_i gL$ between the local direction spheres $\mathbb{P}_v \coloneqq \mathbb{P}(L/\mathfrak{p}_i L) \cong \mathbb{P}^1_{\mathbb{F}_{q_i}}$ at $v = [L]$. Along $e = (v_0, v_1)$, choose an adapted \emph{spin frame} $(\xi_{e,+}, \xi_{e,-})$ of $L_0$ with $\det(\xi_{e,+}, \xi_{e,-}) = 1$ such that $L_0 = \mathcal{O}_{\mathfrak{p}_i} \xi_{e,+} \oplus \mathcal{O}_{\mathfrak{p}_i} \xi_{e,-}$ and $L_1 = \mathcal{O}_{\mathfrak{p}_i} \xi_{e,+} \oplus \mathfrak{p}_i \mathcal{O}_{\mathfrak{p}_i} \xi_{e,-}$, with \emph{Hermitian dual spin frame}
\begin{align}
  (\xi_{e,+}^\dagger, \xi_{e,-}^\dagger) \;\coloneqq\; (\mathfrak{p}_i\xi_{e,-}, \xi_{e,+})
\end{align}
on $L_1$. Viewed from its two endpoints, the edge $e$ selects the canonical $1$-dimensional $\mathbb{F}_{q_i}$-lines $\ell_{e,0} \coloneqq L_1/\mathfrak{p}_i L_0 = \mathbb{F}_{q_i}\xi_{e,+}$ in $L_0/\mathfrak{p}_i L_0$ and $\ell_{e,1} \coloneqq \mathfrak{p}_i L_0/\mathfrak{p}_i L_1 = \mathbb{F}_{q_i}\xi_{e,+}^\dagger$ in $L_1/\mathfrak{p}_i L_1$, defining the points $[\ell_{e,0}] \in \mathbb{P}_{v_0}$ and $[\ell_{e,1}] \in \mathbb{P}_{v_1}$. The $\SL_2$-invariant determinant pairing $\mathfrak{p}_i^{-1}\det : \ell_{e,0} \otimes_{\mathbb{F}_{q_i}} \ell_{e,1} \xrightarrow{\sim} \mathbb{F}_{q_i}$, sending $\xi_{e,+} \otimes \xi_{e,+}^\dagger \mapsto 1$, induces a canonical $\SL_2(K_{\mathfrak{p}_i})$-equivariant duality $\ell_{e,1} \cong \ell_{e,0}^\vee$. Consequently, for any integer $k \ge 0$, the fibers of the spin-$k/2$ line bundles $\mathcal{O}_{\mathbb{P}_{v_0}}(k)$ and $\mathcal{O}_{\mathbb{P}_{v_1}}(k)$ at the two endpoints of $e$ are mutually dual $1$-dimensional lines:
\begin{align}
  \mathcal{O}_{\mathbb{P}_{v_0}}(k)\big|_{[\ell_{e,0}]} \;=\; (\ell_{e,0}^\vee)^{\otimes k},
  \qquad
  \mathcal{O}_{\mathbb{P}_{v_1}}(k)\big|_{[\ell_{e,1}]} \;=\; (\ell_{e,1}^\vee)^{\otimes k} \;\cong\; \ell_{e,0}^{\otimes k},
\end{align}
obstructing naive gluing across $e$.

In complex geometry, a line bundle $L$ identifies canonically with its conjugate dual $\overline{L^\vee}$ once its structure group reduces from $\mathbb{C}^\times$ to $\mathrm{U}(1) = \mathrm{U}_1(\mathbb{R}) = \{z \in \mathbb{C}^\times : z\, z^\dagger = 1\}$. Here, because $m_i = \deg \mathfrak{p}_i$ is even, $\mathbb{F}_{q_i}$ is the unique quadratic extension of $\mathbb{F}_{\sqrt{q_i}}$, whose Galois group
\begin{align}
  \operatorname{Gal}\bigl(\mathbb{F}_{q_i} / \mathbb{F}_{\sqrt{q_i}}\bigr)
  \;=\;
  \bigl\langle \lambda \longmapsto \lambda^\dagger \coloneqq \lambda^{\sqrt{q_i}} \bigr\rangle
  \;\cong\; \mathbb{Z}/2
\end{align}
plays the role of complex conjugation $\operatorname{Gal}(\mathbb{C}/\mathbb{R}) \cong \mathbb{Z}/2$, with finite unitary torus $\mathrm{U}_1(\mathbb{F}_{\sqrt{q_i}}) \coloneqq \{z \in \mathbb{F}_{q_i}^\times : z\, z^\dagger = 1\}$. For any $\mathbb{F}_{q_i}$-vector space $V$, let $V^\dagger$ denote its $\dagger$-conjugate, defined as the same underlying group with scalar multiplication twisted by $\lambda \mapsto \lambda^\dagger$. On any $1$-dimensional $\mathbb{F}_{q_i}$-line $\ell$, the map $v \mapsto v^{\otimes\sqrt{q_i}}$ gives a canonical $\mathbb{F}_{q_i}$-linear isomorphism $\ell^\dagger \cong \ell^{\otimes\sqrt{q_i}}$; applying this to the opposite endpoint fiber yields
\begin{align}
  \mathcal{O}_{\mathbb{P}_{v_1}}(k)\big|_{[\ell_{e,1}]}^\dagger
  \;\cong\;
  (\ell_{e,0}^{\otimes k})^\dagger
  \;\cong\;
  \ell_{e,0}^{\otimes(\sqrt{q_i}\, k)}.
\end{align}
Since $\ell_{e,0}^{\otimes(q_i - 1)} \cong \mathbb{F}_{q_i}$ canonically via $v^{\otimes(q_i - 1)} \mapsto 1$ for $v \in \ell_{e,0}\setminus\{0\}$, this identifies canonically with $\mathcal{O}_{\mathbb{P}_{v_0}}(k)|_{[\ell_{e,0}]} = \ell_{e,0}^{\otimes(-k)}$ precisely when $(q_i - 1) \mid (\sqrt{q_i} + 1)k$, yielding the \emph{Hermitian gluing criterion} for $\SL_2(K_{\mathfrak{p}_i})$-equivariant gluing
\begin{equation}\label{eq:conjugate-char}
  \mathcal{O}_{\mathbb{P}_{v_0}}(k)\big|_{[\ell_{e,0}]}
  \;\cong\;
  \mathcal{O}_{\mathbb{P}_{v_1}}(k)\big|_{[\ell_{e,1}]}^\dagger
  \quad\Longleftrightarrow\quad
  (\sqrt{q_i} - 1) \mid k
  \quad\Longleftrightarrow\quad
  (\mathbb{F}_{q_i}^\times)^k \subseteq \mathrm{U}_1(\mathbb{F}_{\sqrt{q_i}}).
\end{equation}

Fixing an odd integer $M \ge 1$ and a sufficiently large multiple $\nu$ of $4$, we choose walking places of degrees $m_i = 2\nu(M + 2i)$ for $1 \le i \le 2^\ell$. Since $M + 2i$ is odd, $2^\nu + 1$ divides $\sqrt{q_i} + 1$, so $e_i \coloneqq (q_i - 1)/(2^\nu + 1)$ is a multiple of $\sqrt{q_i} - 1$ and \eqref{eq:conjugate-char} holds for every weight $k = d e_i$ with $d \ge 0$.

For each $d \ge 0$, these glued fibers assemble into an $\SL_2(K_{\mathfrak{p}_i})$-equivariant, hence $\Gamma_0$-equivariant, cellular line bundle $\mathcal{L}_{\mathcal{T}_i}(d)$ over $\mathbb{F}_{q_i}$ on $\mathcal{T}_i$, with vertex stalks $\mathcal{L}_{\mathcal{T}_i}(d)_{v_0} \coloneqq H^0\bigl(\mathbb{P}_{v_0}, \mathcal{O}_{\mathbb{P}_{v_0}}(d e_i)\bigr)$ and $\mathcal{L}_{\mathcal{T}_i}(d)_{v_1} \coloneqq H^0\bigl(\mathbb{P}_{v_1}, \mathcal{O}_{\mathbb{P}_{v_1}}(d e_i)\bigr)^\dagger$, $1$-dimensional edge stalks $\mathcal{L}_{\mathcal{T}_i}(d)_e \coloneqq \mathcal{O}_{\mathbb{P}_{v_0}}(d e_i)|_{[\ell_{e,0}]} \cong \mathcal{O}_{\mathbb{P}_{v_1}}(d e_i)|_{[\ell_{e,1}]}^\dagger$, and restriction maps
\begin{align}
  H^0\bigl(\mathbb{P}_{v_0}, \mathcal{O}_{\mathbb{P}_{v_0}}(d e_i)\bigr)
  \xrightarrow{\makebox[2.4em]{$\scriptstyle\mathrm{ev}_{[\ell_{e,0}]}$}}
  \mathcal{O}_{\mathbb{P}_{v_0}}(d e_i)\big|_{[\ell_{e,0}]}
  \;\cong\;
  \mathcal{O}_{\mathbb{P}_{v_1}}(d e_i)\big|_{[\ell_{e,1}]}^\dagger
  \xleftarrow{\makebox[2.4em]{$\scriptstyle\mathrm{ev}_{[\ell_{e,1}]}^\dagger$}}
  H^0\bigl(\mathbb{P}_{v_1}, \mathcal{O}_{\mathbb{P}_{v_1}}(d e_i)\bigr)^\dagger,
\end{align}
where $\mathrm{ev}_{[\ell]}$ evaluates a global section at $[\ell]$ and the middle identification is \eqref{eq:conjugate-char}. In an adapted spin frame $(\xi_{e,+}, \xi_{e,-})$ and its Hermitian dual $(\xi_{e,+}^\dagger, \xi_{e,-}^\dagger)$, vertex sections $s_0 \in \mathcal{L}_{\mathcal{T}_i}(d)_{v_0}$ and $s_1 \in \mathcal{L}_{\mathcal{T}_i}(d)_{v_1}$ agree on $e$ precisely when $s_0(\xi_{e,+}) = s_1(\xi_{e,+}^\dagger)^\dagger$. When working on a single fixed edge, we drop the edge subscript $e$ and write $(\xi_+, \xi_-)$. Since $\dagger$ is a field automorphism and \eqref{eq:conjugate-char} respects tensor products, multiplying homogeneous sections commutes with the restriction maps and makes $\{\mathcal{L}_{\mathcal{T}_i}(d)\}_{d \ge 0}$ a multiplicative family of cellular sheaves, with $\mathcal{L}_{\mathcal{T}_i}(d) \cong \mathcal{L}_{\mathcal{T}_i}(1)^{\otimes d}$ on every edge.

\begin{definition}[Arithmetic spin line bundle]\label{def:prs-bundle}
Fix a finite field $\mathbb{E}$ of characteristic $2$ containing all $\mathbb{F}_{q_i^2}$ and the finitely many fixed constants below. After extending scalars of each $\mathcal{L}_{\mathcal{T}_i}(d)$ from $\mathbb{F}_{q_i}$ to $\mathbb{E}$, define for each weight $d \ge 0$ the \emph{arithmetic spin line bundle of weight $d$} on $B_{\mathfrak{p}}$ by
\begin{align}
  \mathcal{L}_{B_{\mathfrak{p}}}(d) \;\coloneqq\; \Gamma_{\mathfrak{p}} \backslash \bigl(\mathcal{L}_{\mathcal{T}_1}(d) \boxtimes \cdots \boxtimes \mathcal{L}_{\mathcal{T}_{2^\ell}}(d)\bigr),
\end{align}
where $\boxtimes$ forms the stalkwise tensor product on $\widetilde{B} = \prod_{i=1}^{2^\ell}\mathcal{T}_i$ and $\Gamma_{\mathfrak{p}}\backslash(-)$ denotes equivariant descent along the free quotient $\widetilde{B} \twoheadrightarrow B_{\mathfrak{p}}$, with $\mathcal{L}_{B_{\mathfrak{p}}}(0) = \mathcal{O}_{B_{\mathfrak{p}}}$. When $d e_i \le q_i$ for every $1 \le i \le 2^\ell$, a global section $\varphi \in H^0\bigl(B_{\mathfrak{p}}, \mathcal{L}_{B_{\mathfrak{p}}}(d)\bigr)$ is uniquely determined by its values on top cubes as a $\Gamma_{\mathfrak{p}}$-invariant scalar field on top cubes $\sigma = (\sigma_1, \dots, \sigma_{2^\ell})$ scaling by $\lambda^{d e_i}$ under $\xi_{\sigma_i,+} \mapsto \lambda\xi_{\sigma_i,+}$ and varying on every vertex star as a multihomogeneous polynomial of multidegree $(d e_1, \dots, d e_{2^\ell})$; for higher weights, $\mathcal{L}_{B_{\mathfrak{p}}}(d)$ retains its polynomial vertex stalks.
\end{definition}

\subsection{Kaluza--Klein compactification}\label{sec:coupling}

We attach the internal space $F$ to $B_{\mathfrak{p}}$ via the fiber product over $I^{2^\ell}$, and thicken the arithmetic spin line bundle on $B_{\mathfrak{p}}$ into a coupled sheaf $\mathcal{L}_{X_{\mathfrak{p}}}(d)$ separating Kaluza--Klein zero modes from excited modes.

\begin{definition}[Kaluza--Klein total space]\label{def:kk-space}
Let $\tau_B : B_{\mathfrak{p}} \to I^{2^\ell}$ and $\tau_F : F \to I^{2^\ell}$ be the type maps. Define the \emph{fiber product} $X_{\mathfrak{p}} \coloneqq B_{\mathfrak{p}} \times_{I^{2^\ell}} F$ by pairing cells of identical type,
\begin{align}
  X_{\mathfrak{p}}(j) \;\coloneqq\; \bigl\{(\sigma_B, \sigma_F) \in B_{\mathfrak{p}}(j) \times F(j) : \tau_B(\sigma_B) = \tau_F(\sigma_F)\bigr\},
\end{align}
fitting into the pullback square
\[
\begin{tikzcd}[
  row sep=2.0em,
  column sep=3.2em,
  cells={nodes={minimum width=1.65em, minimum height=1.65em}}
]
  X_{\mathfrak{p}} \arrow[r, "p_F"] \arrow[d, "p_B"'] & F \arrow[d, "\tau_F"] \\
  B_{\mathfrak{p}} \arrow[r, "\tau_B"'] & I^{2^\ell}
\end{tikzcd}
\]
and likewise $X_0 \coloneqq B_0 \times_{I^{2^\ell}} F$. Pulling back the free quotients $\widetilde{B} \twoheadrightarrow B_{\mathfrak{p}}$ and $(K_{2^\ell, 2^\ell})^{2^\ell} \twoheadrightarrow F$ exhibits $X_{\mathfrak{p}}$ as the free quotient
\begin{align}
  X_{\mathfrak{p}} \;=\; \bigl(\Gamma_{\mathfrak{p}} \times (\mathbb{Z}/2^\ell)^{2^\ell}\bigr)\backslash \prod_{i=1}^{2^\ell} \widetilde{X}_i,
  \qquad
  \widetilde{X}_i \;\coloneqq\; \mathcal{T}_i \times_I K_{2^\ell,2^\ell},
\end{align}
where $(\gamma, g) \in \Gamma_{\mathfrak{p}} \times (\mathbb{Z}/2^\ell)^{2^\ell}$ acts on edges of each factor $\widetilde{X}_i$ by $(\gamma, g)\cdot\bigl(\sigma_i, (l_i, r_i)\bigr) = \bigl(\iota_{\mathfrak{p}_i}(\gamma)\sigma_i,\,(l_i + g_i - g_{i-1},\, r_i + g_i)\bigr)$ with $g_0 = 0$ as in~\eqref{eq:bott-action}. At each vertex of $\widetilde{X}_i$, every incident edge of $\mathcal{T}_i$ lifts to $2^\ell$ \emph{fiber edges} indexed by the opposite label $a \in \mathbb{Z}/2^\ell$ of $K_{2^\ell,2^\ell}$.
\end{definition}

The two projections of the pullback square play complementary roles. Along $p_F$, fixing any top cube $\sigma \in B_{\mathfrak{p}}(2^\ell)$ defines a cellular section $\sigma_F \mapsto (\sigma|_{\tau_F(\sigma_F)}, \sigma_F)$, so $p_F^*$ injects $H^\bdot(F; \mathbb{Z}/2^s)$ into $H^\bdot(X_{\mathfrak{p}}, W_s\mathcal{O}_{X_{\mathfrak{p}}})$ for every $1 \le s \le \ell$, transferring the internal topology of $F$ faithfully to $X_{\mathfrak{p}}$. Along $p_B$, each $j$-cell of $B_{\mathfrak{p}}$ has $2^{\ell j}$ preimages in $X_{\mathfrak{p}}$, and each tree edge splits into $2^\ell$ fiber edges at every vertex. Consequently, one cannot simply pull back the $1$-dimensional spin line bundle $\mathcal{L}_{B_{\mathfrak{p}}}(1)$ along $p_B$: doing so would keep only sections constant along the fiber, forcing all $2^\ell$ fiber edges over the same tree edge to take identical values, which places the difference of any two fiber edges into the dual local code, giving dual minimum distance at most $2$ and breaking the linear dual-distance bound needed for local coboundary expansion in Section~\ref{sec:code}.

In a continuous Kaluza--Klein compactification, such constant fields form only the zero-mode sector, whereas the full field space also carries higher Fourier modes varying along the fiber. Because the fiber group $\mathbb{Z}/2^\ell$ has order a power of $\operatorname{char}(\mathbb{E}) = 2$, the characteristic-$2$ counterpart of Fourier decomposition is the canonical inclusion $\mathbb{E} \subseteq \mathbb{E}^{\mathbb{Z}/2^\ell}$ of constant functions inside all functions on $\mathbb{Z}/2^\ell$. Definition~\ref{def:coupled-sheaf} realizes this two-sector structure on $X_{\mathfrak{p}}$ by lifting $\mathcal{L}_{B_{\mathfrak{p}}}$ to a jet-valued line bundle, retaining the base spin line bundle in the zero-mode sector while giving the excited modes independent degrees of freedom along the fiber.

To construct this lift on each factor $\widetilde{X}_i = \mathcal{T}_i \times_I K_{2^\ell, 2^\ell}$, fix powers of $2$ with $h < b \le \sqrt{q_i}$, called the \emph{vanishing order} and \emph{truncation order}, respectively. For each vertex $v = [L]$ of $\mathcal{T}_i$, each incident direction $x \in \mathbb{P}_v(\mathbb{F}_{q_i})$, and each weight $d \ge 0$, define the \emph{weight-$d$ jet space} $\mathcal{J}_v(x; d)$ by setting $\mathcal{J}_v(x; 0) \coloneqq \mathbb{E}$ and, for $d \ge 1$,
\begin{align}
  \mathcal{J}_v(x; d)
  \;\coloneqq\;
  \mathbb{E}[\mathrm{u}]/(\mathrm{u}^b) \;\otimes_{\mathbb{E}}\; \mathbb{E}[\mathrm{v}]_{\le (b - h)d}
\end{align}
relative to an adapted spin frame $(\xi_+, \xi_-)$ with $[\xi_+] = x$. Under polynomial multiplication modulo $\mathrm{u}^b$, the direct sum $\bigoplus_{d \ge 0}\mathcal{J}_v(x; d)$ is a graded commutative $\mathbb{E}$-algebra. A change of adapted spin frame $T = \begin{pmatrix}\lambda & \lambda\beta\\ 0 & \lambda^{-1}\end{pmatrix} \in \mathrm{Stab}_{\SL(L/\mathfrak{p}_i L)}(x)$, with $\lambda \in \mathbb{F}_{q_i}^\times$ and $\beta \in \mathbb{F}_{q_i}$, acts on $f \in \mathcal{J}_v(x; d)$ by
\begin{equation}\label{eq:jet-action}
  (T\cdot f)(\mathrm{u}, \mathrm{v}) \;=\;
  \Bigl(\lambda^{2b}(1 + \beta \mathrm{u})^h (1 + \beta \mathrm{v})^{b-h}\Bigr)^d\,
  f\!\left(\frac{\lambda^{-2} \mathrm{u}}{1 + \beta \mathrm{u}},\; \frac{\lambda^{-2} \mathrm{v}}{1 + \beta \mathrm{v}}\right) \pmod{\mathrm{u}^b},
\end{equation}
which extends to a graded $\mathbb{E}$-algebra automorphism of $\bigoplus_{d \ge 0}\mathcal{J}_v(x; d)$. Under rotation around the direction $x$ by $\operatorname{diag}(\lambda, \lambda^{-1}) \in \SL_2(\mathbb{F}_{q_i})$, the constant $1 \in \mathcal{J}_v(x; d)$ carries spin $b d$ along $x$, corresponding to weight $2 b d$, and each factor of $\mathrm{u}$ or $\mathrm{v}$ lowers this axial spin by $1$, so a monomial $\mathrm{u}^a \mathrm{v}^c$ has spin $b d - a - c$. In particular, at weight $d = 1$, the monomial $\vartheta_{v,x} \coloneqq \mathrm{u}^h \mathrm{v}^{b-h} \in \mathcal{J}_v(x; 1)$ has spin $0$ and is invariant under the entire stabilizer, i.e., $T\cdot \vartheta_{v,x} = \vartheta_{v,x}$. Along each edge $\tilde{e}$ of $\widetilde{X}_i$ over a tree edge $e = (v_0, v_1)$ of $\mathcal{T}_i$, with canonical endpoint directions $[\ell_{e,0}] \in \mathbb{P}_{v_0}$ and $[\ell_{e,1}] \in \mathbb{P}_{v_1}$, the tensor product $\mathcal{J}_{v_0}([\ell_{e,0}]; 1) \otimes_{\mathbb{E}} \mathcal{J}_{v_1}([\ell_{e,1}]; 1)^\dagger$ contains the distinguished frame-invariant element
\begin{align}
  \vartheta_e \;\coloneqq\; \vartheta_{v_0,[\ell_{e,0}]} \otimes \vartheta_{v_1,[\ell_{e,1}]} \;=\; \mathrm{u}^h \mathrm{v}^{b-h}\,(\mathrm{u}^\dagger)^h (\mathrm{v}^\dagger)^{b-h},
\end{align}
written in formal variables $(\mathrm{u}, \mathrm{v})$ and $(\mathrm{u}^\dagger, \mathrm{v}^\dagger)$ relative to adapted spin frames $(\xi_{e,+}, \xi_{e,-})$ at $v_0$ and $(\xi_{e,+}^\dagger, \xi_{e,-}^\dagger)$ at $v_1$, depending only on $e$ and not on the fiber label of $\tilde{e}$. This frame-invariant element $\vartheta_e$ serves as the canonical constant basis vector of the zero-mode sector inside the jet-thickened stalk, allowing global sections of the base spin line bundle to embed canonically as $0$-cocycles on $X_{\mathfrak{p}}$.

Fix a base spin weight $p_0 \in b\mathbb{Z}_{>0}$ with $2\sqrt{q_i}\, b \le p_0 e_i \le q_i - 2\sqrt{q_i}\, b$. On each factor $\widetilde{X}_i = \mathcal{T}_i \times_I K_{2^\ell, 2^\ell}$, we now assemble the multiplicative family of single-factor cellular sheaves $\{\mathcal{L}_{\widetilde{X}_i}(d)\}_{d \ge 0}$ in parallel with $\{\mathcal{L}_{\mathcal{T}_i}(p_0 d)\}_{d \ge 0}$, setting $\mathcal{L}_{\widetilde{X}_i}(0) \coloneqq \mathcal{O}_{\widetilde{X}_i}$. On each edge $\tilde{e}$ of $\widetilde{X}_i$ lying over a tree edge $e = (v_0, v_1)$ of $\mathcal{T}_i$, define the weight-$d$ edge stalk for every $d \ge 0$ by
\begin{align}
  \mathcal{L}_{\widetilde{X}_i}(d)_{\tilde{e}}
  \;\coloneqq\;
  \mathcal{L}_{\mathcal{T}_i}(p_0 d)_e \;\otimes_{\mathbb{E}}\;
  \mathcal{J}_{v_0}([\ell_{e,0}]; d) \;\otimes_{\mathbb{E}}\;
  \mathcal{J}_{v_1}([\ell_{e,1}]; d)^\dagger,
\end{align}
so that $\bigoplus_{d \ge 0}\mathcal{L}_{\widetilde{X}_i}(d)_{\tilde{e}}$ is a graded commutative $\mathbb{E}$-algebra with degree-$0$ piece $\mathbb{E}$, and $\mathbb{E}\cdot\vartheta_e$ canonically embeds $\mathcal{L}_{\mathcal{T}_i}(p_0)_e \hookrightarrow \mathcal{L}_{\widetilde{X}_i}(1)_{\tilde{e}}$. Fix a weight $d \ge 1$, an index $s \in \{0, \dots, d\}$ corresponding to a weight-$d$ product of $s$ excited-mode factors and $d - s$ zero-mode factors, and an opposite-endpoint monomial $(\mathrm{u}^\dagger)^j(\mathrm{v}^\dagger)^l \in \mathcal{J}_{v_1}([\ell_{e,1}]; d)^\dagger$ of total degree $r = j + l$ with $0 \le r \le b - 1 + (b - h)d$. Along the edge $e = (v_0, v_1)$, matching total spin around the edge axis fixes the first $\mathbb{P}_{v_0}$-degree $D_{i,r}^{(d,s)}$ of a vertex section of bidegree $\bigl(D_{i,r}^{(d,s)},\, s(b - h)\bigr)$ on $\mathbb{P}_{v_0} \times \mathbb{P}_{v_0}$ by
\begin{equation}\label{eq:row-degrees}
  D_{i,r}^{(d,s)} + s(b - h) \;=\; p_0 e_i d + 2 b s - 2\sqrt{q_i}\,(b d - r).
\end{equation}
The left-hand side is the total spin weight of the vertex section at $v_0$; on the right-hand side, $p_0 e_i d$ is the base spin weight of $\mathcal{L}_{\mathcal{T}_i}(p_0 d)_e$, $2 b s$ comes from the $s$ excited-mode factors at $v_0$ while the $d - s$ zero-mode factors sit in the spin-$0$ state $\vartheta_{v_0,[\ell_{e,0}]}$, and $-2\sqrt{q_i}\,(b d - r)$ is the $\dagger$-conjugate opposite-endpoint spin weight of $(\mathrm{u}^\dagger)^j(\mathrm{v}^\dagger)^l$ at $v_1$. Since $p_0 e_i \ge 2\sqrt{q_i}\,b$, this degree is nonnegative, additive in $(d, s, r)$, satisfies $D_{i,r}^{(1,0)} < D_{i,r}^{(1,1)} \le q_i$, and reduces to $D_{i,b}^{(1,0)} = p_0 e_i$.

For a type-$0$ vertex $\tilde{v}_0$ over $v_0 \in \mathcal{T}_i$ and a type-$1$ vertex $\tilde{v}_1$ over $v_1 \in \mathcal{T}_i$, corresponding to the fiber inclusion $\mathbb{E} \subseteq \mathbb{E}^{\mathbb{Z}/2^\ell}$, define the weight-$d$ vertex stalks for every $d \ge 1$ as direct sums over $s \in \{0, \dots, d\}$,
\begin{equation}\label{eq:vertex-decomp}
  \mathcal{L}_{\widetilde{X}_i}(d)_{\tilde{v}_0}
  \;\coloneqq\;
  \bigoplus_{s=0}^{d} \mathcal{L}_{\widetilde{X}_i}(d)_{\tilde{v}_0}^{s},
  \qquad
  \mathcal{L}_{\widetilde{X}_i}(d)_{\tilde{v}_1}
  \;\coloneqq\;
  \bigoplus_{s=0}^{d} \mathcal{L}_{\widetilde{X}_i}(d)_{\tilde{v}_1}^{s},
\end{equation}
where, summing over $0 \le j < b$ and $0 \le l \le (b - h)d$ and extending scalars from $\mathbb{F}_{q_i}$ to $\mathbb{E}$ after applying $\dagger$-conjugation on the $\mathbb{F}_{q_i}$-sections at $v_1$ as in Section~\ref{subsec:arith-base}, the \emph{zero-mode} sector at $s = 0$ and the \emph{excited-mode} sectors for $1 \le s \le d$, whose sum is denoted $\mathcal{L}_{\widetilde{X}_i}(d)_{\tilde{v}_t}^{>0}$ for $t \in \{0, 1\}$, are
\begin{align}
  \label{eq:v0-zero}
  \mathcal{L}_{\widetilde{X}_i}(d)_{\tilde{v}_0}^{0}
  &\;\coloneqq\;
  \bigoplus_{j,l}
  H^0\bigl(\mathbb{P}_{v_0},\, \mathcal{O}_{\mathbb{P}_{v_0}}(D_{i,j+l}^{(d,0)})\bigr)
  \cdot (\mathrm{u}^\dagger)^j (\mathrm{v}^\dagger)^l, \\
  \mathcal{L}_{\widetilde{X}_i}(d)_{\tilde{v}_0}^{s}
  &\;\coloneqq\;
  \bigoplus_{j,l}
  H^0\bigl(\mathbb{P}_{v_0} \times \mathbb{P}_{v_0},\, \mathcal{O}_{\mathbb{P}_{v_0} \times \mathbb{P}_{v_0}}(D_{i,j+l}^{(d,s)},\, s(b - h))\bigr)
  \otimes_{\mathbb{E}} \mathbb{E}^{\mathbb{Z}/2^\ell}
  \cdot (\mathrm{u}^\dagger)^j (\mathrm{v}^\dagger)^l, \\
  \mathcal{L}_{\widetilde{X}_i}(d)_{\tilde{v}_1}^{0}
  &\;\coloneqq\;
  \bigoplus_{j,l}
  H^0\bigl(\mathbb{P}_{v_1},\, \mathcal{O}_{\mathbb{P}_{v_1}}(D_{i,j+l}^{(d,0)})\bigr)^\dagger
  \cdot \mathrm{u}^j \mathrm{v}^l, \\
  \label{eq:v1-exc}
  \mathcal{L}_{\widetilde{X}_i}(d)_{\tilde{v}_1}^{s}
  &\;\coloneqq\;
  \bigoplus_{j,l}
  H^0\bigl(\mathbb{P}_{v_1} \times \mathbb{P}_{v_1},\, \mathcal{O}_{\mathbb{P}_{v_1} \times \mathbb{P}_{v_1}}(D_{i,j+l}^{(d,s)},\, s(b - h))\bigr)^\dagger
  \otimes_{\mathbb{E}} \mathbb{E}^{\mathbb{Z}/2^\ell}
  \cdot \mathrm{u}^j \mathrm{v}^l.
\end{align}
At either vertex $\tilde{v}_t$ for $t \in \{0, 1\}$, multiplying global sections on $\mathbb{P}_{v_t} \times \mathbb{P}_{v_t}$, viewing $\mathcal{O}_{\mathbb{P}_{v_t}}(D)$ as $\mathcal{O}_{\mathbb{P}_{v_t} \times \mathbb{P}_{v_t}}(D, 0)$ at $s = 0$, pointwise-multiplying fiber functions in $\mathbb{E} \subseteq \mathbb{E}^{\mathbb{Z}/2^\ell}$, and multiplying the opposite-endpoint monomials modulo $(\mathrm{u}^\dagger)^b$ at $\tilde{v}_0$ or $\mathrm{u}^b$ at $\tilde{v}_1$ maps $\mathcal{L}_{\widetilde{X}_i}(d_1)_{\tilde{v}_t}^{s_1} \times \mathcal{L}_{\widetilde{X}_i}(d_2)_{\tilde{v}_t}^{s_2}$ into $\mathcal{L}_{\widetilde{X}_i}(d_1 + d_2)_{\tilde{v}_t}^{s_1 + s_2}$ by additivity of~\eqref{eq:row-degrees}, making $\bigoplus_{d \ge 0}\mathcal{L}_{\widetilde{X}_i}(d)_{\tilde{v}_t}$ a graded commutative $\mathbb{E}$-algebra.

Index the edges $\tilde{e} \ni \tilde{v}_t$ incident to $\tilde{v}_t$ as pairs $(e, a)$ consisting of a tree edge $e = (v_0, v_1)$ of $\mathcal{T}_i$ and a fiber label $a \in \mathbb{Z}/2^\ell$, so that adapted spin frames depend only on $e$ and not on $a$. To lift adapted spin frames coherently across a vertex star, fix a single normalized $\mathcal{O}_{\mathfrak{p}_i}$-basis of $L_0$ at $v_0 = [L_0]$, or of $L_1$ at $v_1 = [L_1]$, and in these coordinates lift every adapted residue frame on the star by constant columns over $\mathbb{F}_{q_i}$ in $\mathcal{O}_{\mathfrak{p}_i} \cong \mathbb{F}_{q_i}[[\mathfrak{p}_i]]$, using the reverse containment $L_1 \supsetneq \mathfrak{p}_i L_0$ at $v_1$ before conjugating $\mathbb{F}_{q_i}$-coefficients. For each incident edge $\tilde{e} = (e, a)$ and every $d \ge 1$, define the restriction maps $\mathcal{L}_{\widetilde{X}_i}(d)_{\tilde{v}_0,\tilde{e}} : \mathcal{L}_{\widetilde{X}_i}(d)_{\tilde{v}_0} \to \mathcal{L}_{\widetilde{X}_i}(d)_{\tilde{e}}$ and $\mathcal{L}_{\widetilde{X}_i}(d)_{\tilde{v}_1,\tilde{e}} : \mathcal{L}_{\widetilde{X}_i}(d)_{\tilde{v}_1} \to \mathcal{L}_{\widetilde{X}_i}(d)_{\tilde{e}}$ on the $s = 0$ and $1 \le s \le d$ summands by evaluating
\begin{equation}\label{eq:direction-row}
\begin{aligned}
  \mathcal{L}_{\widetilde{X}_i}(d)_{\tilde{v}_0,\tilde{e}}\bigl(\phi_0\,(\mathrm{u}^\dagger)^j(\mathrm{v}^\dagger)^l\bigr)
  &\;\coloneqq\;
  \vartheta_{v_0,[\ell_{e,0}]}^d\,\phi_0(\xi_{e,+} + \mathrm{u}\xi_{e,-})\,(\mathrm{u}^\dagger)^j(\mathrm{v}^\dagger)^l, \\[4pt]
  \mathcal{L}_{\widetilde{X}_i}(d)_{\tilde{v}_0,\tilde{e}}\bigl((\psi_0 \otimes f)\,(\mathrm{u}^\dagger)^j(\mathrm{v}^\dagger)^l\bigr)
  &\;\coloneqq\;
  f(a)\,\vartheta_{v_0,[\ell_{e,0}]}^{d-s}\,\psi_0(\xi_{e,+} + \mathrm{u}\xi_{e,-},\, \xi_{e,+} + \mathrm{v}\xi_{e,-})\,(\mathrm{u}^\dagger)^j(\mathrm{v}^\dagger)^l, \\[8pt]
  \mathcal{L}_{\widetilde{X}_i}(d)_{\tilde{v}_1,\tilde{e}}\bigl(\phi_1\,\mathrm{u}^j\mathrm{v}^l\bigr)
  &\;\coloneqq\;
  \vartheta_{v_1,[\ell_{e,1}]}^d\,\phi_1(\xi_{e,+}^\dagger + \mathrm{u}^\dagger\xi_{e,-}^\dagger)^\dagger\,\mathrm{u}^j\mathrm{v}^l, \\[4pt]
  \mathcal{L}_{\widetilde{X}_i}(d)_{\tilde{v}_1,\tilde{e}}\bigl((\psi_1 \otimes f)\,\mathrm{u}^j\mathrm{v}^l\bigr)
  &\;\coloneqq\;
  f(a)\,\vartheta_{v_1,[\ell_{e,1}]}^{d-s}\,\psi_1(\xi_{e,+}^\dagger + \mathrm{u}^\dagger\xi_{e,-}^\dagger,\, \xi_{e,+}^\dagger + \mathrm{v}^\dagger\xi_{e,-}^\dagger)^\dagger\,\mathrm{u}^j\mathrm{v}^l,
\end{aligned}
\end{equation}
in the resulting star frame for sections $\phi_0, \psi_0, \phi_1, \psi_1$ in the $(j, l)$-summands of~\eqref{eq:v0-zero}--\eqref{eq:v1-exc} and $f \in \mathbb{E}^{\mathbb{Z}/2^\ell}$, and transporting the value to the common edge stalk $\mathcal{L}_{\widetilde{X}_i}(d)_{\tilde{e}}$ via the edge frame-change action~\eqref{eq:jet-action}; the two endpoint stars of $e$ may use different adapted spin frames on their common edge. Here $\vartheta_{v_t,[\ell_{e,t}]}^{d-s} \in \mathcal{J}_{v_t}([\ell_{e,t}]; d - s)$ carries the $d - s$ spin-$0$ zero-mode factors, reducing to $\vartheta_{v_t,[\ell_{e,t}]}^d$ at $s = 0$ and to $1$ at $s = d$; because this factor is multiplicative in $(d, s)$, the restriction maps form graded $\mathbb{E}$-algebra homomorphisms $\bigoplus_{d \ge 0}\mathcal{L}_{\widetilde{X}_i}(d)_{\tilde{v}_t} \to \bigoplus_{d \ge 0}\mathcal{L}_{\widetilde{X}_i}(d)_{\tilde{e}}$. At $d = 1$, because $D_{i,j+l}^{(1,1)} \le q_i$ and setting $\mathrm{u} = 0$ or $\mathrm{u}^\dagger = 0$ annihilates $\vartheta_{v_t,[\ell_{e,t}]}$, the combined star restriction $\mathcal{L}_{\widetilde{X}_i}(1)_{\tilde{v}_t} \hookrightarrow \prod_{\tilde{e} \ni \tilde{v}_t} \mathcal{L}_{\widetilde{X}_i}(1)_{\tilde{e}}$ is injective for both $t \in \{0, 1\}$.

\begin{definition}[Kaluza--Klein spin line bundle]\label{def:coupled-sheaf}
For each weight $d \ge 0$, external tensor product and equivariant descent define the \emph{Kaluza--Klein spin line bundle of weight $d$} on $X_{\mathfrak{p}}$ by
\begin{equation}\label{eq:stalk}
  \mathcal{L}_{X_{\mathfrak{p}}}(d)
  \;\coloneqq\;
  \bigl(\Gamma_{\mathfrak{p}} \times (\mathbb{Z}/2^\ell)^{2^\ell}\bigr)\backslash
  \bigl(\mathcal{L}_{\widetilde{X}_1}(d) \boxtimes \cdots \boxtimes \mathcal{L}_{\widetilde{X}_{2^\ell}}(d)\bigr),
\end{equation}
forming a multiplicative family of cellular sheaves with $\mathcal{L}_{X_{\mathfrak{p}}}(0) = \mathcal{O}_{X_{\mathfrak{p}}}$ whose stalks $\bigoplus_{d \ge 0}\mathcal{L}_{X_{\mathfrak{p}}}(d)_\sigma$ are graded commutative $\mathbb{E}$-algebras; well-definedness of this equivariant descent is verified below.
\end{definition}

\begin{proposition}\label{prop:gluing}
For every weight $d \ge 0$, the edge stalk $\mathcal{L}_{\widetilde{X}_i}(d)_{\tilde{e}}$ is symmetric between the two endpoints of every edge, and at every vertex $\tilde{v}_t$ of type $t \in \{0, 1\}$, changing the normalized lattice basis by $G \in \SL_2(\mathcal{O}_{\mathfrak{p}_i})$ on the star of $\tilde{v}_t$ acts by graded $\mathbb{E}$-algebra automorphisms preserving every summand $\mathcal{L}_{\widetilde{X}_i}(d)_{\tilde{v}_t}^{s}$ for $0 \le s \le d$ and intertwining the restriction maps~\eqref{eq:direction-row}. Together with independent left and right fiber translations by $(\mathbb{Z}/2^\ell)^2$, this makes $\mathcal{L}_{X_{\mathfrak{p}}}(d)$ a well-defined multiplicative family of cellular sheaves for all $d \ge 0$.
\end{proposition}
\begin{proof}
The case $d = 0$ is trivial, so fix $d \ge 1$. On an edge $\tilde{e}$ over $e = (v_0, v_1)$, swapping $v_0$ and $v_1$ exchanges $\mathcal{J}_{v_0}([\ell_{e,0}]; d)$ with $\mathcal{J}_{v_1}([\ell_{e,1}]; d)^\dagger$ up to $\dagger$-conjugation and preserves $\mathcal{L}_{\mathcal{T}_i}(p_0 d)_e$ by the Hermitian gluing criterion~\eqref{eq:conjugate-char}, so the edge stalk is symmetric. Independent left and right translations $(h_l, h_r) \in (\mathbb{Z}/2^\ell)^2$ on $K_{2^\ell, 2^\ell}$ act solely on the fiber factor $f \in \mathbb{E}^{\mathbb{Z}/2^\ell}$ in~\eqref{eq:direction-row}, translating its argument by $h_r$ at type-$0$ vertices and by $h_l$ at type-$1$ vertices, and therefore preserve every summand $\mathcal{L}_{\widetilde{X}_i}(d)_{\tilde{v}_t}^{s}$; restricting the product action along $g \mapsto \bigl((g_i - g_{i-1}, g_i)\bigr)_{i=1}^{2^\ell}$ yields the $(\mathbb{Z}/2^\ell)^{2^\ell}$-action in~\eqref{eq:stalk}.

Fix a type-$0$ vertex $\tilde{v}_0$ over $v_0 = [L_0]$; the type-$1$ case follows identically by applying the same calculation to $L_1 \supsetneq \mathfrak{p}_i L_0$ before $\dagger$-conjugating $\mathbb{F}_{q_i}$-coefficients. Expand a local basis change $G \in \SL_2(\mathcal{O}_{\mathfrak{p}_i})$ in $\mathcal{O}_{\mathfrak{p}_i} \cong \mathbb{F}_{q_i}[[\mathfrak{p}_i]]$ as $G = G_0 + \mathfrak{p}_i G_1 + O(\mathfrak{p}_i^2)$ with $G_0, G_1 \in M_2(\mathbb{F}_{q_i})$ and $\det G_0 = 1$, and define the quadratic form $\Delta_G(w) \coloneqq \det(G_0 w, G_1 w)$ on $L_0/\mathfrak{p}_i L_0$ uniformly across the star of $v_0$. For each incident tree edge $e = (v_0, v_1)$ with $v_1 = [L_1]$, let $(\xi_+, \xi_-) \coloneqq (\xi_{e,+}, \xi_{e,-})$ and $(\xi'_+, \xi'_-)$ be the old and new constant-column adapted spin frames of $L_0$ and $G L_0$, with Hermitian dual spin frames $(\xi_+^\dagger, \xi_-^\dagger) = (\mathfrak{p}_i\xi_-, \xi_+)$ on $L_1$ and $(\xi_+^{\prime\dagger}, \xi_-^{\prime\dagger}) = (\mathfrak{p}_i\xi'_-, \xi'_+)$ on $L'_1 \coloneqq G L_1$. Write $G_0\xi_+ = \lambda\xi'_+$ and $G_0\xi_- = \lambda\beta\xi'_+ + \lambda^{-1}\xi'_-$ with $\lambda \in \mathbb{F}_{q_i}^\times$ and $\beta \in \mathbb{F}_{q_i}$, and expand $G_1\xi_+ = c_+\xi'_+ + c_-\xi'_-$ with $c_+, c_- \in \mathbb{F}_{q_i}$. Since $\det(\xi'_+, \xi'_-) = 1$, we have $\Delta_G(\xi_+) = \det(\lambda\xi'_+, c_+\xi'_+ + c_-\xi'_-) = \lambda c_-$, so $c_- = \lambda^{-1}\Delta_G(\xi_+)$, whence
\begin{align}
  G(\xi_+^\dagger) \;=\; \mathfrak{p}_i G(\xi_-) \;\equiv\; \lambda^{-1}\xi_+^{\prime\dagger},
  \qquad
  G(\xi_-^\dagger) \;=\; G(\xi_+) \;\equiv\; \lambda^{-1}\Delta_G(\xi_+)\,\xi_+^{\prime\dagger} + \lambda\xi_-^{\prime\dagger}
\end{align}
modulo $\mathfrak{p}_i L'_1$. Thus the induced frame changes at $L_0$ and $L_1$ reduce modulo $\mathfrak{p}_i$ to
\begin{align}
  R_0 \;=\; \begin{pmatrix}\lambda & \lambda\beta\\ 0 & \lambda^{-1}\end{pmatrix},
  \qquad
  R_1 \;=\; \begin{pmatrix}\lambda^{-1} & \lambda^{-1}\Delta_G(\xi_+)\\ 0 & \lambda\end{pmatrix}.
\end{align}
By~\eqref{eq:jet-action} in weight $d$, the $\dagger$-conjugate $R_1^\dagger$ acts on $(\mathrm{u}^\dagger)^j(\mathrm{v}^\dagger)^l$ of total degree $r = j + l$ by
\begin{align}
  R_1^\dagger \cdot (\mathrm{u}^\dagger)^j(\mathrm{v}^\dagger)^l
  \;=\;
  \lambda^{-2\sqrt{q_i}\,(b d - r)}(\mathrm{u}^\dagger)^j(\mathrm{v}^\dagger)^l
  \bigl(1 + \Delta_G(\xi_+)^{\sqrt{q_i}}\mathrm{u}^\dagger\bigr)^{h d - j}
  \bigl(1 + \Delta_G(\xi_+)^{\sqrt{q_i}}\mathrm{v}^\dagger\bigr)^{(b - h)d - l},
\end{align}
where negative exponents $h d - j < 0$ are expanded in $\mathbb{E}[\mathrm{u}^\dagger]/((\mathrm{u}^\dagger)^b)$. Setting $\mathrm{u}' \coloneqq \lambda^{-2}\mathrm{u}/(1 + \beta\mathrm{u})$ and $\mathrm{v}' \coloneqq \lambda^{-2}\mathrm{v}/(1 + \beta\mathrm{v})$ gives the linear identities
\begin{align}
  G_0(\xi_+ + \mathrm{u}\xi_-) \;=\; \lambda(1 + \beta\mathrm{u})(\xi'_+ + \mathrm{u}'\xi'_-),
  \qquad
  G_0(\xi_+ + \mathrm{v}\xi_-) \;=\; \lambda(1 + \beta\mathrm{v})(\xi'_+ + \mathrm{v}'\xi'_-).
\end{align}
Because $b$ and $\sqrt{q_i}$ are powers of $2$ with $b \le \sqrt{q_i}$ and $b \mid p_0$,~\eqref{eq:row-degrees} yields $D_{i,r}^{(d,s)} - s h = p_0 e_i d + s b - 2\sqrt{q_i}\,(b d - r) \equiv 0 \pmod{b}$ for every $0 \le s \le d$, so in characteristic $2$,
\begin{align}
  (1 + \beta\mathrm{u})^{D_{i,r}^{(d,s)}} \;=\; (1 + \beta\mathrm{u})^{s h},
  \qquad
  \Delta_G(\xi_+)^{\sqrt{q_i}\,k} \;=\; \Delta_G(\xi_+ + \mathrm{u}\xi_-)^{\sqrt{q_i}\,k}
\end{align}
modulo $\mathrm{u}^b$ for every $k \ge 0$.

Now pull back the new-frame restriction image~\eqref{eq:direction-row} of a vertex element on sector $s \in \{0, \dots, d\}$ to the old frame via the edge action of $(R_0, R_1^\dagger)$. The frame-invariant factor $\vartheta_{v_0,[\ell_{e,0}]}^{d - s}$ absorbs weight $d - s$ of~\eqref{eq:jet-action} for $R_0$, leaving $\lambda^{2 b s}(1 + \beta\mathrm{u})^{s h}(1 + \beta\mathrm{v})^{s(b - h)}$. Combining this with $\lambda^{p_0 e_i d}$ from $\mathcal{L}_{\mathcal{T}_i}(p_0 d)_e$ and $\lambda^{-2\sqrt{q_i}\,(b d - r)}$ from $R_1^\dagger$ gives $\lambda^{D_{i,r}^{(d,s)} + s(b - h)}(1 + \beta\mathrm{u})^{D_{i,r}^{(d,s)}}(1 + \beta\mathrm{v})^{s(b - h)}$ modulo $\mathrm{u}^b$ by~\eqref{eq:row-degrees}, which absorbs into $\phi_0(\xi'_+ + \mathrm{u}'\xi'_-)$ at $s = 0$ or $\psi_0(\xi'_+ + \mathrm{u}'\xi'_-,\, \xi'_+ + \mathrm{v}'\xi'_-)$ at $1 \le s \le d$ via the linear identities above. Writing $k \coloneqq m + n$, $(G_0^*\phi_0)(w) \coloneqq \phi_0(G_0 w)$, and $(G_0^*\psi_0)(w_1, w_2) \coloneqq \psi_0(G_0 w_1, G_0 w_2)$ for $w, w_1, w_2 \in L_0/\mathfrak{p}_i L_0$, the vertex transformation
\begin{align}
  \phi_0\,(\mathrm{u}^\dagger)^j(\mathrm{v}^\dagger)^l
  &\;\longmapsto\;
  \sum_{m,n \ge 0}\binom{h d - j}{m}\binom{(b - h)d - l}{n}
  \bigl(\Delta_G^{\sqrt{q_i}\,k} G_0^*\phi_0\bigr)\,(\mathrm{u}^\dagger)^{j+m}(\mathrm{v}^\dagger)^{l+n}, \\
  (\psi_0 \otimes f)\,(\mathrm{u}^\dagger)^j(\mathrm{v}^\dagger)^l
  &\;\longmapsto\;
  \sum_{m,n \ge 0}\binom{h d - j}{m}\binom{(b - h)d - l}{n}
  \bigl((\Delta_G^{\sqrt{q_i}\,k} G_0^*\psi_0) \otimes f\bigr)\,(\mathrm{u}^\dagger)^{j+m}(\mathrm{v}^\dagger)^{l+n},
\end{align}
with $\Delta_G^{\sqrt{q_i}\,k}$ multiplying the first $\mathbb{P}_{v_0}$-factor of $\psi_0$, therefore intertwines~\eqref{eq:direction-row} with the edge action of $G$ on $\mathcal{L}_{\widetilde{X}_i}(d)_{\tilde{e}}$. In each term, the first degree shifts from $D_{i,r}^{(d,s)}$ to $D_{i,r+k}^{(d,s)}$, the relation $(\mathrm{u}^\dagger)^b = 0$ truncates at $j + m < b$, and $(b - h)d - l \ge 0$ forces $l + n \le (b - h)d$, so every sector $\mathcal{L}_{\widetilde{X}_i}(d)_{\tilde{v}_0}^{s}$ is preserved.

In particular, setting $G = I$ gives $\Delta_I = 0$ and confirms that~\eqref{eq:direction-row} is independent of the choice of adapted residue frames on individual edges of the star. Finally, writing $\rho(G)$ for the vertex operator defined above and considering a second basis change $H = H_0 + \mathfrak{p}_i H_1 + O(\mathfrak{p}_i^2) \in \SL_2(\mathcal{O}_{\mathfrak{p}_i})$, expanding $GH = G_0 H_0 + \mathfrak{p}_i(G_0 H_1 + G_1 H_0) + O(\mathfrak{p}_i^2)$ and using $\det G_0 = 1$ gives $\Delta_{GH} = H_0^*\Delta_G + \Delta_H$. Together with $(GH)_0^* = H_0^* G_0^*$ and the binomial identity, this yields the right-action composition law $\rho(GH) = \rho(H)\rho(G)$ matching the pullback convention~\eqref{eq:jet-action}, while additivity of the upper indices in $(d, j, l)$ and Vandermonde convolution confirm that each $\rho(G)$ is a graded $\mathbb{E}$-algebra automorphism of $\bigoplus_{d \ge 0}\mathcal{L}_{\widetilde{X}_i}(d)_{\tilde{v}_t}$. Thus $\mathcal{L}_{\widetilde{X}_i}(d)$ carries a well-defined $\SL_2(K_{\mathfrak{p}_i}) \times (\mathbb{Z}/2^\ell)^2$-equivariant structure compatible with restriction for both $t \in \{0, 1\}$, so~\eqref{eq:stalk} descends to a multiplicative family $\mathcal{L}_{X_{\mathfrak{p}}}(d)$.
\end{proof}

\subsection{Source map and the seed phase gate}\label{sec:witt}

We now carry out the Kaluza--Klein separation of variables on $X_{\mathfrak{p}}$. Cupping a base global section in the zero-mode sector with the pulled-back hyperplane cocycle $p_F^*\omega_F$ maps it into $H^2\bigl(X_{\mathfrak{p}}, \mathcal{L}_{X_{\mathfrak{p}}}(1)\bigr)$. Under iterated Pontryagin squaring $\mathfrak{P}^{\ell-1}$, all topological self-intersection takes place inside $F$, while the base section simply raises to a power. Integrating out the fiber and excited modes against a nonvanishing measure on $B_{\mathfrak{p}}$ then produces an order-$2^\ell$ seed phase gate on $X_0$.

Fix a weight $w \ge 1$ and a power of two $n_0 \ge b$ satisfying $n_0 w = p_0$. For each top cube $\sigma = (e_1, \dots, e_{2^\ell})$ of $B_{\mathfrak{p}}$, write $\vartheta_\sigma \coloneqq \vartheta_{e_1} \otimes \cdots \otimes \vartheta_{e_{2^\ell}}$ for the external tensor product of the frame-invariant edge elements $\vartheta_{e_i}$ from Section~\ref{sec:coupling}. Since $D_{i,b}^{(1,0)} = p_0 e_i$ and $\mathbb{E}\cdot\vartheta_{e_i}$ canonically embeds $\mathcal{L}_{\mathcal{T}_i}(p_0)_{e_i} \hookrightarrow \mathcal{L}_{\widetilde{X}_i}(1)_{\tilde{e}_i}$, placing $\varphi^{n_0}$ in the $(j, l) = (h, b - h)$ summand of the zero-mode sector $\mathcal{L}_{\widetilde{X}_i}(1)_{\tilde{v}_t}^{0}$ on each axis $i$ defines the \emph{zero-mode embedding}
\begin{align}
  \iota_0 : H^0\bigl(B_{\mathfrak{p}},\, \mathcal{L}_{B_{\mathfrak{p}}}(w)\bigr)
  \longrightarrow
  H^0\bigl(X_{\mathfrak{p}},\, \mathcal{L}_{X_{\mathfrak{p}}}(1)\bigr),
  \qquad
  \iota_0(\varphi)\big|_{\tilde{\sigma}} \;\coloneqq\; \varphi(\sigma)^{n_0}\,\vartheta_\sigma
\end{align}
on every top cube $\tilde{\sigma} = (\sigma, \sigma_F) \in X_{\mathfrak{p}}(2^\ell)$. Because $b \mid n_0$ and $\mathrm{u}^b = 0$ in characteristic $2$, we have $\varphi(\xi_{e,+} + \mathrm{u}\xi_{e,-})^{n_0} = \varphi(\xi_{e,+})^{n_0}$, and likewise $\varphi(\xi_{e,+}^\dagger + \mathrm{u}^\dagger\xi_{e,-}^\dagger)^{n_0\dagger} = \varphi(\xi_{e,+}^\dagger)^{n_0\dagger}$ modulo $(\mathrm{u}^\dagger)^b$. On each axis $i$ and incident edge $\tilde{e} = (e, a)$ over $e = (v_0, v_1)$, evaluating~\eqref{eq:direction-row} on $\phi_0 = \varphi^{n_0}$ and $\phi_1 = \varphi^{n_0}$ in the $(h, b - h)$-summands produces $\varphi(\xi_{e,+})^{n_0}\,\vartheta_e$ independently of $a \in \mathbb{Z}/2^\ell$, agreeing across both endpoints by the gluing law of Section~\ref{subsec:arith-base}. Hence $\iota_0(\varphi) \in Z^0\bigl(X_{\mathfrak{p}}, \mathcal{L}_{X_{\mathfrak{p}}}(1)\bigr)$ is independent of $F$, and because $n_0$ is a power of $2$ and $w e_i \le p_0 e_i \le q_i$, Definition~\ref{def:prs-bundle} shows that $\iota_0$ is an injective Frobenius-semilinear embedding. Cupping with $p_F^*\omega_F \in Z^2(X_{\mathfrak{p}}; \mathbb{Z})$ yields the \emph{source map}
\begin{align}
  H^0\bigl(B_{\mathfrak{p}},\, \mathcal{L}_{B_{\mathfrak{p}}}(w)\bigr)
  \xrightarrow{\makebox[3.2em]{$\scriptstyle\iota_0$}}
  H^0\bigl(X_{\mathfrak{p}},\, \mathcal{L}_{X_{\mathfrak{p}}}(1)\bigr)
  \xrightarrow{\makebox[3.2em]{$\scriptstyle p_F^*\omega_F \smile$}}
  H^2\bigl(X_{\mathfrak{p}},\, \mathcal{L}_{X_{\mathfrak{p}}}(1)\bigr),
\end{align}
which sends $\varphi$ to its \emph{source $2$-cocycle}
\begin{equation}\label{eq:source-class}
  \alpha_\varphi
  \;\coloneqq\;
  p_F^*\omega_F \;\smile\; \iota_0(\varphi)
  \;\in\; Z^2\bigl(X_{\mathfrak{p}},\, \mathcal{L}_{X_{\mathfrak{p}}}(1)\bigr),
\end{equation}
which is a cocycle by~\eqref{eq:cup-leibniz} since $\delta p_F^*\omega_F = 0$ and $\delta\iota_0(\varphi) = 0$.

To lift these characteristic-$2$ classes to top degree modulo $2^\ell$, apply the graded Witt functor of Section~\ref{subsec:witt} to $\mathcal{L}_{X_{\mathfrak{p}}}(d)$. This yields the length-$s$ Witt sheaves $W_s\mathcal{L}_{X_{\mathfrak{p}}}(d)$ on $X_{\mathfrak{p}}$ for $1 \le s \le \ell$ and $d \ge 0$, equipped with bilinear multiplications $W_s\mathcal{L}_{X_{\mathfrak{p}}}(d_1) \times W_s\mathcal{L}_{X_{\mathfrak{p}}}(d_2) \to W_s\mathcal{L}_{X_{\mathfrak{p}}}(d_1 + d_2)$~\cite{Tanaka}. For $1 \le s < \ell$ and $\widetilde{x} \in C^{2^s}\bigl(X_{\mathfrak{p}}, W_{s+1}\mathcal{L}_{X_{\mathfrak{p}}}(2^{s-1})\bigr)$, define the cochain-level \emph{Pontryagin square}
\begin{equation}\label{eq:pw-op}
  \mathfrak{P}(\widetilde{x})
  \;\coloneqq\;
  \widetilde{x} \smile \widetilde{x} + \widetilde{x} \smile_1 \delta\widetilde{x}
  \;\in\;
  C^{2^{s+1}}\bigl(X_{\mathfrak{p}},\, W_{s+1}\mathcal{L}_{X_{\mathfrak{p}}}(2^s)\bigr).
\end{equation}

\begin{proposition}[Properties of the Pontryagin square]\label{prop:witt-op}
\leavevmode
\begin{enumerate}
\item For each $1 \le s < \ell$, if $x = \operatorname{pr}_s(\widetilde{x})$ is a cocycle, then $\mathfrak{P}(\widetilde{x})$ is a cocycle whose cohomology class depends only on $[x]$. Hence \eqref{eq:pw-op} induces a well-defined map
\begin{align}
  \mathfrak{P} : H^{2^s}\bigl(X_{\mathfrak{p}},\, W_s\mathcal{L}_{X_{\mathfrak{p}}}(2^{s-1})\bigr)
  \longrightarrow
  H^{2^{s+1}}\bigl(X_{\mathfrak{p}},\, W_{s+1}\mathcal{L}_{X_{\mathfrak{p}}}(2^s)\bigr),
  \qquad
  \mathfrak{P}([x]) \;\coloneqq\; [\mathfrak{P}(\widetilde{x})].
\end{align}
\item If $\alpha_1,\dots,\alpha_k \in Z^2\bigl(X_{\mathfrak{p}}, \mathcal{L}_{X_{\mathfrak{p}}}(1)\bigr)$ admit cocycle lifts $\widetilde{\alpha}_1,\dots,\widetilde{\alpha}_k \in Z^2\bigl(X_{\mathfrak{p}}, W_\ell\mathcal{L}_{X_{\mathfrak{p}}}(1)\bigr)$ with $\operatorname{pr}_1(\widetilde{\alpha}_i) = \alpha_i$, then for all $\lambda_1,\dots,\lambda_k \in \mathbb{E}$,
\begin{equation}\label{eq:witt-power}
  \mathfrak{P}^{\ell-1}\!\left(\sum_{i=1}^k \lambda_i [\alpha_i]\right)
  \;=\;
  \left(\sum_{i=1}^k \widehat{\lambda}_i\,[\widetilde{\alpha}_i]\right)^{2^{\ell-1}}
  \;\in\; H^{2^\ell}\bigl(X_{\mathfrak{p}},\, W_\ell\mathcal{L}_{X_{\mathfrak{p}}}(2^{\ell-1})\bigr).
\end{equation}
\end{enumerate}
\end{proposition}
\begin{proof}
Fix $1 \le s < \ell$. By Section~\ref{subsec:witt}, the truncation kernel
\begin{align}
  K_s
  \;\coloneqq\;
  \ker\bigl(\operatorname{pr}_s : W_{s+1}\mathcal{L}_{X_{\mathfrak{p}}}(2^{s-1}) \to W_s\mathcal{L}_{X_{\mathfrak{p}}}(2^{s-1})\bigr)
  \;=\; \bigl\{(0,\dots,0,u) : u \in \mathcal{L}_{X_{\mathfrak{p}}}(2^{2s-1})\bigr\}
\end{align}
is the weight-$2^{s-1}$ homogeneous component of the square-zero $2$-torsion ideal $\ker(\operatorname{pr}_s)$ in the graded Witt sheaf, so $2 K_s = 0$ and any cup or cup-$1$ product of two $K_s$-valued cochains vanishes.

For any cocycle $x \in Z^{2^s}\bigl(X_{\mathfrak{p}}, W_s\mathcal{L}_{X_{\mathfrak{p}}}(2^{s-1})\bigr)$ and lift $\widetilde{x}$ with $\operatorname{pr}_s(\widetilde{x}) = x$, the coboundary $\delta\widetilde{x}$ takes values in $K_s$. Since $\deg\widetilde{x} = 2^s$ is even, \eqref{eq:cup-leibniz} and \eqref{eq:cup1} yield
\begin{align}
\begin{aligned}
  \delta\mathfrak{P}(\widetilde{x})
  &\;=\; (\delta\widetilde{x} \smile \widetilde{x} + \widetilde{x} \smile \delta\widetilde{x}) + (\delta\widetilde{x} \smile \widetilde{x} - \widetilde{x} \smile \delta\widetilde{x} - \delta\widetilde{x} \smile_1 \delta\widetilde{x}) \\
  &\;=\; 2(\delta\widetilde{x} \smile \widetilde{x}) - \delta\widetilde{x} \smile_1 \delta\widetilde{x} \;=\; 0,
\end{aligned}
\end{align}
so $\mathfrak{P}(\widetilde{x})$ is a cocycle.

To check lift independence, any other lift of $x$ has the form $\widetilde{x} + z$ with $z \in C^{2^s}(X_{\mathfrak{p}}, K_s)$. Since $z$, $\delta z$, and $\delta\widetilde{x}$ all take values in $K_s$, all products among them vanish and signs coincide on $K_s$-valued cochains, so \eqref{eq:cup1} gives
\begin{align}
  \mathfrak{P}(\widetilde{x} + z) - \mathfrak{P}(\widetilde{x})
  \;=\; \widetilde{x} \smile z + z \smile \widetilde{x} + \widetilde{x} \smile_1 \delta z
  \;=\; \delta(\widetilde{x} \smile_1 z).
\end{align}

To check coboundary independence, replace $x$ by $x + \delta y$ with $y \in C^{2^s-1}\bigl(X_{\mathfrak{p}}, W_s\mathcal{L}_{X_{\mathfrak{p}}}(2^{s-1})\bigr)$, and pick a lift $\widetilde{y} \in C^{2^s-1}\bigl(X_{\mathfrak{p}}, W_{s+1}\mathcal{L}_{X_{\mathfrak{p}}}(2^{s-1})\bigr)$ of $y$. Then $\widetilde{x} + \delta\widetilde{y}$ lifts $x + \delta y$ and has the same coboundary $\delta\widetilde{x} \in C^{2^s+1}(X_{\mathfrak{p}}, K_s)$. Since $\deg\widetilde{y} = 2^s - 1$ is odd, \eqref{eq:cup-leibniz} gives
\begin{align}
  \delta(\widetilde{y} \smile \widetilde{x} + \widetilde{x} \smile \widetilde{y} + \widetilde{y} \smile \delta\widetilde{y})
  \;=\; \delta\widetilde{y} \smile \widetilde{x} + \widetilde{x} \smile \delta\widetilde{y} + \delta\widetilde{y} \smile \delta\widetilde{y} + \delta\widetilde{x} \smile \widetilde{y} - \widetilde{y} \smile \delta\widetilde{x},
\end{align}
while \eqref{eq:cup1} and $2(\delta\widetilde{x}) = 0$ give
\begin{align}
  \delta(\widetilde{y} \smile_1 \delta\widetilde{x})
  \;=\; -\delta\widetilde{x} \smile \widetilde{y} - \widetilde{y} \smile \delta\widetilde{x} - \delta\widetilde{y} \smile_1 \delta\widetilde{x}
  \;=\; -\delta\widetilde{x} \smile \widetilde{y} + \widetilde{y} \smile \delta\widetilde{x} + \delta\widetilde{y} \smile_1 \delta\widetilde{x}.
\end{align}
Adding these two identities yields
\begin{align}
  \mathfrak{P}(\widetilde{x} + \delta\widetilde{y}) - \mathfrak{P}(\widetilde{x})
  \;=\; \delta\bigl(\widetilde{y} \smile \widetilde{x} + \widetilde{x} \smile \widetilde{y} + \widetilde{y} \smile \delta\widetilde{y} + \widetilde{y} \smile_1 \delta\widetilde{x}\bigr),
\end{align}
proving part~(1).

For part~(2), set $\widetilde{\alpha} \coloneqq \sum_{i=1}^k \widehat{\lambda}_i\,\widetilde{\alpha}_i \in Z^2\bigl(X_{\mathfrak{p}}, W_\ell\mathcal{L}_{X_{\mathfrak{p}}}(1)\bigr)$, so $\operatorname{pr}_1(\widetilde{\alpha}) = \sum_{i=1}^k \lambda_i \alpha_i$. For each $1 \le s < \ell$, the cup power $\widetilde{\alpha}^{2^{s-1}}$ is a cocycle by \eqref{eq:cup-leibniz}, hence its truncation $\operatorname{pr}_{s+1}(\widetilde{\alpha}^{2^{s-1}})$ is a cocycle lift of $\operatorname{pr}_s(\widetilde{\alpha}^{2^{s-1}})$ to $W_{s+1}$. The $\smile_1\delta$ term in \eqref{eq:pw-op} therefore vanishes at every step, and induction on $s$ gives $\mathfrak{P}^s\bigl(\sum_{i=1}^k \lambda_i[\alpha_i]\bigr) = \bigl[\operatorname{pr}_{s+1}(\widetilde{\alpha}^{2^s})\bigr]$. Setting $s = \ell - 1$ yields \eqref{eq:witt-power}.
\end{proof}

To evaluate the iterated Pontryagin square on arbitrary physical cochains as well as cocycles, choose an $\mathbb{F}_2$-basis $\{e_1,\dots,e_N\}$ of $C^2\bigl(X_{\mathfrak{p}}, \mathcal{L}_{X_{\mathfrak{p}}}(1)\bigr)$ compatible with the stalk decomposition, and fix a length-$\ell$ Witt lift $\widetilde{e}_i \in C^2\bigl(X_{\mathfrak{p}}, W_\ell\mathcal{L}_{X_{\mathfrak{p}}}(1)\bigr)$ of each basis vector. For any bitstring $y = (y_1,\dots,y_N) \in \{0,1\}^N$ representing $\sum_{i=1}^N y_i e_i \in C^2\bigl(X_{\mathfrak{p}}, \mathcal{L}_{X_{\mathfrak{p}}}(1)\bigr)$, define $A_1(y),\dots,A_\ell(y)$ recursively in $W_\ell$ by
\begin{equation}\label{eq:cochain-pw}
  A_1(y) \;\coloneqq\; \sum_{i=1}^N y_i \widetilde{e}_i,
  \qquad
  A_{s+1}(y) \;\coloneqq\; A_s(y) \smile A_s(y) + A_s(y) \smile_1 \delta A_s(y)
  \quad (1 \le s < \ell),
\end{equation}
treating each $y_i \in \{0,1\}$ as an integer. Since $\smile$, $\smile_1$, and $\delta$ are $\mathbb{Z}$-bilinear or $\mathbb{Z}$-linear and commute with the truncation homomorphisms $\operatorname{pr}_{s+1}$, induction on $s$ shows that $A_\ell(y) \in C^{2^\ell}\bigl(X_{\mathfrak{p}}, W_\ell\mathcal{L}_{X_{\mathfrak{p}}}(2^{\ell-1})\bigr)$ is a polynomial of degree at most $2^{\ell-1}$ in the integer bits $y_1,\dots,y_N$ and represents $\mathfrak{P}^{\ell-1}([y])$ whenever $y$ is a cocycle.

In particular, writing $\widehat{\iota}_0(\varphi)$ for the Teichm\"uller lift of $\iota_0(\varphi)$, each source cocycle $\alpha_\varphi = p_F^*\omega_F \smile \iota_0(\varphi)$ admits the explicit \emph{cocycle lift}
\begin{equation}\label{eq:closed-lift}
  \widetilde{\alpha}_\varphi
  \;\coloneqq\;
  p_F^*\omega_F \;\smile\; \widehat{\iota}_0(\varphi)
  \;\in\; Z^2\bigl(X_{\mathfrak{p}},\, W_\ell\mathcal{L}_{X_{\mathfrak{p}}}(1)\bigr),
\end{equation}
which is a cocycle since $\delta p_F^*\omega_F = 0$ and $\delta\widehat{\iota}_0(\varphi) = 0$ by naturality of the Teichm\"uller lift.

To build a cohomology-invariant top-degree functional on $H^{2^\ell}\bigl(X_{\mathfrak{p}}, W_\ell\mathcal{L}_{X_{\mathfrak{p}}}(2^{\ell-1})\bigr)$, we first construct global reference sections $\Theta, \bar{\Theta} \in H^0\bigl(B_0, \mathcal{L}_{B_0}(1)\bigr)$ and use them to define a measure $\mu_{B_{\mathfrak{p}}}$ on $B_{\mathfrak{p}}$.

Recall from Section~\ref{subsec:arith-base} that each walking place $\mathfrak{p}_i$ has even degree $m_i = 2\nu(M + 2i)$ and weight $e_i = (q_i - 1)/(2^\nu + 1)$. Expanding $e_i$ in base $2$ singles out the half-orbit $J_i \coloneqq \{0 \le a < m_i : a \bmod 2\nu < \nu\}$, which satisfies $\sum_{a \in J_i} 2^a = e_i$ and $J_i + m_i/2 \equiv (\mathbb{Z}/m_i)\setminus J_i \pmod{m_i}$. Under the splitting $\iota$ of Section~\ref{subsec:arith-base}, the quaternion generator $J$ acts by $M_J(x) \coloneqq \bigl(\begin{smallmatrix} 0 & 1 \\ x & 0 \end{smallmatrix}\bigr)$. Extending the Frobenius map $\Fr$ to $\mathbb{E}(x)$ by squaring constants and fixing $x$, the commutation relation $Ja = \bar{a}J$ yields the intertwining identity
\begin{equation}\label{eq:MJ-intertwine}
  \iota(\gamma)\, M_J \;=\; M_J\,\Fr\bigl(\iota(\gamma)\bigr)
\end{equation}
for every $\gamma \in D$. Fixing a root $y_{i,0} \in \mathbb{F}_{q_i}$ of $\mathfrak{p}_i(x)$, the completion-level transport operator
\begin{equation}\label{eq:T-tilde}
  \widetilde{T}_{i,a} \;\coloneqq\; M_J(x)^{a\bmod 2}\,\Fr^a
\end{equation}
strictly intertwines $\iota(\gamma)$ on local completions and lattices at the $a$-th Frobenius conjugate $y_{i,a} \coloneqq y_{i,0}^{2^a}$ by~\eqref{eq:MJ-intertwine}, while its residue specialization $T_{i,a} \coloneqq M_J(y_{i,a})^{a\bmod 2}\,\Fr^a$ transports regular residue spinors $G_0$-equivariantly to $y_{i,a}$.

Across all walking places, the half-orbits $J_i$ select $2g_0 \coloneqq \sum_{i=1}^{2^\ell}|J_i| = \nu b_0$ nodes, where $b_0 \coloneqq \sum_{i=1}^{2^\ell}(M + 2i)$. Let $v_* = \bigl([\mathcal{O}_{\mathfrak{p}_1}^2], \dots, [\mathcal{O}_{\mathfrak{p}_{2^\ell}}^2]\bigr)$ be the standard all-zero vertex of $\widetilde{B}$. For any top cube $\sigma_0 = (e_1, \dots, e_{2^\ell})$ containing $v_*$, write $(u_{i,a}, v_{i,a})^\top \coloneqq T_{i,a}\xi_{e_i,+}$ for $a \in J_i$, and define the two $2g_0 \times 2g_0$ determinants
\begin{equation}\label{eq:theta-def}
  \Theta(\sigma_0)
  \;\coloneqq\;
  \det\!\bigl(y_{i,a}^j v_{i,a},\; y_{i,a}^j u_{i,a}\bigr)_{\substack{1 \le i \le 2^\ell,\; a \in J_i \\ 0 \le j < g_0}},
  \qquad
  \bar{\Theta}(\sigma_0)
  \;\coloneqq\;
  \det\!\bigl(y_{i,a}^j v_{i,a},\; y_{i,a}^{j+1} u_{i,a}\bigr)_{\substack{1 \le i \le 2^\ell,\; a \in J_i \\ 0 \le j < g_0}},
\end{equation}
which are independent of row and column ordering in characteristic $2$. To extend these to every top cube $\sigma$ of $\widetilde{B}$, pick $\gamma = a + bJ \in G_0$ mapping $v_*$ to the all-zero vertex of $\sigma$ and set
\begin{equation}\label{eq:theta-extend}
\begin{aligned}
  \Theta(\sigma) &\;\coloneqq\; \chi(\gamma)\,\Theta(\gamma^{-1}\sigma),
  &
  \bar{\Theta}(\sigma) &\;\coloneqq\; \bar{\chi}(\gamma)\,\bar{\Theta}(\gamma^{-1}\sigma), \\
  \chi(\gamma) &\;\coloneqq\; \frac{\bar{a}(0)}{\bar{a}(\infty)},
  &
  \bar{\chi}(\gamma) &\;\coloneqq\; \frac{a(0)}{a(\infty)}.
\end{aligned}
\end{equation}
As verified in Proposition~\ref{prop:det-sections}, \eqref{eq:theta-extend} is independent of $\gamma$ and defines global sections $\Theta, \bar{\Theta} \in H^0\bigl(B_0, \mathcal{L}_{B_0}(1)\bigr)$, the non-Archimedean counterparts of chiral fermion determinants on $\mathbb{P}^1$, whose product $\mathcal{N} \coloneqq \Theta\bar{\Theta}$ plays the role of a squared-modulus density.

Define the \emph{base measure} $\mu_{B_0} : B_0(2^\ell) \to W_\ell(\mathbb{E})$ as the Teichm\"uller lift
\begin{equation}\label{eq:base-measure}
  \mu_{B_0}(\sigma) \;\coloneqq\; \widehat{\mathcal{N}}(\sigma)^{\,2^{\nu - 1} + 1} \;\in\; W_\ell(\mathbb{E}),
\end{equation}
and pull it back along $\pi_{\mathfrak{p}} : B_{\mathfrak{p}} \to B_0$ to $\mu_{B_{\mathfrak{p}}} \coloneqq \pi_{\mathfrak{p}}^*\mu_{B_0}$ on $B_{\mathfrak{p}}(2^\ell)$. For any function $f : B_{\mathfrak{p}}(2^\ell) \to W_\ell(\mathbb{E})$, its \emph{base integral} is
\begin{equation}\label{eq:base-integral}
  \int_{B_{\mathfrak{p}}} f\, d\mu_{B_{\mathfrak{p}}}
  \;\coloneqq\;
  \sum_{\sigma \in B_{\mathfrak{p}}(2^\ell)} f(\sigma)\,\mu_{B_{\mathfrak{p}}}(\sigma)
  \;=\;
  \sum_{\sigma \in B_{\mathfrak{p}}(2^\ell)} f(\sigma)\,\mu_{B_0}\bigl(\pi_{\mathfrak{p}}(\sigma)\bigr).
\end{equation}
Multiplying $\mu_{B_0}$ by $\widehat{\mathcal{N}}^{\,2^{\nu - 1}}$ gives the $G_0$-invariant density $\widehat{\mathcal{N}}^{\,2^\nu + 1}$, whose sum over $B_0(2^\ell)$ is a unit in $W_\ell(\mathbb{E})$ (Proposition~\ref{prop:det-sections}). More generally, to balance the base weight $2^{2\ell-2} p_0$ of a top-degree class on $B_{\mathfrak{p}}$ while projecting onto individual sectors of the fiber, we call $g : B_{\mathfrak{p}}(2^\ell) \to W_\ell(\mathbb{E})$ an \emph{admissible base multiplier} if it is a $W_\ell(\mathbb{E})$-linear combination of products $\prod_j \widehat{g}_j^{\,2^{\ell-1} b\, d_j}$ with $g_j \in H^0\bigl(B_{\mathfrak{p}}, \mathcal{L}_{B_{\mathfrak{p}}}(w_j)\bigr)$ and integers $d_j \ge 0$ satisfying $2^{\ell-1} b \sum_j d_j w_j = 2^\nu - 2^{2\ell-2} p_0$.

Lifting the base integral~\eqref{eq:base-integral} to the total space $X_{\mathfrak{p}} = B_{\mathfrak{p}} \times_{I^{2^\ell}} F$ meets an immediate geometric obstruction: on each top cell $(\sigma, \sigma_F) \in X_{\mathfrak{p}}(2^\ell) = B_{\mathfrak{p}}(2^\ell) \times F(2^\ell)$, stalks of $C^{2^\ell}\bigl(X_{\mathfrak{p}}, W_\ell\mathcal{L}_{X_{\mathfrak{p}}}(2^{\ell-1})\bigr)$ are polynomials in the local jet variables at the endpoints of $\sigma$ transforming under the M\"obius frame changes of Section~\ref{sec:coupling}, while a coboundary $\delta y$ mixes zero modes with excited Kaluza--Klein modes ($s \ge 1$). For a fixed top cube $\sigma = (e_1, \dots, e_{2^\ell}) \in B_{\mathfrak{p}}(2^\ell)$, write $(\mathrm{u}_{i,0}, \mathrm{v}_{i,0}) \coloneqq (\mathrm{u}_i, \mathrm{v}_i)$ at the type-$0$ endpoint and $(\mathrm{u}_{i,1}, \mathrm{v}_{i,1}) \coloneqq (\mathrm{u}_i^\dagger, \mathrm{v}_i^\dagger)$ at the type-$1$ endpoint of $e_i$ ($1 \le i \le 2^\ell$, $t \in \{0, 1\}$), and work in the formal Laurent series ring $W_\ell(\mathbb{E})[[\mathrm{u}_{i,t}, \mathrm{v}_{i,t}]][\mathrm{u}_{i,t}^{-1}, \mathrm{v}_{i,t}^{-1}]$ with formal differentials $d\mathrm{u}_{i,t}\, d\mathrm{v}_{i,t}$. Deforming the spinor determinants inside $\mu_{B_{\mathfrak{p}}}(\sigma)$ along the local jet directions lifts $\mu_{B_{\mathfrak{p}}}(\sigma)$ to a Laurent polynomial $\widetilde{\mu}_{B_{\mathfrak{p}}}(\sigma) \in W_\ell(\mathbb{E})[\mathrm{u}_{i,t}, \mathrm{v}_{i,t}, \mathrm{v}_{i,t}^{-1}]$ with constant term $\mu_{B_{\mathfrak{p}}}(\sigma)$, given explicitly by~\eqref{eq:tilde-mu} below once the lattice-system realization of $\Theta, \bar{\Theta}$ is in place. Write $\mu_F : F(2^\ell) \to \mathbb{Z}/2^\ell$ for the $\mathbb{Z}/2^\ell$-valued \emph{fiber measure} given by the coefficients of the fundamental cycle $[F] = \sum_{\sigma_F \in F(2^\ell)} \mu_F(\sigma_F)\,\sigma_F$ of~\eqref{eq:F-cycle}. Combining $\widetilde{\mu}_{B_{\mathfrak{p}}}$ and $\mu_F$ defines the \emph{total-space product measure} on $X_{\mathfrak{p}}(2^\ell) = B_{\mathfrak{p}}(2^\ell) \times F(2^\ell)$ as the top-degree formal Laurent differential
\begin{equation}\label{eq:total-measure}
  \mu_{X_{\mathfrak{p}}}(\sigma, \sigma_F)
  \;\coloneqq\;
  \frac{\widetilde{\mu}_{B_{\mathfrak{p}}}(\sigma)\,\mu_F(\sigma_F)}{\vartheta_\sigma^{\,2^{2\ell - 2}}}
  \prod_{i=1}^{2^\ell}\prod_{t=0}^{1}
  \frac{d\mathrm{u}_{i,t}\, d\mathrm{v}_{i,t}}{\mathrm{u}_{i,t}\,\mathrm{v}_{i,t}}.
\end{equation}
For any $z = (z_0,\dots,z_{\ell-1}) \in C^{2^\ell}\bigl(X_{\mathfrak{p}}, W_\ell\mathcal{L}_{X_{\mathfrak{p}}}(2^{\ell-1})\bigr)$ and admissible base multiplier $g$, let $\widetilde{w}_{\ell-1}(z) \coloneqq \sum_{j=0}^{\ell-1} 2^j\,\widetilde{z}_j^{\,2^{\ell-1-j}}$ be the lifted last ghost polynomial (Section~\ref{subsec:witt}) evaluated on coefficientwise lifts $\widetilde{z}_j$ to $W_\ell(\mathbb{E})$. The \emph{total-space integral} of $g\, z$ against $\mu_{X_{\mathfrak{p}}}$ is then
\begin{equation}\label{eq:total-integral}
  \int_{X_{\mathfrak{p}}} g\, z\, d\mu_{X_{\mathfrak{p}}}
  \;\coloneqq\;
  \sum_{(\sigma, \sigma_F) \in B_{\mathfrak{p}}(2^\ell) \times F(2^\ell)}
  \operatorname{Res}_{\mathrm{u}, \mathrm{v} = 0}\!\Bigl(g(\sigma)\,\widetilde{w}_{\ell-1}\bigl(z(\sigma, \sigma_F)\bigr)\, \mu_{X_{\mathfrak{p}}}(\sigma, \sigma_F)\Bigr),
\end{equation}
where the formal residue $\operatorname{Res}_{\mathrm{u}, \mathrm{v} = 0}$ extracts the coefficient of $\prod_{i=1}^{2^\ell}\prod_{t=0}^{1} \mathrm{u}_{i,t}^{-1}\mathrm{v}_{i,t}^{-1}\, d\mathrm{u}_{i,t}\, d\mathrm{v}_{i,t}$. This yields the top-degree functional completing the composite
\[
  H^2\bigl(X_{\mathfrak{p}}, \mathcal{L}_{X_{\mathfrak{p}}}(1)\bigr)
  \xrightarrow{\makebox[1.5em]{$\scriptstyle\mathfrak{P}$}}
  H^4\bigl(X_{\mathfrak{p}}, W_2\mathcal{L}_{X_{\mathfrak{p}}}(2)\bigr)
  \xrightarrow{\makebox[1.5em]{$\scriptstyle\mathfrak{P}$}}
  \cdots
  \xrightarrow{\makebox[1.5em]{$\scriptstyle\mathfrak{P}$}}
  H^{2^\ell}\bigl(X_{\mathfrak{p}}, W_\ell\mathcal{L}_{X_{\mathfrak{p}}}(2^{\ell-1})\bigr)
  \xrightarrow{\makebox[3.4em]{$\scriptstyle\int_{X_{\mathfrak{p}}}\!g\,d\mu_{X_{\mathfrak{p}}}$}}
  W_\ell(\mathbb{E}).
\]

\begin{theorem}[Cohomology-invariant integration and Kaluza--Klein reduction]\label{prop:readout}
Assume that the vanishing and truncation orders $h, b$ of Section~\ref{sec:coupling} and the parameter $\nu$ satisfy $h \ge 2^{2\ell+1}$, $b \ge 2^{3\ell} h$, and $2^\nu > 2^{3\ell+5} b$. Then for every admissible base multiplier $g$, the total-space integral~\eqref{eq:total-integral} against the product measure~\eqref{eq:total-measure} satisfies:
\begin{enumerate}
\item \emph{Well-definedness:} the total-space integral~\eqref{eq:total-integral} is independent of all chosen lifts and spin frames, defining an additive, $\Fr^{\ell-1}$-semilinear functional $C^{2^\ell}\bigl(X_{\mathfrak{p}}, W_\ell\mathcal{L}_{X_{\mathfrak{p}}}(2^{\ell-1})\bigr) \to W_\ell(\mathbb{E})$.
\item \emph{Cohomology invariance:} $\int_{X_{\mathfrak{p}}} g\,(\delta y)\, d\mu_{X_{\mathfrak{p}}} = 0$ for every $y \in C^{2^\ell - 1}\bigl(X_{\mathfrak{p}}, W_\ell\mathcal{L}_{X_{\mathfrak{p}}}(2^{\ell-1})\bigr)$, so the integral descends to an invariant functional on $H^{2^\ell}\bigl(X_{\mathfrak{p}}, W_\ell\mathcal{L}_{X_{\mathfrak{p}}}(2^{\ell-1})\bigr)$.
\item \emph{Fiber integration:} for any $\varphi_1,\dots,\varphi_{2^{\ell-1}} \in H^0\bigl(B_{\mathfrak{p}}, \mathcal{L}_{B_{\mathfrak{p}}}(w)\bigr)$ with $b \mid n_0$, $n_0 w = p_0$, and cocycle lifts $\widetilde{\alpha}_i \coloneqq \widetilde{\alpha}_{\varphi_i}$ from~\eqref{eq:closed-lift},
\begin{equation}\label{eq:readout-ordered}
  \int_{X_{\mathfrak{p}}} g\,\widetilde{\alpha}_1\cdots\widetilde{\alpha}_{2^{\ell-1}}\, d\mu_{X_{\mathfrak{p}}}
  \;=\;
  \int_{B_{\mathfrak{p}}} g \prod_{a=1}^{2^{\ell-1}} \widehat{\varphi}_a^{\,2^{\ell-1} n_0}\, d\mu_{B_{\mathfrak{p}}}.
\end{equation}
\end{enumerate}
\end{theorem}

\begin{corollary}[Logical $R_\ell$ seed phase gate on $X_0$]\label{cor:single-seed}
Under the parameter bounds of Theorem~\ref{prop:readout}, assume further that $2^{2\ell-2} p_0 \le 2^{\nu - 1}$, set $\alpha \coloneqq \alpha_{\Theta^w}$, and let $g$ be the Teichm\"uller lift of $\Theta^{2^{\nu - 1} - 2^{2\ell-2} p_0}\bar{\Theta}^{2^{\nu - 1}}$. Using the cochain representative $A_\ell(y)$ of~\eqref{eq:cochain-pw}, composing the cochain-level map
\begin{equation}\label{eq:seed-integral}
  C^2\bigl(X_0, \mathcal{L}_{X_0}(1)\bigr) \longrightarrow W_\ell(\mathbb{E}),
  \qquad
  y \;\longmapsto\; \int_{X_0} g\, A_\ell(y)\, d\mu_{X_0}
\end{equation}
with a $\mathbb{Z}/2^\ell$-linear functional $W_\ell(\mathbb{E}) \to \mathbb{Z}/2^\ell$ sending the unit~\eqref{eq:seed-unit} to $1 \pmod{2^\ell}$ yields a cohomology invariant $C^2\bigl(X_0, \mathcal{L}_{X_0}(1)\bigr) \to \mathbb{Z}/2^\ell$ sending $0 \mapsto 0$ and $\alpha \mapsto 1$, inducing a logical $R_\ell$ gate on $X_0$.
\end{corollary}
\begin{proof}
By Proposition~\ref{prop:witt-op} and Theorem~\ref{prop:readout}(2), on cocycles $y \in Z^2\bigl(X_0, \mathcal{L}_{X_0}(1)\bigr)$ the map~\eqref{eq:seed-integral} agrees with $\int_{X_0} g\,\mathfrak{P}^{\ell-1}([y])\, d\mu_{X_0}$ and depends only on $[y]$. Since $2^{\ell-1} b$ divides $2^{\nu - 1}$ and $2^{2\ell-2} p_0$, $g$ is an admissible base multiplier, so Proposition~\ref{prop:witt-op}, Theorem~\ref{prop:readout}, and Proposition~\ref{prop:det-sections} below give
\begin{equation}\label{eq:seed-unit}
  \int_{X_0} g\,\mathfrak{P}^{\ell-1}([\alpha])\, d\mu_{X_0}
  \;=\;
  \int_{B_0} \widehat{\mathcal{N}}^{\,2^{\nu - 1}}\, d\mu_{B_0}
  \;\in\; W_\ell(\mathbb{E})^\times.
\end{equation}
Because~\eqref{eq:seed-unit} is a unit in the free $\mathbb{Z}/2^\ell$-module $W_\ell(\mathbb{E})$, there exists a $\mathbb{Z}/2^\ell$-linear functional $W_\ell(\mathbb{E}) \to \mathbb{Z}/2^\ell$ mapping it to $1 \pmod{2^\ell}$, inducing $R_\ell$ on $\operatorname{span}\{\ket{0}_L, \ket{[\alpha]}_L\}$.
\end{proof}

\paragraph{Technical details and proof of Theorem~\ref{prop:readout}.}
We now prove that $\Theta$ and $\bar{\Theta}$ are global sections and that the base integral~\eqref{eq:base-unit-mod2} is a unit, construct the jet lift $\widetilde{\mu}_{B_{\mathfrak{p}}}$ in~\eqref{eq:total-measure}, and prove Theorem~\ref{prop:readout}.

\begin{proposition}[Determinant sections and base integral]\label{prop:det-sections}
Formula~\eqref{eq:theta-extend} is independent of $\gamma$ and defines global sections $\Theta, \bar{\Theta} \in H^0\bigl(B_0, \mathcal{L}_{B_0}(1)\bigr)$, and the base measure satisfies
\begin{equation}\label{eq:base-unit-mod2}
  \int_{B_0} \widehat{\mathcal{N}}^{\,2^{\nu - 1}}\, d\mu_{B_0}
  \;=\;
  \sum_{\sigma \in B_0(2^\ell)} \widehat{\mathcal{N}}(\sigma)^{\,2^\nu + 1}
  \;\in\; W_\ell(\mathbb{E})^\times.
\end{equation}
\end{proposition}
\begin{proof}
Since every $\gamma = a + bJ \in G_0$ has $b$ regular at $0$ and vanishing at $\infty$, both $\chi$ and $\bar{\chi}$ in~\eqref{eq:theta-extend} are homomorphisms $G_0 \to \mathbb{F}_4^\times$ that are trivial on $\Gamma_0$ and on $\operatorname{Stab}_{G_0}(v_*) = \mathbb{F}_4^\times$. Moreover, by~\eqref{eq:MJ-intertwine}, each $\lambda \in \mathbb{F}_4^\times$ acts on $(u_{i,a}, v_{i,a})$ as $(\lambda u_{i,a}, \bar{\lambda} v_{i,a})$, scaling the two $g_0$-column blocks of~\eqref{eq:theta-def} by $\bar{\lambda}^{g_0}$ and $\lambda^{g_0}$ with product $(\lambda\bar{\lambda})^{g_0} = 1$. Hence~\eqref{eq:theta-extend} is independent of the choice of $\gamma$ and descends to $B_0$.

To check vertex gluing, we interpret $\Theta$ and $\bar{\Theta}$ as relative determinants of lattice systems on $\mathbb{P}^1_{\mathbb{E}}$. Given any lattice system $V$ and an effective divisor $D'$ large enough that $U = \mathcal{O}(D')^2$ contains $V$, let $H(U)$ be the space of rational vectors in $\mathbb{E}(x)^2$ with poles bounded by $D'$, and set
\begin{align}
  \mathscr{D}(V) \;\coloneqq\; \det H(U)^* \otimes \det(U/V).
\end{align}
Enlarging $U$ to $U'$ induces $H(U')/H(U) \xrightarrow{\sim} U'/U$, so $\mathscr{D}(V)$ is independent of $U$ and carries a canonical $\GL_2(\mathbb{E}(x))$-action. Whenever two lattice systems $V, V'$ contain a common sublattice $N$, exact sequences give canonical transitive identifications $\mathscr{D}(V) = \mathscr{D}(V') \otimes \det(V'/N) \otimes \det(V/N)^*$, without sign ambiguity in characteristic $2$. On a full Frobenius orbit of $\mathfrak{p}_i$, tensoring transported $\mathbb{F}_{q_i}$-volume bases of $L/L'$ across all $m_i$ nodes yields a canonical relative basis, because rescaling by $\lambda \in \mathbb{F}_{q_i}^\times$ multiplies the product by $\lambda^{q_i - 1} = 1$.

Set $V_*^\Theta \coloneqq \mathcal{O}_{\mathbb{P}^1}((g_0 - 1)\infty)^2$ and $V_*^{\bar{\Theta}} \coloneqq \operatorname{diag}(1, x)\, V_*^\Theta = M_J\Fr(V_*^\Theta)$, with global polynomial spaces $H_*^\Theta \coloneqq \operatorname{span}\{x^j e_1, x^j e_2 : 0 \le j < g_0\}$ and $H_*^{\bar{\Theta}} \coloneqq \operatorname{span}\{x^j e_1, x^{j+1} e_2 : 0 \le j < g_0\}$. For a top cube $\sigma = (e_1, \dots, e_{2^\ell})$ of $\widetilde{B}$ with edge lattice chains $\mathfrak{p}_i L_{0,i} \subsetneq L_{1,i} \subsetneq L_{0,i}$, let $V_\sigma^\Theta$ and $V_\sigma^{\bar{\Theta}}$ agree with $V_*^\Theta$ and $V_*^{\bar{\Theta}}$ outside the walking places and equal $\widetilde{T}_{i,a} L_{1,i}$ for $a \in J_i$ and $\widetilde{T}_{i,a} L_{0,i}$ for $a \notin J_i$ at each conjugate node $y_{i,a}$. Replacing $\mathcal{O}_{\mathfrak{p}_i}^2$ by $\widetilde{T}_{i,a} L_{0,i}$ has relative index $0$, while stepping down to $\widetilde{T}_{i,a} L_{1,i}$ at $2g_0$ nodes raises the quotient dimension by $2g_0$, so $\dim H(U) = \dim(U/V)$ and evaluation defines a square linear map $\operatorname{ev}_\sigma : H(U) \to U/V$. Evaluating $\det(\operatorname{ev}_\sigma) \in \mathscr{D}(V)$ against the standard basis of $H_*^\Theta$ or $H_*^{\bar{\Theta}}$, the full-orbit comparison basis between $V_*$ and $(\widetilde{T}_{i,a} L_{0,i})$, and the quotient vectors $\widetilde{T}_{i,a}\xi_{e_i,-} \in \widetilde{T}_{i,a}(L_{0,i}/L_{1,i})$ for $a \in J_i$ produces scalar functions $\Theta_V(\sigma)$ and $\bar{\Theta}_V(\sigma)$.

For $\gamma = a + bJ \in G_0$, let $\chi'(\gamma), \bar{\chi}'(\gamma)$ be the ratios of the $\gamma$-transported reference bases of $V_*^\Theta, V_*^{\bar{\Theta}}$ to the full-orbit comparison basis. Applying $M_J\Fr$ exchanges $V_*^\Theta$ and $V_*^{\bar{\Theta}}$ and squares the comparison scalar using $\Nrd(\gamma) = 1$ (the factor $x$ from $(M_J\Fr)^2 = x\Fr^2$ cancels in the equal-length relative determinant), giving $\bar{\chi}' = (\chi')^2$. Comparing $V_*^{\bar{\Theta}}$ and $V_*^\Theta$ directly at $0$ and $\infty$ yields $\bar{\chi}'(\gamma)/\chi'(\gamma) = \bar{a}(0)/\bar{a}(\infty)$, so $\chi' = \chi$ and $\bar{\chi}' = \bar{\chi}$ in~\eqref{eq:theta-extend}. On a top cube $\sigma_0$ at $v_*$, where $L_{0,i} = \mathcal{O}_{\mathfrak{p}_i}^2$, each quotient coordinate at $(i,a)$ with $a \in J_i$ is $s \mapsto y_{i,a}^{-(a\bmod 2)}\det(T_{i,a}\xi_{e_i,+}, s(y_{i,a}))$ since $\det(T_{i,a}\xi_{e_i,+}, T_{i,a}\xi_{e_i,-}) = \det M_J(y_{i,a})^{a\bmod 2} = y_{i,a}^{a\bmod 2}$. Thus $\Theta_V(\sigma_0) = c_*\,\Theta(\sigma_0)$ and $\bar{\Theta}_V(\sigma_0) = c_*\,\bar{\Theta}(\sigma_0)$ for the fixed nonzero constant $c_* \coloneqq \prod_{i=1}^{2^\ell}\prod_{a \in J_i} y_{i,a}^{-(a\bmod 2)}$, and by~\eqref{eq:theta-extend} the same identities hold on all of $\widetilde{B}$.

Rescaling $\xi_{e_i,+}$ by $\lambda \in \mathbb{F}_{q_i}^\times$ scales $\xi_{e_i,-}$ by $\lambda^{-1}$ and multiplies $\Theta(\sigma)$ and $\bar{\Theta}(\sigma)$ by $\prod_{a\in J_i} \lambda^{2^a} = \lambda^{e_i}$. On a fixed type-$0$ vertex star with constant-column spin frames, passing to the common sublattice $\mathfrak{p}_i L_{0,i}$ at $a \notin J_i$ gives the constant $2\times 2$ determinant $\det(\xi_{e_i,+}, \xi_{e_i,-}) = 1$ in $L_{0,i}/\mathfrak{p}_i L_{0,i}$, while the columns at $a \in J_i$ depend linearly on $\xi_{e_i,+}^{[2^a]}$, yielding multidegree $\sum_{a\in J_i} 2^a = e_i$. At a type-$1$ endpoint with Hermitian dual frame $(\xi_{e_i,+}^\dagger, \xi_{e_i,-}^\dagger) = (\mathfrak{p}_i \xi_{e_i,-}, \xi_{e_i,+})$, multiplying by $\mathfrak{p}_i$ identifies $L_{0,i}/L_{1,i}$ with $\mathfrak{p}_i L_{0,i}/\mathfrak{p}_i L_{1,i}$ and swaps $J_i$ with its complement since $J_i + m_i/2 \equiv (\mathbb{Z}/m_i)\setminus J_i \pmod{m_i}$, yielding the same multidegree $e_i$ in $\dagger$-conjugate coordinates. Hence $\Theta, \bar{\Theta} \in H^0\bigl(B_0, \mathcal{L}_{B_0}(1)\bigr)$.

For~\eqref{eq:base-unit-mod2}, note that $\widehat{\mathcal{N}}^{\,2^{\nu - 1}}\mu_{B_0} = \widehat{\mathcal{N}}^{\,2^\nu + 1}$ by~\eqref{eq:base-measure}. Since $W_\ell(\mathbb{E})$ is a local ring with residue field $\mathbb{E}$, it suffices to show that $\sum_{\sigma \in B_0(2^\ell)} \mathcal{N}(\sigma)^{2^\nu + 1} \ne 0$ in $\mathbb{E}$. Let $I_* \coloneqq \{y_{i,a} : 1 \le i \le 2^\ell,\, a \in J_i\}$ be the set of all $2g_0$ selected nodes. On top cubes $\sigma_0$ at $v_*$, writing $\xi_{e_i,+} = (X_i, Y_i)^\top$, each pair $(u_{i,a}, v_{i,a})$ in~\eqref{eq:theta-def} is an invertible linear change of $(X_i^{2^a}, Y_i^{2^a})$. Because $\mathcal{N}^{2^\nu + 1}$ has degree $2(2^\nu + 1)e_i = 2(q_i - 1)$ in axis $i$, summing over $\prod_i \mathbb{P}^1(\mathbb{F}_{q_i})$ extracts the coefficient of $\prod_i X_i^{q_i-1} Y_i^{q_i-1}$. Since $J_i$ and $J_i + \nu$ partition $\{0,\dots,m_i-1\}$ without wraparound, matching the odd binary digits forces opposite $(v_{i,a}, u_{i,a})$ selections between $\Theta(\sigma_0)$ and $\bar{\Theta}(\sigma_0)$ in~\eqref{eq:theta-def} at every node $y_{i,a} \in I_*$, with no binary carries. Writing $\Delta(U) = \prod_{\{y,z\}\subseteq U}(y + z)$, Laplace expansion of the $2g_0 \times 2g_0$ Vandermonde determinant into even and odd columns evaluates the $J_i$-bit coefficient to
\begin{align}
  c'\sum_{\substack{U \subseteq I_* \\ |U| = g_0}} \Delta(U)^2 \Delta(I_*\setminus U)^2 \prod_{y \in U} y
  \;=\; c'\,\Delta(I_*) \;\ne\; 0,
\end{align}
where the factor $\prod_{y\in U} y$ from $\bar{\Theta}$ breaks the $U \leftrightarrow I_*\setminus U$ symmetry in characteristic $2$, while the $(J_i + \nu)$-bits contribute its $2^\nu$-th power. By~\eqref{eq:theta-extend}, $\chi\bar{\chi} = 1$, so $\mathcal{N}^{2^\nu + 1}$ is $G_0$-invariant and scale-invariant. Since $G_0$ acts transitively on all-zero vertices and $B_0$ has an odd number of them, summing over all top cubes of $B_0$ yields an odd multiple of $(c'\Delta(I_*))^{2^\nu+1} \ne 0$ in $\mathbb{E}$.
\end{proof}

To construct the jet lift $\widetilde{\mu}_{B_{\mathfrak{p}}}(\sigma)$ in~\eqref{eq:total-measure}, set $\ell_0 \coloneqq 2\lceil(\ell - 1)/2\rceil$ and $r_* \coloneqq 2^{2\ell} - 2^{\ell+1} + 2^{\ell_0 + 1}$. Replacing each $J_i$ by $J_i - \ell_0 \bmod m_i$ in~\eqref{eq:theta-def}--\eqref{eq:theta-extend} defines shifted determinant sections $\Theta_{\ell_0}, \bar{\Theta}_{\ell_0}$ obeying $\Theta_{\ell_0}^{\,2^{\ell_0}} = \Theta$ and $\bar{\Theta}_{\ell_0}^{\,2^{\ell_0}} = \bar{\Theta}$ on $B_0(2^\ell)$, so $\mu_{B_0}$ is the Teichm\"uller lift of $\mathcal{N}^{2^{\nu-1}}(\Theta_{\ell_0}\bar{\Theta}_{\ell_0})^{2^{\ell_0}}$. For $J_i' \in \{J_i,\, J_i - \ell_0 \bmod m_i\}$, step down in the evaluation determinant $\operatorname{ev}_\sigma$ of Proposition~\ref{prop:det-sections} to the sublattice $N$ with $N_{i,a} = \widetilde{T}_{i,a}(\mathfrak{p}_i L_{0,i})$ for $a \in J_i'$ and $N_{i,a} = \widetilde{T}_{i,a} L_{1,i}$ for $a \notin J_i'$, and replace each $(i, a)$-column at relative index $j \in J_i'$ ($j = a$ for $a \in J_i'$, and $j = a - m_i/2 \bmod m_i$ for $a \notin J_i'$) with
\begin{equation}\label{eq:jet-column}
  \begin{cases}
    \widetilde{T}_{i,a}\xi_{e_i,+} + c_j\,\widetilde{T}_{i,a}\xi_{e_i,-} \pmod{\widetilde{T}_{i,a}\mathfrak{p}_i L_{0,i}}, & a \in J_i', \\[2pt]
    \widetilde{T}_{i,a}\xi_{e_i,-} + c_j\,\widetilde{T}_{i,a}(\mathfrak{p}_i^{-1}\xi_{e_i,+}) \pmod{\widetilde{T}_{i,a}L_{1,i}}, & a \notin J_i',
  \end{cases}
\end{equation}
normalizing by the corresponding volume constant $c_*' \coloneqq \prod_{i=1}^{2^\ell}\prod_{a \in J_i'} y_{i,a}^{-(a\bmod 2)}$ so that setting all $c_j = 0$ recovers $\Theta, \bar{\Theta}$ (for $J_i' = J_i$) and $\Theta_{\ell_0}, \bar{\Theta}_{\ell_0}$ (for $J_i' = J_i - \ell_0 \bmod m_i$).

Fix compatible spin frames pulled back from $B_0$ to $B_{\mathfrak{p}}$, and write $(\mathrm{u}, \mathrm{v})$ for $(\mathrm{u}_{i,0}, \mathrm{v}_{i,0})$ when $a \in J_i'$ and for $(\mathrm{u}_{i,1}, \mathrm{v}_{i,1})$ when $a \notin J_i'$. Lifting deformed determinants to $W_\ell(\mathbb{E})[\mathrm{u}_{i,t}, \mathrm{v}_{i,t}]$ with Teichm\"uller constant terms at $\mathrm{u}_{i,t} = \mathrm{v}_{i,t} = 0$, we specialize $c_j$ in~\eqref{eq:jet-column} in four ways. Let $P_1$ lift $\Theta_{\ell_0}\bar{\Theta}_{\ell_0}$ (on $J_i' = J_i - \ell_0 \bmod m_i$) with $c_j = 0$ for $m_i - \ell_0 \le j < m_i$ (lifting those frozen columns linearly in $\xi_1^{2^j}, \xi_2^{2^j}$, where $\xi_{e_i,+} = (\xi_1, \xi_2)^\top$) and $c_j = \mathrm{u}^{2^j}$ elsewhere. On $J_i' = J_i$, let $P_2$ lift $\Theta\bar{\Theta}$ with $c_j = \mathrm{u}^{2^j}$ except $c_0 = \mathrm{v}$ in $\bar{\Theta}$, and let $P_3$ lift $\Theta\bar{\Theta}$ with $c_j = \mathrm{u}^{2^j}$ everywhere.

For the remaining factor, deform $\Theta\bar{\Theta}$ on $J_i' = J_i$ with $c_j = 0$ for $1 \le j < \ell$, $c_j = \mathrm{u}^{2^j}$ for $j \ge \ell$, and $c_0 = \mathrm{u}$ in $\Theta$, $c_0 = \mathrm{v}$ in $\bar{\Theta}$, and let $Q$ be a multiaffine lift in the index-$0$ variables $(\mathrm{u}_{i,t}, \mathrm{v}_{i,t})$ with coefficients in $W_\ell(\mathbb{E})[\mathrm{u}_{i,t}^{2^\ell}]$ and index-$0$ constant term $Q_0$. Setting $b' \coloneqq 2^{3\ell} b$, we define
\begin{equation}\label{eq:tilde-mu}
  \widetilde{\mu}_{B_{\mathfrak{p}}}(\sigma)
  \;\coloneqq\;
  P_1^{\,2^{\ell_0}}\,
  P_2^{\,b' - 2^{\ell-1}}\,
  P_3^{\,2^{\nu-1} - b'}\,
  Q^{\,2^{\ell-1} - 1}\,
  Q_0
  \prod_{i=1}^{2^\ell}\prod_{t=0}^{1}\left(1 - \frac{\mathrm{u}_{i,t}}{\mathrm{v}_{i,t}}\right)^{r_*}.
\end{equation}
At $\mathrm{u}_{i,t} = \mathrm{v}_{i,t} = 0$, the five polynomial factors evaluate to $\widehat{\mathcal{N}}(\sigma)^{1 + (b' - 2^{\ell-1}) + (2^{\nu-1} - b') + 2^{\ell-1}} = \widehat{\mathcal{N}}(\sigma)^{2^{\nu-1} + 1} = \mu_{B_{\mathfrak{p}}}(\sigma)$, and because every positive power of $\mathrm{u}_{i,t}/\mathrm{v}_{i,t}$ strictly raises the $\mathrm{u}_{i,t}$-degree, the constant term of $\widetilde{\mu}_{B_{\mathfrak{p}}}(\sigma)$ is $\mu_{B_{\mathfrak{p}}}(\sigma)$.

The proof of Theorem~\ref{prop:readout} uses two $2$-adic lemmas.

\begin{lemma}\label{lem:lift-stability}
Let $\mathrm{t} = (\mathrm{t}_1,\dots,\mathrm{t}_n)$ be formal variables over $W_\ell(\mathbb{E})$, and inside $W_\ell(\mathbb{E})[[\mathrm{t}]]$ set
\begin{align}
  \mathcal{G}_d \;\coloneqq\; \sum_{j=0}^{\ell-1} 2^j\, W_\ell(\mathbb{E})\bigl[\bigl[\mathrm{t}_1^{d/2^j},\dots,\mathrm{t}_n^{d/2^j}\bigr]\bigr]
  \qquad \text{for } d \in \{2^{\ell-1}, 2^\ell\}.
\end{align}
Then each $\mathcal{G}_d$ is a subring satisfying $\mathcal{G}_{2^\ell} \subseteq \mathcal{G}_{2^{\ell-1}}$, $\mathcal{G}_{2^\ell} \cap 2 W_\ell(\mathbb{E})[[\mathrm{t}]] = 2\mathcal{G}_{2^{\ell-1}}$, and $f^d \in \mathcal{G}_d$ for every $f \in W_\ell(\mathbb{E})[[\mathrm{t}]]$. Moreover, for any $f \in \mathcal{G}_{2^{\ell-1}}$, any target multi-index $k = (k_1,\dots,k_n) \in (2^{\ell-1}\mathbb{Z}_{\ge 0})^n$, and any multiaffine polynomial $Q = \sum_I c_I \mathrm{t}^I$ over subsets $I \subseteq \{1,\dots,n\}$ with $c_I \in \mathcal{G}_{2^\ell}$ and constant term $Q_0 \coloneqq c_\varnothing$, the coefficient $[\mathrm{t}^k]\, f\, Q^{2^{\ell-1}-1} Q_0$ depends on the $c_I$ only modulo $2$.
\end{lemma}
\begin{proof}
The subring relations are immediate from the definition, and $f^d \in \mathcal{G}_d$ follows over an unramified integral lift by comparing coefficients in $\mathrm{t}_i\partial_i(f^d) = d f^{d-1} \mathrm{t}_i\partial_i f$. For $k \in (2^{\ell-1}\mathbb{Z}_{\ge 0})^n$ and $a = (a_1,\dots,a_n)$ with $0 \le a_i < 2^{\ell-1}$, write $s_a \coloneqq \min(\ell - 1, \min_i v_2(a_i))$ with $v_2(0) = \infty$. Then every $f \in \mathcal{G}_{2^{\ell-1}}$ satisfies $[\mathrm{t}^{k-a}] f \in 2^{\ell-1-s_a} W_\ell(\mathbb{E})$.

In a multinomial term of $Q^{2^{\ell-1}-1}$ with multiplicities $(m_I)$, set $M \coloneqq (2^{\ell-1}-1)! / \prod_I m_I!$, $a_i \coloneqq \sum_{I \ni i} m_I$, and $m'_I \coloneqq m_I + \mathbf{1}_{I = \varnothing}$. Whenever $i \in I$ and $m_I > 0$, the ratio $M m_I / a_i$ is an integer, obtained by pinning the first of the $a_i$ positions involving $i$ to carry $I$ and distributing the remaining labels. Thus $2^{s_a} \mid M m'_I$ for every $I \ne \varnothing$, and hence also for $I = \varnothing$ since $\sum_I M m'_I = 2^{\ell-1} M$. Shifting one $c_I$ by an even element of $\mathcal{G}_{2^\ell}$ adds $2u$ with $u \in \mathcal{G}_{2^{\ell-1}}$. For every $1 \le j \le m'_I$,
\begin{align}
  v_2\!\left(M\, 2^j \binom{m'_I}{j}\right)
  \;=\; v_2(M m'_I) + v_2\!\binom{m'_I - 1}{j - 1} + j - v_2(j)
  \;\ge\; s_a + 1,
\end{align}
so the resulting change before multiplying by $\mathrm{t}^a$ lies in $2^{s_a+1}\mathcal{G}_{2^{\ell-1}}$, and extracting $[\mathrm{t}^{k-a}]$ supplies the complementary factor $2^{\ell-1-s_a}$, giving $0 \pmod{2^\ell}$.
\end{proof}

\begin{lemma}\label{lem:moment-cancel}
Under the standing parameter bounds $h \ge 2^{2\ell+1}$, $b \ge 2^{3\ell} h$, and $2^\nu > 2^{3\ell+5} b$ (so $2^\nu > 32 b'$ and $\sqrt{q_i} \ge 2^{3\nu} > 2^\ell b'$):
\begin{enumerate}[beginpenalty=10000]
\item For any integer $p \ge \ell$, if $a \equiv a' \pmod{2^p}$ and $0 \le k \le 2^{p-\ell}$, then $\binom{a}{k} \equiv \binom{a'}{k} \pmod{2^\ell}$.
\item Fix an axis $1 \le i \le 2^\ell$, integers $D \ge 2$ and $R_0 \ge 1$ such that $r \coloneqq R_0 + D - 2$ is even with $r < h$, put $R_i \coloneqq (D - 2)(q_i - 1) + r$, and let $1 \le s \le 2^{2\ell-2}$. Suppose integers $A, C \ge 0$ satisfy
\begin{equation}\label{eq:moment-rel}
  A + C - 2 s b \;=\; 2(q_i - 1) - r,
  \qquad
  C - s(b - h) \;=\; b' - 1,
\end{equation}
and let $0 \le a \le A$, $0 \le c \le C$, and $0 \le t \le R_i$ with $t = n\, q_i / 2^{\ell_0} + t_0$ for integers $n \ge 0$ and $0 \le t_0 \le R_0$. Writing $\xi_+ = (\xi_1, \xi_2)^\top$, $\eta_{\mathrm{u}} \coloneqq \xi_+ + \mathrm{u}\xi_- = (\eta_{\mathrm{u},1}, \eta_{\mathrm{u},2})^\top$, and $\eta_{\mathrm{v}} \coloneqq \xi_+ + \mathrm{v}\xi_- = (\eta_{\mathrm{v},1}, \eta_{\mathrm{v},2})^\top$ on the standard spin-frame representatives $\xi_+ = (1, \widehat{z})^\top$, $\xi_- = (0, 1)^\top$ for $z \in \mathbb{F}_{q_i}$ and $\xi_+ = (0, 1)^\top$, $\xi_- = (-1, 0)^\top$ of $\mathbb{P}^1(\mathbb{F}_{q_i})$, we have
\begin{align}
  \sum_{[\xi_+] \in \mathbb{P}^1(\mathbb{F}_{q_i})}
  \xi_1^{R_i - t} \xi_2^{\,t}\,
  \bigl[\mathrm{u}^{s h}\mathrm{v}^{s(b-h) + r}\bigr]
  \Bigl((\mathrm{v} - \mathrm{u})^r\, \eta_{\mathrm{u},1}^{A - a}\eta_{\mathrm{u},2}^{\,a}\,\eta_{\mathrm{v},1}^{C - c}\eta_{\mathrm{v},2}^{\,c}\Bigr)
  \;=\; 0
\end{align}
in $W_\ell(\mathbb{E})$.
\end{enumerate}
\end{lemma}
\begin{proof}
For~(1), write $a' = a + v 2^p$ and expand $\binom{a + v 2^p}{k} = \sum_{j=0}^k \binom{a}{k - j}\binom{v 2^p}{j}$. For $1 \le j \le k \le 2^{p-\ell}$, the identity $j\binom{v 2^p}{j} = v 2^p \binom{v 2^p - 1}{j - 1}$ forces $2^\ell \mid \binom{v 2^p}{j}$.

For~(2), at finite points $\xi_+ = (1, \widehat{z})^\top$, $\xi_- = (0, 1)^\top$ with $z \in \mathbb{F}_{q_i}$, expanding $(\widehat{z} + \mathrm{u})^a$ in powers of $\mathrm{u} - \mathrm{v}$ about $\widehat{z} + \mathrm{v}$ gives zero if $a + c < s b$, and otherwise $\widehat{z}^{\,a + c - s b + t}$ times
\begin{equation}\label{eq:moment-sum}
  \sum_{j=0}^{s b} (-1)^{j - s h} \binom{a}{j}\binom{a + c - j}{s b - j}\binom{j + r}{s h}.
\end{equation}
In $W_\ell(\mathbb{E})$, the power sum $\sum_{z \in \mathbb{F}_{q_i}} \widehat{z}^{\,k}$ vanishes unless $k = u(q_i - 1)$ with $u \ge 1$, where it equals $q_i - 1 \equiv -1 \pmod{2^\ell}$. Since $a + c - s b + t \le D(q_i - 1) + s b$, only $a + c - s b + t = u(q_i - 1)$ with $1 \le u \le D$ contributes. Setting $m \coloneqq s b - j \le 2^{2\ell-2} b$, the support condition on $t$ and part~(1) modulo $q_i / 2^{\ell_0}$ give $\binom{a + c - j}{m} \equiv (-1)^m \binom{u + t_0 - 1}{m} \pmod{2^\ell}$, with upper index at most $D + R_0 - 1 = r + 1$. For $0 \le m \le r$, part~(1) modulo $b$ reduces the last factor of~\eqref{eq:moment-sum} to $\binom{s b + r - m}{s h} \equiv \binom{r - m}{s h} = 0 \pmod{2^\ell}$, because $r < h \le s h \le b / 2^\ell$. The sole surviving term therefore has $u = D$, $t_0 = R_0$, and $m = r + 1$. By~\eqref{eq:moment-rel}, this implies $0 \le R_i - t \le s b < q_i / 2^{\ell_0}$ and $q_i / 2^{\ell_0} \mid (R_i - t)$, forcing $t = R_i$.

Set $k_1 \coloneqq A - a$, $k_2 \coloneqq C - c$ (so $k_1 + k_2 = s b$), and $h_1 \coloneqq s h - k_1$. At $j = s b - r - 1$, we have $a - (j + h_1) = 2 q_i - b' \equiv 0 \pmod{b'}$ and $\binom{a+c-j}{r+1} \equiv (-1)^{r+1} \pmod{2^\ell}$. Applying part~(1) modulo $b'$ to $\binom{a}{j}$ and modulo $b$ to the remaining two binomials reduces~\eqref{eq:moment-sum} to
\begin{align}
  (-1)^{s b - s h} \binom{s b - 1 - r + h_1}{h_1} \binom{s b - 1}{s h}
  \;\equiv\;
  (-1)^{s b + h_1}\binom{r}{h_1} \pmod{2^\ell},
\end{align}
so the finite points contribute $-(-1)^{s b + h_1}\binom{r}{h_1}$. At the point at infinity $\xi_+ = (0, 1)^\top$, $\xi_- = (-1, 0)^\top$, a nonzero contribution likewise requires $t = R_i$ and $k_1 + k_2 = s b$, giving $+(-1)^{s b + h_1}\binom{r}{h_1}$. The two cancel identically modulo $2^\ell$.
\end{proof}

\begin{proof}[Proof of Theorem~\ref{prop:readout}]
By linearity in $g$, we may assume $g = \prod_j \widehat{g}_j^{\,2^{\ell-1} b\, d_j}$ is a single admissible monomial with $2^{\ell-1} b \sum_j d_j w_j = 2^\nu - 2^{2\ell-2} p_0$. Multiplying each shifted exponent in $J_i - \ell_0 \bmod m_i$ by $2^{\ell_0}$ reduces modulo $2^{m_i} - 1 = q_i - 1$ to $J_i$ and yields $2^{\ell_0} e_{i,\ell_0} = e_i + (2^{\ell_0} - 1)(q_i - 1)$, where $(e_{i,\ell_0})_i$ is the multidegree of $\Theta_{\ell_0}, \bar{\Theta}_{\ell_0}$. Since $\ell_0$ and $m_i$ are even, raising every entry in~\eqref{eq:theta-def}--\eqref{eq:theta-extend} to $2^{\ell_0}$ restores each node $y_{i,a}$, matrix $M_J(y_{i,a})^{a\bmod 2}$, spinor $T_{i,a}\xi_{e_i,+}$ (via $\xi_{e_i,+}^{q_i} = \xi_{e_i,+}$), and character $\chi(\gamma) \in \mathbb{F}_4^\times$, whence $\Theta_{\ell_0}(\sigma)^{2^{\ell_0}} = \Theta(\sigma)$ and $\bar{\Theta}_{\ell_0}(\sigma)^{2^{\ell_0}} = \bar{\Theta}(\sigma)$ on $B_0(2^\ell)$. In~\eqref{eq:jet-column} at $a \notin J_i'$, for every unfrozen column surviving modulo $(\mathrm{u}^\dagger)^b$ we have $2^j < b < 2^\nu \le \sqrt{q_i}$, so $j < m_i/2$ and $a = j + m_i/2$ without wraparound. Replacing $\widetilde{T}_{i,a}\xi_{e_i,-}$ by $\widetilde{T}_{i,a}(\mathfrak{p}_i^{-1}\xi_{e_i,+})$ at such a column therefore raises the $\xi_{e_i,+}$-homogeneity degree by $2\cdot 2^a = 2\sqrt{q_i}\cdot 2^j$, so every surviving opposite-endpoint monomial $(\mathrm{u}^\dagger)^{j'}(\mathrm{v}^\dagger)^{l'}$ adds degree $2\sqrt{q_i}\,(j' + l')$ at the fixed endpoint, matching~\eqref{eq:row-degrees}.

Per endpoint on axis $i$, the polynomial factor of $\widetilde{\mu}_{B_{\mathfrak{p}}}(\sigma)$ has active $\mathrm{v}$-degree $b' - 1$ and frozen degree
\begin{align}
  R_i \;=\; 2^{\ell_0+1}\sum_{j=m_i-\ell_0}^{m_i-1} 2^j + 2\!\left(2^{\ell-1}\sum_{j=1}^{\ell-1} 2^j + 1\right)
      \;=\; (D_* - 2)(q_i - 1) + r_*,
\end{align}
where $D_* \coloneqq 2^{\ell_0+1}$ and $R_0 \coloneqq 2^{2\ell} - 2^{\ell+1} + 2$, so $r_* = R_0 + D_* - 2$ satisfies $2^{\ell-1} \mid r_*$ and $r_* \le 2^{2\ell} < h$. Because the frozen high columns of $P_1$ are lifted linearly in $\xi_1^{2^j}, \xi_2^{2^j}$, every frozen monomial $\xi_1^{R_i - t}\xi_2^{\,t}$ has exponent $t = n\, q_i / 2^{\ell_0} + t_0$ with $n \ge 0$ and $0 \le t_0 \le R_0$. Using $2^{\ell_0} e_{i,\ell_0} = e_i + (2^{\ell_0} - 1)(q_i - 1)$ and $(2^\nu + 1)e_i = q_i - 1$, the total axis-$i$ weight of $\widetilde{\mu}_{B_{\mathfrak{p}}}(\sigma)\, g(\sigma)$ is $2^\nu e_i + D_* e_{i,\ell_0} + (2^\nu - 2^{2\ell-2} p_0)e_i = D_*(q_i - 1) - 2^{2\ell-2} p_0 e_i$.

\emph{Proof of~(1).} Let $\mathrm{t}$ list all $2^{\ell+2}$ jet variables $\mathrm{u}_{i,t}, \mathrm{v}_{i,t}$. Shifting a coefficient lift $\widetilde{z}_j$ by $2u$ alters $2^j\widetilde{z}_j^{\,2^{\ell-1-j}}$ by multiples of $2^{j+a}\binom{2^{\ell-1-j}}{a}$ for $a \ge 1$, each of $2$-adic valuation at least $\ell$. Hence $\widetilde{w}_{\ell-1}(z)$ is well defined modulo $2^\ell$, additive, $\Fr^{\ell-1}$-semilinear, and valued in $\mathcal{G}_{2^{\ell-1}}$, and working in full power series descends modulo $\mathrm{u}_{i,t}^b$ since $2^{2\ell-2} h < b$. In~\eqref{eq:tilde-mu}, the factor $Q^{2^{\ell-1}-1} Q_0$ has the multiaffine form of Lemma~\ref{lem:lift-stability} with coefficients in $\mathcal{G}_{2^\ell}$, while every remaining factor of $g(\sigma)\,\widetilde{\mu}_{B_{\mathfrak{p}}}(\sigma)$ after clearing $\prod_{i,t} \mathrm{v}_{i,t}^{r_*}$ is a $2^{\ell-1}$-th power, hence lies in $\mathcal{G}_{2^{\ell-1}}$ and is independent of lifts modulo $2^\ell$. Multiplying by $\widetilde{w}_{\ell-1}(z) \in \mathcal{G}_{2^{\ell-1}}$ keeps the product in $\mathcal{G}_{2^{\ell-1}}$, and since all target exponents $\bigl(2^{2\ell-2} h,\, 2^{2\ell-2}(b-h) + r_*\bigr)$ are multiples of $2^{\ell-1}$, Lemma~\ref{lem:lift-stability} implies that each local residue in~\eqref{eq:total-integral} is independent of all chosen lifts.

For frame independence, note that $2^{\ell-1} b$ divides every multiplier exponent, so $\widehat{g}_j(\sigma)^{2^{\ell-1} b\, d_j} = g_j(\xi_+ + \mathrm{u}\xi_-)^{2^{\ell-1} b\, d_j} \pmod{(2^\ell, \mathrm{u}^b)}$. Accounting for opposite-endpoint terms on axis $i$, the active $\mathrm{u}$- and $\mathrm{v}$-degrees outside $(\mathrm{v} - \mathrm{u})^{r_*}$ are
\begin{equation}\label{eq:A0-C0}
  A_{i,0} \;=\; D_*(q_i - 1) + 2^{2\ell-2}(b + h) - (b' - 1) - R_i,
  \qquad
  C_0 \;=\; 2^{2\ell-2}(b - h) + b' - 1.
\end{equation}
Under an upper-triangular frame change $\mathrm{u} \mapsto \lambda^{-2}\mathrm{u}/(1 + \beta\mathrm{u})$, $\mathrm{v} \mapsto \lambda^{-2}\mathrm{v}/(1 + \beta\mathrm{v})$ as in~\eqref{eq:jet-action}, the index-$0$ columns of $Q$ remain affine after multiplying by $(1 + \beta\mathrm{u})(1 + \beta\mathrm{v})$, its index-$0$ constant term is the transformed $Q_0$, and the columns for $j \ge \ell$ stay in $\mathcal{G}_{2^\ell}$. Lemma~\ref{lem:lift-stability} therefore allows replacing transformed lifts by arbitrary lifts agreeing modulo $2$. Replacing the substitution exponent by $A_{i,0}$ shifts by $2^{2\ell-2}(b + p_0 e_i) \in b\mathbb{Z}$, leaving binomial coefficients unchanged modulo $2^\ell$ by Lemma~\ref{lem:moment-cancel}(1). Hence an input monomial $\mathrm{u}^{k_1}\mathrm{v}^{k_2}$ enters the target slot $\bigl(2^{2\ell-2} h,\, 2^{2\ell-2}(b - h) + r_*\bigr)$ with coefficient proportional to
\begin{align}
  \binom{A_{i,0} + r_* - k_1}{2^{2\ell-2} h - k_1}
  \binom{C_0 + r_* - k_2}{2^{2\ell-2}(b - h) + r_* - k_2}.
\end{align}
By~\eqref{eq:A0-C0}, $A_{i,0} + r_* - 2^{2\ell-2} h \equiv -1 \pmod{b}$ and $C_0 - 2^{2\ell-2}(b - h) = b' - 1$, while $2^{2\ell-2} h \le b / 2^\ell$ and $2^{2\ell-2}(b - h) + r_* \le b' / 2^\ell$. Whenever $k_1 < 2^{2\ell-2} h$ or $k_2 < 2^{2\ell-2}(b - h) + r_*$, Lemma~\ref{lem:moment-cancel}(1) reduces the corresponding binomial factor to $\binom{k - 1}{k} = 0 \pmod{2^\ell}$. The total outer diagonal power across both endpoints is $D_*(q_i - 1)$, giving $\lambda^{D_*(q_i - 1)} = 1$, so each local residue is frame independent.

\emph{Proof of~(2).} Fix a codimension-$1$ face $(\tau, \tau_F)$ of $X_{\mathfrak{p}}$ missing axis $i$, whose star is the Cartesian product of the base star $\{\sigma \supseteq \tau\}$ and the fiber star $\{\sigma_F \supseteq \tau_F\}$. Consider any term in $\widetilde{w}_{\ell-1}(\delta y)$ on this star lying in excited-mode sector $1 \le s \le 2^{2\ell-2}$ of~\eqref{eq:vertex-decomp}--\eqref{eq:v1-exc}. By~\eqref{eq:direction-row}, factoring out the $2^{2\ell-2} - s$ zero-mode factors $\vartheta_{v_t,[\ell_{e,t}]}^{2^{2\ell-2}-s} = \mathrm{u}^{(2^{2\ell-2}-s)h}\mathrm{v}^{(2^{2\ell-2}-s)(b-h)}$ leaves target exponents $\bigl(s h,\, {s(b - h) + r_*}\bigr)$ and remaining active degrees $A = A_{i,0} - (2^{2\ell-2} - s)(b + h)$ and $C = C_0 - (2^{2\ell-2} - s)(b - h)$, which obey~\eqref{eq:moment-rel} by~\eqref{eq:A0-C0}. By the frozen-support condition above and frame independence, for each fixed $\sigma_F \supseteq \tau_F$ the base sum over $\sigma \supseteq \tau$ of the local residues in~\eqref{eq:total-integral} reduces in standard spin frames to the projective-line sum of Lemma~\ref{lem:moment-cancel}(2), which vanishes in $W_\ell(\mathbb{E})$. Thus only the $s = 0$ zero-mode sector survives, where the restriction map is independent of $\sigma_F$, so the fiber sum over $\sigma_F \supseteq \tau_F$ vanishes because $\partial[F] = 0$. Hence $\int_{X_{\mathfrak{p}}} g\,(\delta y)\, d\mu_{X_{\mathfrak{p}}} = 0$.

\emph{Proof of~(3).} On a product of cocycle source lifts $\widetilde{\alpha}_1\cdots\widetilde{\alpha}_{2^{\ell-1}} = (p_F^*\omega_F^{2^{\ell-1}})\bigl(\prod_{a=1}^{2^{\ell-1}} \widehat{\varphi}_a^{\,n_0}\bigr)\,\widehat{\vartheta}_\sigma^{\,2^{\ell-1}}$, the factor $\vartheta_\sigma^{\,2^{2\ell-2}}$ supplied by $\widetilde{w}_{\ell-1}$ cancels the denominator $\vartheta_\sigma^{\,2^{2\ell-2}}$ in~\eqref{eq:total-measure}. The remaining local residue extracts the constant term $\mu_{B_{\mathfrak{p}}}(\sigma)$ of $\widetilde{\mu}_{B_{\mathfrak{p}}}(\sigma)$, leaving $\mu_F(\sigma_F)\,(\omega_F^{2^{\ell-1}})(\sigma_F)$ times $g(\sigma)\bigl(\prod_{a=1}^{2^{\ell-1}} \widehat{\varphi}_a(\sigma)^{2^{\ell-1} n_0}\bigr)\,\mu_{B_{\mathfrak{p}}}(\sigma)$. Thus the double sum over $B_{\mathfrak{p}}(2^\ell) \times F(2^\ell)$ factors into the base integral times $\langle \omega_F^{2^{\ell-1}}, [F]\rangle \equiv 1 \pmod{2^\ell}$ (Theorem~\ref{thm:fiber-self}), proving~\eqref{eq:readout-ordered}.
\end{proof}

\section{Congruence covers and gate amplification}\label{sec:amplification}

In this section we amplify the seed phase gate on $X_0$ along the congruence covers $X_{\mathfrak{p}} \to X_0$. We construct a large family of global sections on $B_{\mathfrak{p}}$, decouple the induced phase gates on $X_{\mathfrak{p}}$, and complete the proof of Theorem~\ref{thm:main}.

\subsection{Deck-group decomposition and global sections}\label{subsec:deck-decomp}
In Corollary~\ref{cor:single-seed}, a single global section (equivalently, a $0$-cocycle) of $\mathcal{L}_{B_0}(w)$ produced a single logical $R_\ell$ seed gate on $X_0$ via the cup-product construction~\eqref{eq:source-class}. Passing from $B_0$ to the finite covering $\pi_{\mathfrak{p}} : B_{\mathfrak{p}} \to B_0$ of degree $q_{\mathfrak{p}}^2 - 1$, we seek many more global sections in $H^0\bigl(B_{\mathfrak{p}}, \mathcal{L}_{B_{\mathfrak{p}}}(w)\bigr)$ to generate correspondingly many logical $2$-cocycles on $X_{\mathfrak{p}}$. If the covering were a trivial product of $B_0$ with a discrete fiber, placing a copy of a base section on each sheet would immediately multiply the supply of $0$-cocycles by the covering degree. Although $B_{\mathfrak{p}} \to B_0$ is a nontrivial connected covering, pushing $\mathcal{L}_{B_{\mathfrak{p}}}(w) = \pi_{\mathfrak{p}}^*\mathcal{L}_{B_0}(w)$ forward to $B_0$ via the projection formula
\begin{equation}\label{eq:proj-formula}
  H^0\bigl(B_{\mathfrak{p}},\, \mathcal{L}_{B_{\mathfrak{p}}}(w)\bigr)
  \;=\;
  H^0\bigl(B_0,\, \mathcal{L}_{B_0}(w) \otimes \pi_{\mathfrak{p},*}\mathcal{O}_{B_{\mathfrak{p}}}\bigr)
\end{equation}
plays the same role: the pushforward sheaf $\pi_{\mathfrak{p},*}\mathcal{O}_{B_{\mathfrak{p}}}$ is the locally constant sheaf on $B_0$ (meaning all restriction maps are isomorphisms) whose stalk at a cell $\sigma$ is the space of functions on the fiber $\pi_{\mathfrak{p}}^{-1}(\sigma)$, and decomposing it under the deck group splits the covering into independent sectors analogous to separate sheets.

To decompose $\pi_{\mathfrak{p},*}\mathcal{O}_{B_{\mathfrak{p}}}$, consider the deck transformation group of $\pi_{\mathfrak{p}} : B_{\mathfrak{p}} \to B_0$, consisting of all cellular automorphisms of $B_{\mathfrak{p}}$ preserving every fiber over $B_0$:
\begin{align}
  \Deck(B_{\mathfrak{p}}/B_0)
  \;\coloneqq\;
  \bigl\{\, f \in \operatorname{Aut}(B_{\mathfrak{p}}) \;:\; \pi_{\mathfrak{p}} \circ f = \pi_{\mathfrak{p}} \,\bigr\}.
\end{align}
Each deck transformation $f \in \Deck(B_{\mathfrak{p}}/B_0)$ preserves every fiber $\pi_{\mathfrak{p}}^{-1}(\sigma)$ and therefore defines a global left action on the pushforward sheaf $\pi_{\mathfrak{p},*}\mathcal{O}_{B_{\mathfrak{p}}}$, given on stalks $s \in (\pi_{\mathfrak{p},*}\mathcal{O}_{B_{\mathfrak{p}}})_\sigma = \mathbb{E}^{\pi_{\mathfrak{p}}^{-1}(\sigma)}$ by
\begin{align}
  (f \cdot s)(\widetilde{\sigma}) \;\coloneqq\; s\bigl(f^{-1}(\widetilde{\sigma})\bigr),
  \qquad
  \widetilde{\sigma} \in \pi_{\mathfrak{p}}^{-1}(\sigma).
\end{align}
Recall from Section~\ref{sec:base} that $B_0 = \Gamma_0\backslash\widetilde{B}$ and $B_{\mathfrak{p}} = \Gamma_{\mathfrak{p}}\backslash\widetilde{B}$, where $\rho_{\mathfrak{p}} : \Gamma_0 \twoheadrightarrow \SL_2(\mathbb{F}_{\mathfrak{p}})$ is surjective and $\Gamma_{\mathfrak{p}} = \rho_{\mathfrak{p}}^{-1}(U)$ for the unipotent subgroup $U \coloneqq \bigl\{\bigl(\begin{smallmatrix}1 & * \\ 0 & 1\end{smallmatrix}\bigr)\bigr\} \subseteq \SL_2(\mathbb{F}_{\mathfrak{p}})$. Lifting deck transformations to the simply connected universal cover $\widetilde{B}$ and reducing via $\rho_{\mathfrak{p}}$ gives
\begin{align}
  \Deck(B_{\mathfrak{p}}/B_0)
  \;\cong\; N_{\Gamma_0}(\Gamma_{\mathfrak{p}})/\Gamma_{\mathfrak{p}}
  \;\cong\; N_{\SL_2(\mathbb{F}_{\mathfrak{p}})}(U)/U
  \;\cong\; T \;\cong\; \mathbb{F}_{\mathfrak{p}}^\times,
\end{align}
where $N_{\Gamma_0}(\Gamma_{\mathfrak{p}})$ and $N_{\SL_2(\mathbb{F}_{\mathfrak{p}})}(U) = TU$ denote the respective normalizers, with diagonal torus $T \coloneqq \{\operatorname{diag}(a, a^{-1}) : a \in \mathbb{F}_{\mathfrak{p}}^\times\} \subseteq \SL_2(\mathbb{F}_{\mathfrak{p}})$.

The deck group $T \cong \mathbb{F}_{\mathfrak{p}}^\times$ is cyclic of odd order $q_{\mathfrak{p}} - 1$, which is coprime to $\operatorname{char}(\mathbb{E}) = 2$. To diagonalize its action on $\pi_{\mathfrak{p},*}\mathcal{O}_{B_{\mathfrak{p}}}$, fix an algebraic closure $\overline{\mathbb{E}}$ of $\mathbb{E}$ together with an embedding $\mathbb{F}_{\mathfrak{p}} \hookrightarrow \overline{\mathbb{E}}$, so that all $q_{\mathfrak{p}} - 1$ characters of $T$ are defined over $\overline{\mathbb{E}}$. For each $j \in \mathbb{Z}/(q_{\mathfrak{p}}-1)$, define the character $\chi_j : T \to \overline{\mathbb{E}}^\times$ by $\chi_j\bigl(\operatorname{diag}(a, a^{-1})\bigr) \coloneqq a^{j}$ for $a \in \mathbb{F}_{\mathfrak{p}}^\times$, and let $(\pi_{\mathfrak{p},*}\mathcal{O}_{B_{\mathfrak{p}}})^{\chi_j} \subseteq \pi_{\mathfrak{p},*}\mathcal{O}_{B_{\mathfrak{p}}} \otimes_{\mathbb{E}} \overline{\mathbb{E}}$ be the $\chi_j$-eigensubsheaf on which every $t \in T$ acts as multiplication by $\chi_j(t)$.

\begin{proposition}[Deck-group decomposition]\label{prop:deck-decomp}
The deck group $T$ splits $\pi_{\mathfrak{p},*}\mathcal{O}_{B_{\mathfrak{p}}} \otimes_{\mathbb{E}} \overline{\mathbb{E}}$ canonically into $q_{\mathfrak{p}} - 1$ character eigenspaces:
\begin{equation}\label{eq:deck-decomp}
  \pi_{\mathfrak{p},*}\mathcal{O}_{B_{\mathfrak{p}}} \otimes_{\mathbb{E}} \overline{\mathbb{E}}
  \;=\;
  \bigoplus_{j \in \mathbb{Z}/(q_{\mathfrak{p}}-1)}
  \bigl(\pi_{\mathfrak{p},*}\mathcal{O}_{B_{\mathfrak{p}}}\bigr)^{\chi_j}.
\end{equation}
Each summand $(\pi_{\mathfrak{p},*}\mathcal{O}_{B_{\mathfrak{p}}})^{\chi_j}$ is a locally constant sheaf of rank $q_{\mathfrak{p}}+1$ attached to the principal-series monodromy representation $\Ind_{TU}^{\SL_2(\mathbb{F}_{\mathfrak{p}})}(\chi_{-j})$, realized on a fiber $\pi_{\mathfrak{p}}^{-1}(\sigma) \cong \mathbb{F}_{\mathfrak{p}}^2\setminus\{0\}$ as functions $s : \mathbb{F}_{\mathfrak{p}}^2\setminus\{0\} \to \overline{\mathbb{E}}$ satisfying $s(av) = a^j s(v)$ for all $a \in \mathbb{F}_{\mathfrak{p}}^\times$.
\end{proposition}
\begin{proof}
Write $t_a = \operatorname{diag}(a, a^{-1}) \in T$. Since $|T| = q_{\mathfrak{p}} - 1$ is odd, $\overline{\mathbb{E}}[T]$ is semisimple with orthogonal primitive idempotents $e_j = (q_{\mathfrak{p}}-1)^{-1}\sum_{a\in\mathbb{F}_{\mathfrak{p}}^\times} \chi_j(t_a)^{-1}\,[t_a] = \sum_{a\in\mathbb{F}_{\mathfrak{p}}^\times} a^{-j}\,[t_a]$. Applying these global idempotents to $\pi_{\mathfrak{p},*}\mathcal{O}_{B_{\mathfrak{p}}} \otimes_{\mathbb{E}} \overline{\mathbb{E}}$ gives~\eqref{eq:deck-decomp}.

To identify the monodromy of each summand, fix a cell $\sigma$ of $B_0$ and a lift in $\widetilde{B}$, which identifies the fiber with right cosets and nonzero column vectors via
\begin{equation}\label{eq:fiber-bijection}
  \pi_{\mathfrak{p}}^{-1}(\sigma)
  \;\cong\; \Gamma_{\mathfrak{p}}\backslash\Gamma_0
  \;\xrightarrow{\;\sim\;}\; U\backslash \SL_2(\mathbb{F}_{\mathfrak{p}})
  \;\xrightarrow{\;\sim\;}\; \mathbb{F}_{\mathfrak{p}}^2\setminus\{0\},
  \qquad
  Ug \;\longmapsto\; g^{-1} e_1,
\end{equation}
with $e_1 = (1,0)^{\top} \in \mathbb{F}_{\mathfrak{p}}^2$. Under~\eqref{eq:fiber-bijection}, $t_a \in T$ acts on points by left multiplication $Ug \mapsto U(t_a g)$ (scalar rescaling $v \mapsto a^{-1}v$), so its action on functions is $(t_a \cdot s)(v) = s(av)$, while monodromy around loops in $B_0$ acts on the right by $Ug \mapsto Ugh$. Thus the $\chi_j$-eigenspace consists of functions $s$ satisfying $s(av) = a^j s(v)$. Passing to $F(g) = s(g^{-1}e_1)$ on $\SL_2(\mathbb{F}_{\mathfrak{p}})$, this homogeneity condition is equivalent to $F(t_a u g) = s(a^{-1}g^{-1}e_1) = a^{-j} F(g) = \chi_{-j}(t_a) F(g)$ for all $t_a \in T$ and $u \in U$. By definition, this is the right $\SL_2(\mathbb{F}_{\mathfrak{p}})$-module $\Ind_{TU}^{\SL_2(\mathbb{F}_{\mathfrak{p}})}(\chi_{-j})$ of dimension $[\SL_2(\mathbb{F}_{\mathfrak{p}}):TU] = q_{\mathfrak{p}}+1$.
\end{proof}

Substituting~\eqref{eq:deck-decomp} into the projection formula~\eqref{eq:proj-formula} decomposes the space of global $0$-cocycles on $B_{\mathfrak{p}}$ into $q_{\mathfrak{p}} - 1$ independent homogeneity sectors:
\begin{equation}\label{eq:H0-decomp}
  H^0\bigl(B_{\mathfrak{p}},\, \mathcal{L}_{B_{\mathfrak{p}}}(w)\bigr) \otimes_{\mathbb{E}} \overline{\mathbb{E}}
  \;=\;
  \bigoplus_{j \in \mathbb{Z}/(q_{\mathfrak{p}}-1)}
  H^0\Bigl(B_0,\, \mathcal{L}_{B_0}(w) \otimes \bigl(\pi_{\mathfrak{p},*}\mathcal{O}_{B_{\mathfrak{p}}}\bigr)^{\chi_j}\Bigr).
\end{equation}
Geometrically, on each fiber $\pi_{\mathfrak{p}}^{-1}(\sigma) \cong \mathbb{F}_{\mathfrak{p}}^2 \setminus \{0\}$, the deck group $T \cong \mathbb{F}_{\mathfrak{p}}^\times$ acts by radial rescaling while the quotient $(\mathbb{F}_{\mathfrak{p}}^2 \setminus \{0\})/T \cong \mathbb{P}^1(\mathbb{F}_{\mathfrak{p}})$ has $q_{\mathfrak{p}} + 1$ points. The decomposition~\eqref{eq:H0-decomp} thus separates global sections into $q_{\mathfrak{p}} - 1$ radial frequencies, each carrying a fiber of rank $q_{\mathfrak{p}} + 1$, matching all $(q_{\mathfrak{p}} - 1)(q_{\mathfrak{p}} + 1) = q_{\mathfrak{p}}^2 - 1$ sheets of the covering.

Because $X_{\mathfrak{p}}$ has $\Theta_\ell(q_{\mathfrak{p}}^2)$ cells, achieving constant rate requires $\Omega(q_{\mathfrak{p}}^2)$ linearly independent global $0$-cocycles in $H^0\bigl(B_{\mathfrak{p}}, \mathcal{L}_{B_{\mathfrak{p}}}(w)\bigr)$ at a fixed weight $w$ independent of $\mathfrak{p}$ (so that the local code parameters remain bounded as $\mathfrak{p}$ grows). Restricting a global section to the $q_{\mathfrak{p}}^2 - 1$ cells of a fiber produces a function on that fiber, and multiplying sections corresponds to pointwise multiplication of fiber functions. Since the integral formula~\eqref{eq:readout-ordered} evaluates $2^{\ell-1}$-fold products of such sections, we seek a large subspace of $H^0\bigl(B_{\mathfrak{p}}, \mathcal{L}_{B_{\mathfrak{p}}}(w)\bigr)$ whose fiber evaluations close under pointwise multiplication into a finite commutative $\mathbb{E}$-algebra.

\begin{proposition}[Fiber function algebra]\label{prop:fibre-rank}
There exist absolute constants $w \ge 1$ and $c > 0$ and a fixed finite field $\mathbb{E}_0$ (depending only on the fixed base $B_0$ and containing all chart data and the reference point $\xi$) such that, whenever the finite coefficient field $\mathbb{E}$ contains $\mathbb{E}_0$, for every sufficiently large even integer $m$ there exist a monic irreducible polynomial $\mathfrak{p}(x) \in \mathbb{F}_2[x]$ of degree $m_{\mathfrak{p}} = m$ (disjoint from $S$), integers $r \ge 1$ and $d_1, \dots, d_r \ge 1$, and a finite commutative $\mathbb{E}$-algebra, called the \emph{fiber function algebra},
\begin{equation}\label{eq:Ap-algebra}
  A_{\mathfrak{p}} \;=\; \prod_{\beta=1}^{r} \mathbb{F}_{\lvert\mathbb{E}\rvert^{d_\beta}},
  \qquad
  \dim_{\mathbb{E}} A_{\mathfrak{p}} \;=\; \sum_{\beta=1}^{r} d_\beta \;\ge\; c\, q_{\mathfrak{p}}^2,
\end{equation}
realized as an $\mathbb{E}$-subalgebra of the ring $\overline{\mathbb{E}}^{\Omega_\xi}$ of functions on a reference fiber $\Omega_\xi$ of size $q_{\mathfrak{p}}^2 - 1$, together with an $\mathbb{E}$-linear map $u \mapsto P_u$ from $A_{\mathfrak{p}}$ to $H^0\bigl(B_{\mathfrak{p}}, \mathcal{L}_{B_{\mathfrak{p}}}(w)\bigr)$ such that the normalized evaluation of $P_u$ on $\Omega_\xi$ equals $u$.
\end{proposition}

Feeding the sections $P_u$ into the source map~\eqref{eq:source-class} associates to every $u \in A_{\mathfrak{p}}$ a source $2$-cocycle $\alpha_{P_u} = p_F^*\omega_F \smile \iota_0(P_u) \in Z^2\bigl(X_{\mathfrak{p}}, \mathcal{L}_{X_{\mathfrak{p}}}(1)\bigr)$ and its cohomology class $[\alpha_{P_u}] \in H^2\bigl(X_{\mathfrak{p}}, \mathcal{L}_{X_{\mathfrak{p}}}(1)\bigr)$. Because $A_{\mathfrak{p}}$ is closed under pointwise multiplication on $\Omega_\xi$, the $2^{\ell-1}$-fold cup products entering the integral formula~\eqref{eq:readout-ordered} mirror multiplication in $A_{\mathfrak{p}}$. In Section~\ref{subsec:traces}, Theorem~\ref{thm:trace-pairing} will simultaneously deduce the injectivity of $u \mapsto [\alpha_{P_u}]$ (hence $\dim_{\mathbb{E}} H^2\bigl(X_{\mathfrak{p}}, \mathcal{L}_{X_{\mathfrak{p}}}(1)\bigr) \ge c\, q_{\mathfrak{p}}^2 = \Omega_\ell(N)$) and decouple these classes into $\Theta_\ell(N)$ independently addressable logical $R_\ell$ gates.

\paragraph{Technical details and proof of Proposition~\ref{prop:fibre-rank}.}
We begin by setting up Frobenius-covariant coordinates on $B_{\mathfrak{p}}$. Choose a root $\zeta_{\mathfrak{p}}^2 \in \mathbb{F}_{\mathfrak{p}}$ of $\mathfrak{p}(x)$ and denote its principal Frobenius orbit by $\tau_j \coloneqq \zeta_{\mathfrak{p}}^{2^j}$ for $j \in \mathbb{Z}/m_{\mathfrak{p}}$. For any nonzero $z \in \overline{\mathbb{F}}_2$ with $z^2 \notin \{\mathfrak{p}_1,\dots,\mathfrak{p}_{2^\ell}\}$, define
\begin{equation}\label{eq:rho-z}
  S(z) \;\coloneqq\; \begin{pmatrix} 1 & \omega \\ z & \omega^2 z \end{pmatrix},
  \qquad
  \rho_z(\gamma) \;\coloneqq\; S(z)^{-1}\iota(\gamma)(z^2)S(z),
\end{equation}
and conjugate $\iota_{\mathfrak{p}} \bmod \mathfrak{p}$ inside $\GL_2(\mathbb{F}_{\mathfrak{p}})$ so that $\rho_{\mathfrak{p}} \coloneqq \rho_{\zeta_{\mathfrak{p}}}$ (which leaves the covering $B_{\mathfrak{p}} \to B_0$ unchanged). Direct multiplication with~\eqref{eq:MJ-intertwine} gives $M_J(z^2)\Fr(S)(z) = z S(z)$ and $\det S(z) = z$, whence $\rho_{z^2}(\gamma) = \rho_z(\gamma)^{[2]}$ (entrywise squaring).

To evaluate sections at stationary nodes outside the walking places, let $\Sigma \subseteq \overline{\mathbb{F}}_2\setminus\{0\}$ be any finite set whose squares avoid $\{\mathfrak{p}_1,\dots,\mathfrak{p}_{2^\ell}\}$. Enlarge both pole bounds of the lattice system $V_\sigma^\Theta$ (Section~\ref{sec:witt}) at $\infty$ by $\lfloor |\Sigma|/2 \rfloor$, and the second bound by one more if $|\Sigma|$ is odd, and append the $|\Sigma|$ evaluation rows $s \mapsto \det(S(z)u_z, s(z^2))$ for column vectors $u_z \in \overline{\mathbb{E}}^2$. Write $D_\Sigma(\sigma; (u_z))$ for the resulting square determinant, and normalize it by
\begin{align}
  \widehat{D}_\Sigma\bigl(\sigma; (u_z)\bigr)
  \;\coloneqq\;
  \frac{D_\Sigma(\sigma; (u_z))}{\Delta(\Sigma)\prod_{z \in \Sigma} P(z)},
\end{align}
where $\beta_i \coloneqq y_{i,0}^{1/2} \in \mathbb{F}_{q_i}$, $P(z) \coloneqq \prod_{i=1}^{2^\ell}\prod_{a \in J_i}(z + \beta_i^{2^a})$, and $\Delta(\Sigma) \coloneqq \prod_{\{z,w\}\subseteq \Sigma}(z+w)$. Then $\widehat{D}_\Sigma$ has weight $1$ in the walking directions, is multilinear in the $u_z$, reduces to $\Theta(\sigma)$ when $\Sigma = \varnothing$, and transforms covariantly under $\gamma \in \Gamma_0$ as $\widehat{D}_\Sigma\bigl(\gamma\sigma; (u_z)\bigr) = \widehat{D}_\Sigma\bigl(\sigma; (\rho_z(\gamma)^{-1} u_z)\bigr)$. Write $\sigma = \gamma\sigma_0$ where $\sigma_0$ lies in the star of the standard all-zero vertex $v_*$ and $\gamma = a + bJ \in G_0$ is normalized by $\operatorname{Stab}_{G_0}(v_*) = \mathbb{F}_4^\times$ so that $a(0) = 1$, matching the frame character $\chi(\gamma) = \bar{a}(\infty)^{-1}$ at $\infty$ in~\eqref{eq:theta-extend}. Transporting to $\sigma_0$ replaces each auxiliary vector $u_z$ by $\rho_z(\gamma)^{-1} u_z$, scales $\Theta$ by $\chi(\gamma)$, and scales $\widehat{D}_\Sigma$ by $\chi(\gamma)^{1 + (|\Sigma|\bmod 2)}$ (each added pair of pole columns contributes determinant factor $1$, while an odd $|\Sigma|$ adds one extra second-component column contributing $\chi(\gamma)$). The net ratio factor $\chi(\gamma)^{|\Sigma|\bmod 2}$ is absorbed by $G_\sigma = \operatorname{diag}(\chi, \chi^2)$ below, so solving the elimination system on the standard star $\sigma_0$ via $M_J(z^2)\Fr(S)(z) = z S(z)$ on any top cube $\sigma$ with $\Theta(\sigma) \ne 0$ replaces $S(z)$ by $S(z)\rho_z(\gamma)^{-1} = \iota(\gamma)(z^2)^{-1} S(z)$ and yields the ratio formula
\begin{equation}\label{eq:stationary-ratio}
  \frac{\widehat{D}_\Sigma(\sigma; (u_z))}{\Theta(\sigma)} \;=\; d_\Sigma(\mathcal{Q}_0),
\end{equation}
where (indexing the two rows of $2\times 2$ matrices by $0, 1$)
\begin{align}
  d_\Sigma(\mathcal{Q}) \;\coloneqq\;
  \frac{\det\bigl(z^j (\mathcal{Q}(z)u_z)_{j\bmod 2}\bigr)_{0\le j<|\Sigma|,\; z\in \Sigma}}{\Delta(\Sigma)},
  \qquad
  \mathcal{Q}_0(z) \;\coloneqq\; \frac{\operatorname{diag}(1, z^{-1})\,G_\sigma M_\sigma(z^2) S(z)\rho_z(\gamma)^{-1}}{P(z)}.
\end{align}
Here $M_\sigma(x)$ is the $2\times 2$ polynomial matrix of degree $g_0$ with $\det M_\sigma(x) = P(z)^2$ ($x = z^2$) normalizing the moving columns of $\sigma$, and $G_\sigma = \operatorname{diag}(\chi, \chi^2) \in \SL_2(\overline{\mathbb{E}})$ ($\chi^3 = 1$) absorbs the frame character, so $\det\mathcal{Q}_0(z) = 1$. Write $\epsilon \coloneqq \bigl(\begin{smallmatrix}0&1\\1&0\end{smallmatrix}\bigr)$ and $\langle u, v\rangle \coloneqq u\epsilon v^{\top}$ for row vectors $u, v$, and recall from Section~\ref{sec:witt} that $2g_0 = \nu b_0$.

Fix $2b_0 + 3$ distinct elements $a_\alpha$ in a fixed auxiliary Frobenius orbit of sufficiently large even degree, each index $\alpha$ defining a \emph{chart} through the adjacent pair $(a_\alpha, a_\alpha^2)$. Suppressing $\alpha$ temporarily, write $f_z \coloneqq \widehat{D}_{\{z\}}$ (weight $1$), define the weight-$3$ chart scalar $\eta \coloneqq \langle f_a^{[2]}, f_{a^2}\rangle$, and define the weight-$3$ auxiliary row
\begin{align}
  t_z \;\coloneqq\;
  \begin{cases}
    \Theta\, f_a^{[2]}, & z = a^2, \\
    (a^2+z)z^{-1}\operatorname{contr}_{a^2}\bigl(\widehat{D}_{\{a^2,z\}},\, f_a^{[2]}\bigr), & z \ne a^2,
  \end{cases}
\end{align}
where $\operatorname{contr}_{a^2}$ pairs the $a^2$-row against $f_a^{[2]}$ via $\epsilon$. Writing $U_z^0, V_z^0$ for the rows of $\mathcal{Q}_0(z)$, $F_0 \coloneqq \langle (U_a^0)^{[2]}, U_{a^2}^0\rangle$, and $F_1 \coloneqq \langle (U_a^0)^{[2]}, V_{a^2}^0\rangle$, expanding the two-column determinant gives $\eta = \Theta^3 F_0$ and $t_z = \Theta^3(F_0 V_z^0 + a^2 F_1 U_z^0/z)$. On the chart locus $\Theta\eta \ne 0$, setting $N \coloneqq \bigl(\begin{smallmatrix}1 & 0 \\ a^2 F_1/F_0 & 1\end{smallmatrix}\bigr) G_\sigma M_\sigma$ therefore gives
\begin{align}
  \begin{pmatrix}f_z \\ t_z\end{pmatrix}
  \;=\; \operatorname{diag}(\Theta, \eta)\,\mathcal{Q}(z),
  \qquad
  \mathcal{Q}(z) \;\coloneqq\; \frac{\operatorname{diag}(1, z^{-1}) N(z^2) S(z)\rho_z(\gamma)^{-1}}{P(z)}.
\end{align}
Because this lower-triangular shear adds to each odd row of $d_\Sigma$ a constant multiple of the preceding row, $\widehat{D}_\Sigma = \Theta\,d_\Sigma(\mathcal{Q})$ continues to hold.

Put $H_0 \coloneqq \gcd(P, \Fr P)$ and $B(z) \coloneqq P(z)\Fr(P)(z)/H_0(z)^2$. Shifting each half-orbit interval $J_i$ by $1$ leaves two boundary endpoints per interval, so $\deg B = 2b_0$ and $B(0) \ne 0$. Define the polynomial matrix
\begin{align}
  \Phi(z^2) \;\coloneqq\; \frac{\Fr(N)(z^2) M_J(z^2)\adj(N(z^2))}{H_0(z)^2}.
\end{align}
At any common root of $P$ and $\Fr P$, $\adj(N(z^2))$ maps into the old moving-column kernel, which $M_J(z^2)$ carries into the kernel of $\Fr(N)(z^2)$ by~\eqref{eq:MJ-intertwine}, and since the numerator involves only even powers it is divisible by $H_0(z)^2$. By~\eqref{eq:MJ-intertwine} and $M_J(z^2)\Fr(S)(z) = z S(z)$, we have $\Fr(\rho_z(\gamma)) = \Fr(S)(z)^{-1}\Fr(\iota(\gamma))(z^2)\Fr(S)(z) = S(z)^{-1}\iota(\gamma)(z^2)S(z) = \rho_z(\gamma)$ in the formal variable $z$, so the right factor $\rho_z(\gamma)^{-1}$ cancels identically in $\Fr(\mathcal{Q})(z)\,\mathcal{Q}(z)^{-1}$. Direct multiplication therefore gives the \emph{Frobenius connection}
\begin{equation}\label{eq:fibre-connection}
  \mathcal{R}(z) \;\coloneqq\; \Fr(\mathcal{Q})(z)\,\mathcal{Q}(z)^{-1}
  \;=\; \frac{1}{z^2 B(z)}
  \begin{pmatrix}
    z\,\Phi_{00}(z^2) & z^2\,\Phi_{01}(z^2) \\
    \Phi_{10}(z^2) & z\,\Phi_{11}(z^2)
  \end{pmatrix}.
\end{equation}
With $x = z^2$, this gives $\det\Phi(x) = x B(\sqrt{x})^2$. Comparing leading terms of $N$ shows that $\deg_x \Phi_{00}, \deg_x \Phi_{11} \le b_0$, while $\Phi_{01}$ is monic of degree $b_0$ (independent of the shear) and $\Phi_{10}$ is monic of degree $b_0 + 1$. At $x = 0$, setting $v_0 \coloneqq N(0)e_1$ yields $\Phi(0) = H_0(0)^{-2} v_0^{[2]} v_0^{\top}\epsilon$, and hence $\Phi(0)^{[2]}\Phi(0) = 0$.

On chart $\alpha$, we have $\eta_\alpha/\Theta^3 = \Phi_{01}(a_\alpha^4)/B(a_\alpha^2)$. Interpolating the leading coefficient $1$ of $\Phi_{01}$ across $b_0+1$ auxiliary pairs yields fixed constants $c_\alpha$ such that
\begin{align}
  \Theta\Bigl(\sum_\alpha c_\alpha \eta_\alpha - \Theta^3\Bigr) \;=\; 0
\end{align}
identically on $B_0$. Likewise, the weight-$12$ matrix
\begin{align}
  \begin{pmatrix}
    \eta_\alpha^3 \langle f_z^{[2]}, f_{z^2}\rangle & \Theta \eta_\alpha^2 \langle f_z^{[2]}, t_{z^2}\rangle \\
    \Theta^2 \eta_\alpha \langle t_z^{[2]}, f_{z^2}\rangle & \Theta^3 \langle t_z^{[2]}, t_{z^2}\rangle
  \end{pmatrix}\epsilon
\end{align}
equals $\Theta^3\eta_\alpha^3 \mathcal{R}(z^2)$ on chart $\alpha$. Clearing the known node factors in~\eqref{eq:fibre-connection} and interpolating in $z^4$ at $b_0 + 2$ auxiliary pairs defines globally a weight-$12$ polynomial matrix $\Phi_\alpha(x)$ agreeing with $\Theta^3\eta_\alpha^3 \Phi(x)$ on chart $\alpha$. Collect the fixed list $Z$ of at most $1 + (2b_0+3)(1+4(2b_0+3))$ base scalar sections on $B_0$: $\Theta$ (weight $1$), the chart scalars $\eta_\alpha$ (weight $3$), and the coefficients of $\Phi_\alpha$ (weight $12$). Multiplying the degree, leading-coefficient, determinant, and $\Phi(0)^{[2]}\Phi(0) = 0$ identities by $\Theta\eta_\alpha$ yields a finite family of homogeneous polynomial relations in $Z$ of weight at most $40$ holding everywhere on $B_0$.

For any point $\xi$ satisfying these relations with $\Theta(\xi) = 1$, choose a chart $\alpha$ with $\eta_\alpha(\xi) \ne 0$, set $\Phi = \Phi_\alpha/(\Theta^3\eta_\alpha^3)$ in~\eqref{eq:fibre-connection}, and define the reference fiber $\Omega_\xi$ to be the set of nonzero solutions $(w_j)_{j\in\mathbb{Z}/m_{\mathfrak{p}}}$ of the cyclic Frobenius system
\begin{equation}\label{eq:fibre-system}
  w_j^{[2]} \;=\; \mathcal{R}(\tau_{j+1})\,w_{j+1},
  \qquad
  w_j = (U_j, V_j)^{\top}, \quad j \in \mathbb{Z}/m_{\mathfrak{p}}.
\end{equation}
On any actual top cube $\sigma \in B_0(2^\ell)$ lying in chart $\alpha$, substituting $w_j = \mathcal{Q}(\tau_j) v^{[2^j]}$ reduces~\eqref{eq:fibre-system} to $v^{[q_{\mathfrak{p}}]} = v$, identifying $\pi_{\mathfrak{p}}^{-1}(\sigma) \cong \mathbb{F}_{\mathfrak{p}}^2\setminus\{0\}$ canonically with $\Omega_\sigma$.

\begin{proof}[Proof of Proposition~\ref{prop:fibre-rank}]
Fix a point $\xi$ as above (with $\Theta(\xi) = 1$ and $\eta_\alpha(\xi) \ne 0$), and let $\mathbb{E}_0$ be a finite field containing all chart data, $\xi$, and normalization constants (all depending only on $B_0$, before choosing $\mathfrak{p}$), assuming $\mathbb{E} \supseteq \mathbb{E}_0$. Suppressing the chart index $\alpha$, write $\eta \coloneqq \eta_\alpha$.

We first construct weight-$8$ global sections realizing arbitrary minors of the symmetric $m_{\mathfrak{p}} \times m_{\mathfrak{p}}$ matrix $\mathcal{K}$ on $\Omega_\xi$ defined by
\begin{equation}\label{eq:fibre-minor}
  \mathcal{K}_{ii} \;\coloneqq\; U_i V_i,
  \qquad
  \mathcal{K}_{ij} \;\coloneqq\; \frac{\sqrt{\tau_i\tau_j}}{\tau_i + \tau_j}(U_i V_j + V_i U_j)
  \quad (i \ne j),
\end{equation}
where all square roots are unique in $\overline{\mathbb{E}}$. For any subset $\Sigma$ of the principal nodes $\{\tau_j\}$, let $d_\Sigma = d_\Sigma(\mathcal{Q})$, and let $c_\Sigma$ be the same determinant with the two rows of $\mathcal{Q}$ interchanged. Then $\Theta\eta\, d_\Sigma = \eta \widehat{D}_\Sigma$ has weight $4$. To realize $\Theta\eta\, c_\Sigma$ globally at weight $4$, adjoin a node $z$ from an auxiliary Frobenius orbit (chosen after $\mathfrak{p}$) of even degree $> m_{\mathfrak{p}}$ disjoint from all previous orbits, contract the $z$-slot of $\widehat{D}_{\Sigma\cup\{z\}}$ with $t_z$, and multiply by $p_\Sigma(z) \coloneqq \prod_{x\in \Sigma}(z+x)$. On the chart, contraction replaces the $z$-column by $\Theta\eta\, e_1$, giving a polynomial in $z$ of degree at most $m_{\mathfrak{p}}$ whose constant term is $\Theta\eta\,p_\Sigma(0)\,c_\Sigma$. Interpolating at $z = 0$ over the auxiliary orbit and dividing by $p_\Sigma(0)$ yields a globally covariant weight-$4$ expression.

Let $P_\tau(x) \coloneqq \prod_{j=0}^{m_{\mathfrak{p}}-1}(x+\tau_j)$, $s_j \coloneqq (P_\tau'(\tau_j)\sqrt{\tau_j})^{-1}$, and $H_{ij} \coloneqq \tau_j^i s_j$ ($0 \le i, j < m_{\mathfrak{p}}$), and define the complementary symmetric idempotents
\begin{align}
  \Pi_1 \;\coloneqq\; H^{-1}\operatorname{diag}(i \bmod 2)\, H,
  \qquad
  \Pi_0 \;\coloneqq\; I_{m_{\mathfrak{p}}} + \Pi_1.
\end{align}
In terms of the Lagrange basis $L_i$ at $\tau_i$, we have $(\Pi_1)_{ij} = s_i^{-1}\tau_j L_i'(\tau_j)s_j = \sqrt{\tau_i\tau_j}/(\tau_i+\tau_j)$ for $i \ne j$. Index the $2m_{\mathfrak{p}}$ principal node columns by $(\mathbb{Z}/m_{\mathfrak{p}}) \times \{1, 2\}$, listing all first coordinates $(j, 1)$ before all second coordinates $(j, 2)$, let $\mathcal{Q}_\oplus$ be the block direct sum of the $\mathcal{Q}(\tau_j)$, and set $F_D \coloneqq [\Pi_0, \Pi_1]\,\mathcal{Q}_\oplus$ and $F_C \coloneqq [\Pi_1, \Pi_0]\,\mathcal{Q}_\oplus$. Every $m_{\mathfrak{p}} \times m_{\mathfrak{p}}$ minor of $F_D$ (resp.\ $F_C$) multiplied by $\Theta\eta$ has weight $4$: if $S_2$ and $\Sigma$ are the sets of nodes contributing two and one columns, left-multiplying by $H$ and replacing the remaining row powers by $z^{2a+\delta}\prod_{x\in S_2}(z^2+x^2)$ via monic row operations (with even $m_{\mathfrak{p}}$ ensuring equal row counts) factors the minor as an explicit node constant times $\Theta\eta\, d_\Sigma$ (resp.\ $\Theta\eta\, c_\Sigma$). Denote the resulting covariant weight-$4$ section for an $m_{\mathfrak{p}}$-element column subset $S \subseteq (\mathbb{Z}/m_{\mathfrak{p}})\times\{1,2\}$ by $\mathcal{E}_D(S)$ (resp.\ $\mathcal{E}_C(S)$), extended by $0$ when columns repeat.

For any two index sets $I, K \subseteq \mathbb{Z}/m_{\mathfrak{p}}$ of equal size $d$, write $I_1 \coloneqq I \times \{1\}$ and $K_1 \coloneqq K \times \{1\}$, and for any column subset $L \subseteq (\mathbb{Z}/m_{\mathfrak{p}})\times\{1,2\}$ let $\epsilon(L)$ denote its image under swapping the two blocks $(j, 1) \leftrightarrow (j, 2)$. Define the weight-$8$ section
\begin{align}
  D_{I,K} \;\coloneqq\; \sum_{|L| = m_{\mathfrak{p}}-d}
  \mathcal{E}_D(K_1 \cup L)\,\mathcal{E}_C\bigl(I_1 \cup \epsilon(L)\bigr).
\end{align}
Summing over $L$ and $\epsilon(L)$ contracts the $m_{\mathfrak{p}} - d$ paired columns against the $\SL_2$-invariant pairing $\epsilon \otimes I_{m_{\mathfrak{p}}}$, while the remaining first-block columns correspond to $e_1$, which is fixed by $\Gamma_{\mathfrak{p}}$. Hence $D_{I,K} \in H^0\bigl(B_{\mathfrak{p}}, \mathcal{L}_{B_{\mathfrak{p}}}(8)\bigr)$. On the chart, writing $A_K$ and $B_I$ for the submatrices of $F_D$ and $F_C$ indexed by $K_1$ and $I_1$, we have $F_D(\epsilon\otimes I_{m_{\mathfrak{p}}})F_C^{\top} = \Pi_0^2 + \Pi_1^2 = I_{m_{\mathfrak{p}}}$. Expanding $\det\bigl(\begin{smallmatrix}F_D(\epsilon\otimes I_{m_{\mathfrak{p}}})F_C^{\top} & A_K\\ B_I^{\top} & 0\end{smallmatrix}\bigr)$ by Cauchy--Binet and Schur complement gives
\begin{align}
  \frac{D_{I,K}}{(\Theta\eta)^2} \;=\; \det(B_I^{\top} A_K) \;=\; \det\mathcal{K}[I, K],
\end{align}
since the product of first blocks is $\operatorname{diag}(U)\Pi_1\operatorname{diag}(V) + \operatorname{diag}(V)\Pi_0\operatorname{diag}(U) = \mathcal{K}$.

Next, form products of at most $7$ sections $D_{I,K}$ (weight $8$ each) and at most $28$ weight-$3$ coordinate entries $\Theta^2 f_{\tau_j}(e_1), t_{\tau_j}(e_1)$, padded by $\Theta$ to the fixed intermediate weight $w_0 \coloneqq 7\cdot 8 + 28\cdot 3 = 140$, and let $V$ be the $\overline{\mathbb{E}}$-span of their normalized evaluations on $\Omega_\xi$. Setting $\varrho \coloneqq \eta/\Theta^3$, dividing by $\Theta^{w_0}$ sends the three factor types to $\varrho^2\det\mathcal{K}[I,K]$, $U_j$, and $\varrho V_j$, with at most $42$ powers of $\varrho$ per product.

To bound $\dim V$ from below, normalize $\mathcal{R}$ at $z = 0$. Since $\det\Phi(x)$ has a simple zero at $x = 0$ and $\Phi(0)^{[2]}\Phi(0) = 0$, rescaling a kernel vector $v_0$ by a cube root yields $\Phi(0) = B(0)v_0^{[2]}v_0^{\top}\epsilon$. Choose $L = \bigl(\begin{smallmatrix}k_1 & k_2\\ k_3 & k_4\end{smallmatrix}\bigr) \in \SL_2(\overline{\mathbb{E}})$ sending $v_0$ to $e_1$. Changing coordinates via $w_j \mapsto \operatorname{diag}(1,\tau_j^{-1}) L \operatorname{diag}(1,\tau_j) w_j$ replaces $\Phi$ by $L^{[2]}\Phi L^{-1}$, whose constant term has only entry $(0,1)$ nonzero, equal to $B(0)$, and differentiating the determinant forces derivative $B(0)$ in entry $(1,0)$. Thus the transformed connection is regular at $z = 0$ with value $\epsilon$, and after cancelling $z^2$ in~\eqref{eq:fibre-connection} its numerator and denominator have degrees at most $2b_0 + 2$. Direct substitution shows that the transformed matrix $\widetilde{\mathcal{K}}$ satisfies
\begin{align}
  \widetilde{\mathcal{K}} - \mathcal{K}
  \;=\; Y\begin{pmatrix}k_1 k_3 & k_2 k_3 \\ k_2 k_3 & k_2 k_4\end{pmatrix}Y^{\top},
  \qquad
  Y_{i,\cdot} \;\coloneqq\; \bigl(U_i/\sqrt{\tau_i},\; \sqrt{\tau_i}V_i\bigr),
\end{align}
a correction of rank at most $2$. Expanding $\det\widetilde{\mathcal{K}}[I,K]$ therefore requires at most $4$ extra coordinate factors per minor, matching our budget $28 = 7\cdot 4$. We work in these normalized coordinates below.

Treat $\theta$ as an indeterminate and set $\tau_j = \theta^{2^{j+1}}$. On a nonwrapping interval starting at $0$, define $Q_0 \coloneqq S(1)$, $Q_{j+1} \coloneqq \mathcal{R}(\tau_{j+1})^{-1}Q_j^{[2]}$, and $w_j = Q_j(x^{2^j}, y^{2^j})^{\top}$. Since $\epsilon S(1)^{[2]} = S(1)$, every $Q_j$ specializes to $S(1)$ at $\theta = 0$. For the binary support $I_a$ of a nonnegative integer $a$, put $F_a \coloneqq \det\widetilde{\mathcal{K}}[I_a, I_a]$ and $G_a \coloneqq \det\widetilde{\mathcal{K}}[I_a, I_a+1]$ (of homogeneous degrees $2a$ and $3a$ in $x,y$). Because the off-diagonal factor $\sqrt{\tau_i\tau_j}/(\tau_i+\tau_j)$ has $\theta$-valuation $|2^j-2^i|$, scaling row $i$ of $G_a$ by $\theta^{2^i}$ and column $j+1$ by $\theta^{-2^{j+1}}$ produces a matrix regular at $\theta = 0$ that is unit triangular at $(x,y) = (\omega, 1)$. Consequently,
\begin{align}
  F_a\big|_{\theta=0} \;=\; (x^2 + xy + y^2)^a,
  \qquad
  (\theta^{-a} G_a)\big|_{\theta=0,\, x=\omega,\, y=1} \;=\; 1.
\end{align}
Set $g \coloneqq \lfloor(m_{\mathfrak{p}}-13)/3\rfloor$, $D_0 \coloneqq 2^g$, $L_0 \coloneqq 16 D_0$, and $d_0 \coloneqq 12 D_0 - 6$. The $D_0$ forms $F_{6D_0-6-6l} G_{4l+2}$ ($0 \le l < D_0$) all have degree $d_0$, use nodes $0,\dots,g+2$, and after dividing by $\theta^{4l+2}$ and specializing at $\theta = 0, y = 1$ have distinct vanishing orders $6D_0 - 6 - 6l$ at $x = \omega$, so they are linearly independent over $\overline{\mathbb{E}}(\theta)$.

Repeating this construction at starting positions $s \in \{0,\, g+4,\, 2g+8\}$ (with last node $3g+10 \le m_{\mathfrak{p}}-3$), applying inverse $2^s$-Frobenius to the connection coefficients before raising to $2^s$, and conjugating by the invertible matrix $M_s$ satisfying $S(1)^{[2^s]}M_s^{[2^s]} = Q_s$ yields three families of $D_0$ independent two-minor forms of degrees $d_0, L_0 d_0, L_0^2 d_0$. Since $Q_j$ has numerator and denominator degrees bounded by $(2b_0+2)j 2^{j+1}$, clearing denominators in a maximal nonzero coefficient minor costs degree $O((b_0+1)m_{\mathfrak{p}} D_0^2)$. Avoiding its roots across all intervals and conjugates, all poles of $\mathcal{R}$, and all proper subfields of $\mathbb{F}_{\mathfrak{p}}$ excludes only $O((b_0+1)m_{\mathfrak{p}}^2 D_0^2 + \sqrt{q_{\mathfrak{p}}}) = o(q_{\mathfrak{p}})$ elements of $\mathbb{F}_{\mathfrak{p}}$. Pick any remaining $\theta \in \mathbb{F}_{\mathfrak{p}}$, set $\zeta_{\mathfrak{p}} \coloneqq \theta^2$, and let $\mathfrak{p}(x)$ be the minimal polynomial of $\zeta_{\mathfrak{p}}^2$ (of degree $m_{\mathfrak{p}} = m$).

Since $d_0 < L_0$ and the exponents in the second and third families are multiples of $L_0$ and $L_0^2$, base-$L_0$ uniqueness shows that products of the three families give $D_0^3$ linearly independent six-minor forms of degree $d_0(1 + L_0 + L_0^2) < 3072 D_0^3 \le 3q_{\mathfrak{p}}/8$. Multiply each by a seventh factor $\det\widetilde{\mathcal{K}}[\Sigma, \Sigma]$ as $\Sigma$ ranges over all $q_{\mathfrak{p}}/8$ even subsets of $\{0,\dots,m_{\mathfrak{p}}-3\}$. Rebuilding $\Pi_0, \Pi_1$ on $\Sigma$ alone factors $\det\widetilde{\mathcal{K}}[\Sigma, \Sigma]$ as $\det(\Pi_1\operatorname{diag}(U) + \Pi_0\operatorname{diag}(V))$ times its swapped counterpart, both nonzero since both evaluate to $1$ at all-ones vectors. By binary-digit uniqueness, these $q_{\mathfrak{p}}/8$ multipliers have distinct degrees $2\sum_{j\in \Sigma} 2^j < q_{\mathfrak{p}}/2$. Their products therefore fall into $q_{\mathfrak{p}}/8$ distinct homogeneity degrees modulo $q_{\mathfrak{p}} - 1$ (corresponding to distinct character eigenspaces in~\eqref{eq:deck-decomp}) and form a direct sum of dimension at least $(q_{\mathfrak{p}}/8)D_0^3 \ge 2^{-18}q_{\mathfrak{p}}^2$ in positive degrees strictly below $q_{\mathfrak{p}}$. The closing equation $Q_{m_{\mathfrak{p}}}(x^{q_{\mathfrak{p}}}, y^{q_{\mathfrak{p}}})^{\top} = S(1)(x,y)^{\top}$ has coprime leading monomials $x^{q_{\mathfrak{p}}}, y^{q_{\mathfrak{p}}}$ (forming a Gr\"obner basis of a reduced quotient of dimension $q_{\mathfrak{p}}^2$ by its invertible constant Jacobian), so no nonzero polynomial of degree $< q_{\mathfrak{p}}$ vanishes on all $q_{\mathfrak{p}}^2$ solutions. Removing the zero solution preserves linear independence, proving $\dim V \ge 2^{-18}q_{\mathfrak{p}}^2$. Since the matrix $L$ above is used solely as an auxiliary coordinate normalization on $\Omega_\xi$ to establish this dimension bound (preserving the span $V$), we now return to the original unnormalized coordinates $(U_j, V_j)$ and matrix $\mathcal{K}$ for the remainder of the argument.

It remains to pass from the vector space $V$ to a large commutative $\mathbb{E}$-subalgebra of $\overline{\mathbb{E}}^{\Omega_\xi}$. For any two spaces $U_1, U_2$ of functions on a finite set containing $\one$ whose product span $U_1 U_2$ has only constant multipliers, we claim $\dim(U_1 U_2) \ge \dim U_1 + \dim U_2 - 1$. Indeed, let $u_i, v_i$ be the evaluation column vectors at points $i$. Select a basis among $\{u_i \otimes v_i\}$, place each basis index in its own block, and for each non-basis index merge all blocks meeting its basis expansion. Merging $a$ blocks reduces the rank of the direct-sum tensor from at least $a$ to $1$, so the two summation maps have kernel dimensions summing to at least $a-1$. By induction, every block $C$ satisfies $\dim(\operatorname{span}_{i\in C} u_i) + \dim(\operatorname{span}_{i\in C} v_i) \le |C| + 1$. Each final block indicator is a multiplier of $U_1 U_2$, forcing a single block and establishing the claim.

For an integer $s_* \ge 1$ to be chosen next, let $W \coloneqq V^{s_*}$ (realized by global sections of weight $w \coloneqq w_0 s_*$), and partition $\Omega_\xi$ into equivalence classes (blocks) on which every multiplier of $W$ is constant. By interpolation, each block indicator is a multiplier of $W$ and hence lies in $W$ (since $\one \in W$). On any nonsingleton block $C$, the restricted spaces $V_C^j$ ($1 \le j \le s_*$) admit only constant multipliers, since otherwise extending by zero would split $C$. Iterating the growth inequality gives $1 + s_*(\dim V_C - 1) \le \dim V_C^{s_*} \le |C| - 1$, whence $|C| \ge s_* + 2$ and $\dim V_C \le 2|C|/(s_* + 2)$. Summing over all blocks shows that the number $L$ of singleton blocks obeys
\begin{align}
  L \;\ge\; \dim V - \frac{2(|\Omega_\xi| - \dim V)}{s_*}.
\end{align}
Choosing $s_* \coloneqq 2^{20}$ gives $2(|\Omega_\xi| - \dim V)/s_* \le 2^{-19}q_{\mathfrak{p}}^2 \le \frac{1}{2}\dim V$, so $L \ge 2^{-19}q_{\mathfrak{p}}^2$; we set $c \coloneqq 2^{-19}$ and $w \coloneqq w_0 s_*$.

Finally, write $\lvert\mathbb{E}\rvert = 2^f$. The Frobenius automorphism $\sigma_{\mathbb{E}} \in \operatorname{Gal}(\overline{\mathbb{E}}/\mathbb{E})$ shifts principal nodes by $f$, acts on $\Omega_\xi$ by $(\sigma_{\mathbb{E}} w)_{j+f} = w_j^{[2^f]}$, and commutes with both the global section map and evaluation on $\Omega_\xi$ (by equivariance of stationary columns and full-orbit interpolation). Thus the $L$ singleton blocks form a $\sigma_{\mathbb{E}}$-stable subset of $\Omega_\xi$. Let $r$ be the number of $\sigma_{\mathbb{E}}$-orbits on this subset and $d_1,\dots,d_r$ their orbit lengths. The $\sigma_{\mathbb{E}}$-equivariant functions supported on the singleton blocks form the $\mathbb{E}$-subalgebra $A_{\mathfrak{p}} = \prod_{\beta=1}^{r} \mathbb{F}_{\lvert\mathbb{E}\rvert^{d_\beta}} \subseteq \overline{\mathbb{E}}^{\Omega_\xi}$ of dimension $\sum_{\beta=1}^{r} d_\beta = L \ge c\, q_{\mathfrak{p}}^2$. For each element $u$ in a chosen $\mathbb{E}$-basis of $A_{\mathfrak{p}}$, pick a formal weight-$w$ preimage $P_u'$ over a finite extension $\mathbb{E}_1/\mathbb{E}$ of degree $d'$ divisible by the order of the node permutation, choose $\eta_0 \in \mathbb{E}_1$ with $\Tr_{\mathbb{E}_1/\mathbb{E}}(\eta_0) = 1$, and set $P_u \coloneqq \sum_{j=0}^{d'-1} \sigma_{\mathbb{E}}^j(\eta_0 P_u')$. Then $P_u$ is $\sigma_{\mathbb{E}}$-invariant, evaluates to $u$ on $\Omega_\xi$, and defines a genuine global $0$-cocycle in $H^0\bigl(B_{\mathfrak{p}}, \mathcal{L}_{B_{\mathfrak{p}}}(w)\bigr)$ over $\mathbb{E}$ without dividing by orbit lengths. Extending $\mathbb{E}$-linearly from this basis gives the desired linear map $u \mapsto P_u$ on all of $A_{\mathfrak{p}}$.
\end{proof}

\subsection{Decoupled phase gates}\label{subsec:traces}
From Proposition~\ref{prop:fibre-rank}, every element $u \in A_{\mathfrak{p}}$ is represented by a global $0$-cocycle $P_u \in H^0\bigl(B_{\mathfrak{p}}, \mathcal{L}_{B_{\mathfrak{p}}}(w)\bigr)$, which yields a source $2$-cocycle $\alpha_{P_u} \in Z^2\bigl(X_{\mathfrak{p}}, \mathcal{L}_{X_{\mathfrak{p}}}(1)\bigr)$ and its explicit cocycle lift $\widetilde{\alpha}_{P_u} \in Z^2\bigl(X_{\mathfrak{p}}, W_\ell\mathcal{L}_{X_{\mathfrak{p}}}(1)\bigr)$ via~\eqref{eq:source-class} and~\eqref{eq:closed-lift}. To turn these cocycles into independently addressable logical $R_\ell$ gates, we need admissible base multipliers $g$ on $B_{\mathfrak{p}}$ whose total-space integrals separate different logical coordinates in $2^{\ell-1}$-fold cup products. By Theorem~\ref{prop:readout}(3) and $\mu_{B_{\mathfrak{p}}} = \pi_{\mathfrak{p}}^*\mu_{B_0}$, any such integral splits into an outer integral over the fixed base $B_0$ of an inner sum over each covering fiber:
\begin{equation}\label{eq:base-fiber-split}
  \int_{X_{\mathfrak{p}}} g\,\widetilde{\alpha}_{P_{u_1}}\cdots\widetilde{\alpha}_{P_{u_{2^{\ell-1}}}}\, d\mu_{X_{\mathfrak{p}}}
  \;=\;
  \int_{B_0} \left(\sum_{\widetilde{\sigma} \in \pi_{\mathfrak{p}}^{-1}(\sigma)} g(\widetilde{\sigma}) \prod_{i=1}^{2^{\ell-1}} \widehat{P}_{u_i}(\widetilde{\sigma})^{2^{\ell-1} n_0}\right) d\mu_{B_0}(\sigma).
\end{equation}
The right-hand side of~\eqref{eq:base-fiber-split} averages over all fibers of $B_0$, whereas $A_{\mathfrak{p}}$ only controls the sections $P_u$ on the single reference fiber $\Omega_\xi$. By choosing the multiplier $g$ appropriately, however, we can collapse the base integral onto $\Omega_\xi$ and realize every $W_\ell(\mathbb{E})$-linear functional on $W_\ell(A_{\mathfrak{p}})$ as a cohomology-invariant integral on $X_{\mathfrak{p}}$.

\begin{theorem}\label{thm:trace-pairing}
There exists a fixed integer $s \ge 0$ (independent of $\mathfrak{p}$) such that for every $W_\ell(\mathbb{E})$-linear functional $\lambda : W_\ell(A_{\mathfrak{p}}) \to W_\ell(\mathbb{E})$, there is an admissible base multiplier $g_\lambda$ on $B_{\mathfrak{p}}$ satisfying, for every $(u_1,\dots,u_{2^{\ell-1}}) \in A_{\mathfrak{p}}^{2^{\ell-1}}$,
\begin{equation}\label{eq:trace-pairing}
  \int_{X_{\mathfrak{p}}} g_\lambda\,\widetilde{\alpha}_{P_{u_1}}\cdots\widetilde{\alpha}_{P_{u_{2^{\ell-1}}}}\, d\mu_{X_{\mathfrak{p}}}
  \;=\;
  \Fr^s\!\bigl(\lambda(\widehat{u}_1\cdots\widehat{u}_{2^{\ell-1}})\bigr).
\end{equation}
\end{theorem}

Theorem~\ref{thm:trace-pairing} converts the cohomological problem on $X_{\mathfrak{p}}$ into pure linear algebra over $W_\ell(A_{\mathfrak{p}})$: we no longer need to touch cocycles or integrals on $X_{\mathfrak{p}}$, since every $W_\ell(\mathbb{E})$-linear functional on $W_\ell(A_{\mathfrak{p}})$ is automatically implemented by a multiplier $g_\lambda$. As an immediate consequence, the semilinear map $A_{\mathfrak{p}} \to H^2\bigl(X_{\mathfrak{p}}, \mathcal{L}_{X_{\mathfrak{p}}}(1)\bigr)$ given by $u \mapsto [\alpha_{P_u}]$ is injective (and hence so is $u \mapsto P_u$ into $H^0\bigl(B_{\mathfrak{p}}, \mathcal{L}_{B_{\mathfrak{p}}}(w)\bigr)$). Indeed, for any nonzero $u \in A_{\mathfrak{p}} = \prod_{\beta=1}^{r} \mathbb{F}_{\lvert\mathbb{E}\rvert^{d_\beta}}$, the power $u^{2^{\ell-1}}$ is nonzero because $A_{\mathfrak{p}}$ is a product of fields, so $\widehat{u}^{\,2^{\ell-1}}$ is nonzero modulo $2$ in $W_\ell(A_{\mathfrak{p}})$ and admits a $W_\ell(\mathbb{E})$-linear functional $\lambda$ with $\lambda(\widehat{u}^{\,2^{\ell-1}}) = 1$. Combining~\eqref{eq:witt-power} with~\eqref{eq:trace-pairing} gives
\begin{align}
  \int_{X_{\mathfrak{p}}} g_\lambda\,\mathfrak{P}^{\ell-1}\bigl([\alpha_{P_u}]\bigr)\, d\mu_{X_{\mathfrak{p}}}
  \;=\; \Fr^s\bigl(\lambda(\widehat{u}^{\,2^{\ell-1}})\bigr) \;=\; 1,
\end{align}
forcing $[\alpha_{P_u}] \ne 0$ and proving $\dim_{\mathbb{E}} H^2\bigl(X_{\mathfrak{p}}, \mathcal{L}_{X_{\mathfrak{p}}}(1)\bigr) \ge \dim_{\mathbb{E}} A_{\mathfrak{p}} \ge c\, q_{\mathfrak{p}}^2 = \Omega_\ell(N)$.

What remains is a structural obstacle in $A_{\mathfrak{p}}$ itself. Physically, $k$ independently addressable logical channels correspond to the split algebra $\mathbb{E}^k$ with coordinatewise multiplication, where distinct channels have zero crosstalk. Geometry, however, hands us $A_{\mathfrak{p}} = \prod_{\beta=1}^{r} \mathbb{F}_{\lvert\mathbb{E}\rvert^{d_\beta}}$, whose factors are large finite fields in which multiplication couples all coordinates together. To extract $\Omega_\ell(\dim_{\mathbb{E}} A_{\mathfrak{p}})$ decoupled channels from this entangled multiplication, we borrow a classic idea from algebraic coding theory and bilinear complexity: even though a field cannot contain $\mathbb{E}^k$ as a subalgebra, a pair of $\mathbb{E}$-linear maps $\phi : \mathbb{E}^k \to A_{\mathfrak{p}}$ and $\psi : A_{\mathfrak{p}} \to \mathbb{E}^k$ can still translate bounded-degree products in $A_{\mathfrak{p}}$ back into coordinatewise products in $\mathbb{E}^k$, with constant rate $k / \dim_{\mathbb{E}} A_{\mathfrak{p}}$ over a fixed field $\mathbb{E}$.

\begin{proposition}[Multiplicative decoder]\label{prop:decoder}
Assume $\mathbb{E} = \mathbb{F}_{q_0^2}$ for a power $q_0$ of $2$. Then there exist an integer $k \ge \dim_{\mathbb{E}} A_{\mathfrak{p}} / \bigl(2^{2\ell-2} q_0(q_0 + 1)\bigr)$ and $\mathbb{E}$-linear maps $\phi : \mathbb{E}^k \to A_{\mathfrak{p}}$ and $\psi : A_{\mathfrak{p}} \to \mathbb{E}^k$ such that for all $v_1, \dots, v_{2^{2\ell-2}} \in \mathbb{E}^k$,
\begin{equation}\label{eq:decoder}
  \psi\!\left(\prod_{j=1}^{2^{2\ell-2}} \phi(v_j)\right) \;=\; v_1 * \cdots * v_{2^{2\ell-2}},
\end{equation}
where $*$ denotes coordinatewise multiplication in $\mathbb{E}^k$.
\end{proposition}

Combining Theorem~\ref{thm:trace-pairing} with the multiplicative decoder of Proposition~\ref{prop:decoder} decouples $k = \Theta_\ell(q_{\mathfrak{p}}^2)$ logical coordinates across all $\ell$ Witt levels simultaneously.

\begin{theorem}[Gate amplification theorem]\label{thm:address}
There exist $k = \Theta_\ell(q_{\mathfrak{p}}^2)$ source $2$-cocycles $\alpha_1,\dots,\alpha_k \in Z^2\bigl(X_{\mathfrak{p}}, \mathcal{L}_{X_{\mathfrak{p}}}(1)\bigr)$ with explicit cocycle lifts $\widetilde{\alpha}_i \in Z^2\bigl(X_{\mathfrak{p}}, W_\ell\mathcal{L}_{X_{\mathfrak{p}}}(1)\bigr)$ and admissible base multipliers $g_1,\dots,g_k$ on $B_{\mathfrak{p}}$ such that for every $j \in \{1,\dots,k\}$ and every ordered tuple $(i_1,\dots,i_{2^{\ell-1}}) \in \{1,\dots,k\}^{2^{\ell-1}}$,
\begin{equation}\label{eq:kronecker}
  \int_{X_{\mathfrak{p}}} g_j\,\widetilde{\alpha}_{i_1}\cdots\widetilde{\alpha}_{i_{2^{\ell-1}}}\, d\mu_{X_{\mathfrak{p}}}
  \;=\; \prod_{a=1}^{2^{\ell-1}} \delta_{j, i_a}.
\end{equation}
Consequently, for every $(x_1,\dots,x_k) \in \mathbb{E}^k$,
\begin{equation}\label{eq:coord-readout}
  \int_{X_{\mathfrak{p}}} g_j\,\mathfrak{P}^{\ell-1}\Bigl(\sum_{i=1}^k x_i\,[\alpha_i]\Bigr)\, d\mu_{X_{\mathfrak{p}}}
  \;=\; \widehat{x}_j^{\,2^{2\ell-2}} \qquad (1 \le j \le k).
\end{equation}
In particular, the cohomology classes $[\alpha_1],\dots,[\alpha_k] \in H^2\bigl(X_{\mathfrak{p}}, \mathcal{L}_{X_{\mathfrak{p}}}(1)\bigr)$ are $\mathbb{E}$-linearly independent.
\end{theorem}
\begin{proof}
By Propositions~\ref{prop:fibre-rank} and~\ref{prop:decoder}, there exist an integer $k = \Theta_\ell(q_{\mathfrak{p}}^2)$ and $\mathbb{E}$-linear maps $\phi : \mathbb{E}^k \to A_{\mathfrak{p}}$ and $\psi : A_{\mathfrak{p}} \to \mathbb{E}^k$ satisfying~\eqref{eq:decoder}. Let $e_1,\dots,e_k$ be the standard basis of $\mathbb{E}^k$, set $u_i \coloneqq \phi(e_i) \in A_{\mathfrak{p}}$, and take $\alpha_i \coloneqq \alpha_{P_{u_i}}$ and $\widetilde{\alpha}_i \coloneqq \widetilde{\alpha}_{P_{u_i}}$ for $1 \le i \le k$. Because $\prod_{a=1}^{2^{\ell-1}} \delta_{j, i_a} \in \{0, 1\}$ is fixed by $\Fr^s$, Theorem~\ref{thm:trace-pairing} reduces~\eqref{eq:kronecker} to finding, for each $j \in \{1,\dots,k\}$, a $W_\ell(\mathbb{E})$-linear functional $\lambda_j : W_\ell(A_{\mathfrak{p}}) \to W_\ell(\mathbb{E})$ satisfying
\begin{equation}\label{eq:lambda-goal}
  \lambda_j\bigl(\widehat{u}_{i_1}\cdots\widehat{u}_{i_{2^{\ell-1}}}\bigr)
  \;=\; \prod_{a=1}^{2^{\ell-1}} \delta_{j, i_a}
  \qquad \text{for all } (i_1,\dots,i_{2^{\ell-1}}) \in \{1,\dots,k\}^{2^{\ell-1}},
\end{equation}
and then setting $g_j \coloneqq g_{\lambda_j}$.

Let $M \subseteq W_\ell(A_{\mathfrak{p}})$ be the $W_\ell(\mathbb{E})$-submodule spanned by all products $\widehat{z}_I \coloneqq \prod_{a=1}^{2^{\ell-1}} \widehat{u}_{i_a}$ over tuples $I = (i_1,\dots,i_{2^{\ell-1}}) \in \{1,\dots,k\}^{2^{\ell-1}}$. To check that~\eqref{eq:lambda-goal} gives a well-defined $W_\ell(\mathbb{E})$-linear map on $M$, suppose $\sum_I h_I \widehat{z}_I = 0$ in $W_\ell(A_{\mathfrak{p}})$ with $h_I \in W_\ell(\mathbb{E})$, and expand the corresponding formal Witt vector over $\mathbb{E}[X_1,\dots,X_k]$ into coordinates:
\begin{equation}\label{eq:formal-witt}
  \sum_I h_I \prod_{a=1}^{2^{\ell-1}} \widehat{X}_{i_a} \;=\; (F_0, F_1, \dots, F_{\ell-1}).
\end{equation}
Since the $r$-th Witt coordinate of $h_I\widehat{z}$ equals $(h_I)_r z^{2^r}$ and the $r$-th Witt addition polynomial has weight $2^r$ when coordinate $q$ is given weight $2^q$, each $F_r(X_1,\dots,X_k)$ is homogeneous of degree $d_r \coloneqq 2^{\ell-1}\cdot 2^r \le 2^{2\ell-2}$ and vanishes at $(u_1,\dots,u_k)$. Setting $u_* \coloneqq \phi(e_1 + \cdots + e_k)$, padding every monomial of $F_r$ by $u_*^{2^{2\ell-2} - d_r}$ and applying the $j$-th coordinate $\psi_j$ of~\eqref{eq:decoder} yields
\begin{equation}\label{eq:pad}
  F_r(e_j) \;=\; \psi_j\bigl(u_*^{2^{2\ell-2} - d_r}\, F_r(u_1,\dots,u_k)\bigr) \;=\; 0
  \qquad (0 \le r < \ell).
\end{equation}
Evaluating~\eqref{eq:formal-witt} at $e_j$ therefore gives $\sum_I h_I \prod_{a=1}^{2^{\ell-1}} \delta_{j, i_a} = 0$ in $W_\ell(\mathbb{E})$, so $\lambda_j : M \to W_\ell(\mathbb{E})$ is well defined.

Over the finite chain ring $W_\ell(\mathbb{E})$, Smith normal form provides a free basis $\{v_r\}$ of $W_\ell(A_{\mathfrak{p}})$ in which $M$ is generated by $\{2^{c_r} v_r\}$. Because $2^{\ell - c_r}\lambda_j(2^{c_r} v_r) = 0$, each value $\lambda_j(2^{c_r} v_r)$ is divisible by $2^{c_r}$, so $\lambda_j$ extends to a $W_\ell(\mathbb{E})$-linear functional on all of $W_\ell(A_{\mathfrak{p}})$, establishing~\eqref{eq:kronecker}. Finally, for any $(x_1,\dots,x_k) \in \mathbb{E}^k$, the sum $\sum_{i=1}^k \widehat{x}_i \widetilde{\alpha}_i$ is a cocycle lift of $\sum_{i=1}^k x_i \alpha_i$. By Proposition~\ref{prop:witt-op} and the $\Fr^{\ell-1}$-semilinearity of the integral (Theorem~\ref{prop:readout}(1)),
\begin{align}
  \int_{X_{\mathfrak{p}}} g_j\,\mathfrak{P}^{\ell-1}\Bigl(\sum_{i=1}^k x_i\,[\alpha_i]\Bigr)\, d\mu_{X_{\mathfrak{p}}}
  \;=\; \int_{X_{\mathfrak{p}}} g_j\,\Bigl(\sum_{i=1}^k \widehat{x}_i \widetilde{\alpha}_i\Bigr)^{2^{\ell-1}}\, d\mu_{X_{\mathfrak{p}}}
  \;=\; \Fr^{\ell-1}\bigl(\widehat{x}_j^{\,2^{\ell-1}}\bigr)
  \;=\; \widehat{x}_j^{\,2^{2\ell-2}},
\end{align}
which proves~\eqref{eq:coord-readout} and the $\mathbb{E}$-linear independence of $[\alpha_1],\dots,[\alpha_k]$.
\end{proof}

\paragraph{Technical details and proofs of Theorem~\ref{thm:trace-pairing} and Proposition~\ref{prop:decoder}.}
Let $R_0$ be the polynomial ring over $\overline{\mathbb{E}}$ in the $4b_0 + 3$ free coefficients of polynomials $a(x), e(x)$ of degree at most $b_0$ and monic polynomials $u(x), v(x)$ of degrees $b_0$ and $b_0 + 1$. Set $D_B(z) \coloneqq z^2 B(z)$ (of degree $2b_0 + 2$), $S_B(z^2) \coloneqq z^2 B(z)^2$, and
\begin{align}
  \widetilde{N}(z) \;\coloneqq\; \begin{pmatrix}z\,a(z^2) & z^2\,u(z^2) \\ v(z^2) & z\,e(z^2)\end{pmatrix}.
\end{align}
Let $I_B \subseteq R_0$ be the ideal generated by the $2b_0 + 1$ coefficients of $ae + uv - S_B$, which enforces $\det \widetilde{N}(z) = D_B(z)^2$. In the quotient ring $R \coloneqq R_0 / I_B$, let $\deg_R(g)$ denote the minimum total degree of a representative of $g$ in $R_0$ (with $\deg_R(0) = 0$).

\begin{lemma}\label{lem:fibre-filtration}
For every $g \in R$, one has $\deg_R(g^2) = 2\deg_R(g)$.
\end{lemma}
\begin{proof}
Set $u' = u - x^{b_0}$ and $v' = v - x^{b_0+1}$. The quadratic leading parts of the generators of $I_B$ generate the ideal $I_0$ of coefficients of $ae + u'v'$. On the zero locus of $I_0$, every nonzero matrix $\begin{pmatrix}a & u' \\ v' & e\end{pmatrix}$ has rank $1$ over $\overline{\mathbb{E}}(x)$ and hence factors over $\overline{\mathbb{E}}[x]$ as $(p_1, p_2)^{\top}(q_1, q_2)$ by B\'ezout's identity. Classifying by $j = \deg p_1$ (when $\deg p_1 \ge \deg p_2$) or $j = \deg p_2 - 1$ (otherwise), together with the boundary loci $\{a = u' = 0\}$ and $\{u' = e = 0\}$, covers the zero locus by $2b_0 + 2$ irreducible varieties, each of dimension $2b_0 + 2$ (having $2b_0 + 3$ parameters modulo scalar rescaling). Hence $\operatorname{ht}(I_0) = 2b_0 + 1$, so the generators of $I_0$ form a regular sequence (a complete intersection with no embedded primes). On each component, the Jacobian $e\dot a + v'\dot u + u'\dot v + a\dot e$ surjects onto all polynomials of degree $\le 2b_0$ at a test point of the form
\begin{align}
  \begin{pmatrix}x^{b_0} & x^j\\ x^{b_0-j} & 1\end{pmatrix},
  \quad
  \begin{pmatrix}1 & x^{b_0-j-1}\\ x^{j+1} & x^{b_0}\end{pmatrix},
  \quad
  \begin{pmatrix}0 & 0\\ 1 & x^{b_0}\end{pmatrix},
  \quad\text{or}\quad
  \begin{pmatrix}x^{b_0} & 0\\ 1 & 0\end{pmatrix}.
\end{align}
Thus $R_0/I_0$ is generically reduced on every component and therefore reduced.

Homogenizing the generators of $I_B$ by a new variable $s$ yields an ideal $H \subseteq R_0[s]$ for which $s$ is a non-zerodivisor modulo $H$ (by permuting the regular sequence at the homogeneous maximal ideal, hence globally by lowest degrees). Setting $s = 0$ shows that the initial ideal of $I_B$ is precisely $I_0$, so $\operatorname{gr} R \cong R_0/I_0$ is reduced. In characteristic $2$, every nonzero element of a reduced ring has nonzero square, proving $\deg_R(g^2) = 2\deg_R(g)$.
\end{proof}

Writing $w_i \coloneqq (X_i, Y_i)^{\top}$ for $i \in \mathbb{Z}/m_{\mathfrak{p}}$, consider the fiber coordinate algebra over $R$,
\begin{align}
  \mathcal{A} \;\coloneqq\; R[(X_i, Y_i)_{i\in\mathbb{Z}/m_{\mathfrak{p}}}] \big/ \bigl(w_i^{[2]} - D_B(\tau_{i+1})^{-1} \widetilde{N}(\tau_{i+1}) w_{i+1}\bigr)_i.
\end{align}
Its leading monomials in a graded order are pairwise coprime squares, so the squarefree monomials form a free $R$-basis of rank $4^{m_{\mathfrak{p}}}$. Define $\mathcal{K}$ over $\mathcal{A}$ by~\eqref{eq:fibre-minor} with $(X_i, Y_i)$ in place of $(U_i, V_i)$, and let $\mathcal{K}^+$ be the cyclically shifted matrix $\mathcal{K}^+_{ij} \coloneqq \mathcal{K}_{i+1,j+1}$. Since $\widetilde{N}(z)^{\top}\epsilon \widetilde{N}(s) + D_B(z)D_B(s)\epsilon$ vanishes at $s = z$, the matrix polynomial
\begin{align}
  L(z, s) \;\coloneqq\; \frac{\widetilde{N}(z)^{\top}\epsilon \widetilde{N}(s) + D_B(z)D_B(s)\epsilon}{z + s}
\end{align}
has degree $\le 2b_0 + 1$ in each variable and coefficient degree $\le 2$ in $R$. Setting $z = \tau_{i+1}$ and $s = \tau_{j+1}$, direct substitution (for $i \ne j$) and differentiation in $s$ at $s = z$ using $\widetilde{N}'(z) = \operatorname{diag}(a(z^2), e(z^2))$ and $\det \widetilde{N} = D_B^2$ (for $i = j$) yield the exact low-rank squaring identity
\begin{equation}\label{eq:fibre-update}
  \mathcal{K}_{ij}^2 + \mathcal{K}^+_{ij} \;=\; \frac{\sqrt{zs}}{D_B(z)D_B(s)}\, w_{i+1}^{\top} L(z,s) w_{j+1},
  \qquad
  \text{i.e.,}\quad \mathcal{K}^{[2]} \;=\; \mathcal{K}^+ + W C W^{\top},
\end{equation}
where $C$ is the $(4b_0+4)\times(4b_0+4)$ matrix of $2\times 2$ coefficients of $z^a s^c$ in $L(z,s)$ and row $i$ of $W$ concatenates $\sqrt{z}\,z^a w_{i+1}^{\top}/D_B(z)$ for $0 \le a < 2b_0 + 2$. By Cauchy--Binet, every minor of $W C W^{\top}$ of order $> 4b_0 + 4$ vanishes identically over $\mathcal{A}$, and a correction minor of order $l$ has coordinate degree $\le 2l$ and $R$-degree $\le 2l$.

For integers $u_0, a_0 \ge 0$, let $V_{u_0, a_0} \subseteq \mathcal{A}$ be the $\overline{\mathbb{E}}$-span of products of at most $u_0$ arbitrary minors of $\mathcal{K}$ times a coordinate monomial of degree $\le a_0$, and set $\Delta \coloneqq 4u_0(2b_0+2)$. Expanding each squared minor via~\eqref{eq:fibre-update} and reducing each squared coordinate once via the cyclic relation gives
\begin{equation}\label{eq:square-budget}
  f \in V_{u_0, a_0}
  \;\Longrightarrow\;
  f^2 = \sum_i c_i f_i,
  \qquad
  f_i \in V_{u_0, a_0+\Delta},\quad c_i \in R,\quad \deg_R(c_i) \le a_0 + \Delta.
\end{equation}
For $f \in \mathcal{A}$, let $M_f$ be multiplication by $f$ in the squarefree basis, and define the full and punctured elementary symmetric functions $E_j(f) \coloneqq [y^j]\det(1 + y M_f)$ and $\widetilde{E}_j(f) \coloneqq E_j(f) + f(0)\widetilde{E}_{j-1}(f)$ (with $\widetilde{E}_0(f) = 1$).

\begin{lemma}\label{lem:fibre-symmetric}
For every $f \in V_{u_0, a_0}$ and $j \ge 1$, both $E_j(f)$ and $\widetilde{E}_j(f)$ satisfy $\deg_R \le j(a_0 + 2\Delta)$, independent of $m_{\mathfrak{p}}$.
\end{lemma}
\begin{proof}
Set $M_j(a) \coloneqq \max_{f \in V_{u_0,a}} \deg_R(E_j(f))$. Reducing a product of $f$ with a basis monomial lowers coordinate degree by $1$ per square at cost $\le 1$ in $R$-degree, giving the crude bound $M_j(a) \le j(2m_{\mathfrak{p}} + 2m_{\mathfrak{p}} u_0 + a)$. By interpolating $E_j(\sum_i z_i f_i)$ (homogeneous of degree $j$ in $z_i$) at $j+1$ points per variable, substituting the coefficients $c_i$ of~\eqref{eq:square-budget} adds at most $j(a+\Delta)$ to the degree. Since $E_j(f)^2 = E_j(f^2)$ in characteristic $2$, Lemma~\ref{lem:fibre-filtration} yields
\begin{align}
  2 M_j(a) \;\le\; j(a + \Delta) + M_j(a + \Delta).
\end{align}
Hence the excess $L_j(a) \coloneqq M_j(a) - j(a + 2\Delta)$ obeys $2 L_j(a) \le L_j(a + \Delta)$. Iterating $h'$ times and inserting the crude bound gives $L_j(a) \le 2^{-h'} L_j(a + h'\Delta) \le 2^{-h'}\cdot 2j m_{\mathfrak{p}}(1+u_0) \to 0$ as $h' \to \infty$ at fixed $m_{\mathfrak{p}}$. Thus $M_j(a) \le j(a + 2\Delta)$, and $\widetilde{E}_j(f)$ inherits the same bound since $f(0) \in \overline{\mathbb{E}}$.
\end{proof}

Applying the same interpolation in an extra indeterminate $\varrho = \eta_\alpha/\Theta^3$ to $f = \sum_i \varrho^{b_i} f_i$ ($0 \le b_i \le b_2$) simultaneously bounds the $\varrho$-degree of $\widetilde{E}_j(f)$ by $j b_2$. Given $2^{\ell-1} + 1$ weight-$w$ expressions $P_1,\dots,P_{2^{\ell-1}+1}$ from Proposition~\ref{prop:fibre-rank}, the normalized product $f = \Theta^{-(2^{\ell-1}+1)w}\prod_{i=1}^{2^{\ell-1}+1} P_i$ satisfies these bounds with $u_0 \coloneqq 7(2^{\ell-1}+1)s_*$, $a_0 \coloneqq 28(2^{\ell-1}+1)s_*$, and $b_2 \coloneqq 42(2^{\ell-1}+1)s_*$. Put $r_0 \coloneqq a_0 + 8u_0(2b_0+2)$, set $J_* \coloneqq \Theta^{3(r_0+b_2)+1}\eta_\alpha^{3r_0+1}$, and define the adjusted product section $T_* \coloneqq J_* \prod_{i=1}^{2^{\ell-1}+1} P_i$ of weight $t_0 \coloneqq (2^{\ell-1}+1)w + 12r_0 + 3b_2 + 4$, together with $d_1 \coloneqq 2^{\ell-1} t_0$. Then for every $j \ge 1$, the polynomial $S_j(Z) \coloneqq (J_* \Theta^{(2^{\ell-1}+1)w})^j \widetilde{E}_j(f)$ is homogeneous in $Z$ of weight $j t_0$ and divisible by $(\Theta\eta_\alpha)^j$, so it vanishes off chart $\alpha$ together with the actual fiber symmetric function and agrees with it on the chart and at $\xi$. Because $P_1,\dots,P_{2^{\ell-1}+1}$ are defined over $\mathbb{E}$, the coefficients of $S_j(Z)$ lie in a finite extension $\mathbb{E}_1/\mathbb{E}$ while its evaluations at all $\mathbb{E}$-rational points of $Z$ (including every cell of $B_0$ and $\xi$) lie in $\mathbb{E}$. Picking $\eta_1 \in \mathbb{E}_1$ with $\Tr_{\mathbb{E}_1/\mathbb{E}}(\eta_1) = 1$ and replacing each coefficient $c \in \mathbb{E}_1$ of $S_j(Z)$ by $\Tr_{\mathbb{E}_1/\mathbb{E}}(\eta_1 c) \in \mathbb{E}$ descends $S_j(Z)$ to $\mathbb{E}[Z]$ without changing its weight, divisibility by $(\Theta\eta_\alpha)^j$, or values at $\mathbb{E}$-rational points.

\begin{proposition}\label{prop:traces}
Set $b_1 \coloneqq 2^{\ell-1} b$, let $m_0$ be any power of $2$, and set $\lambda_0 \coloneqq 2^{\ell-1} b_1 m_0$. There exist homogeneous characteristic-$2$ polynomials $Q_i(Z)$ of weights $2^i t_0$ ($0 \le i < \ell$) such that the weight-$d_1 m_0$ polynomial over $W_\ell(\mathbb{E})$ defined by
\begin{align}
  \mathcal{F}(Y) \;\coloneqq\; \sum_{i=0}^{\ell-1} 2^i \Bigl(Q_i^{(b_1 m_0)}(Y^{m_0})\Bigr)^{2^{\ell-1-i}}
\end{align}
(where $Q_i^{(a)}$ raises each coefficient to its $a$-th Teichm\"uller power) satisfies
\begin{equation}\label{eq:trace-poly}
  \sum_{\widetilde{\sigma} \in \pi_{\mathfrak{p}}^{-1}(\sigma)} \widehat{T}_*(\widetilde{\sigma})^{\lambda_0}
  \;=\; \mathcal{F}\bigl(\widehat{Z}(\sigma)^{b_1}\bigr),
  \qquad
  \sum_{\omega \in \Omega_\xi} \widehat{T}_*(\omega)^{\lambda_0}
  \;=\; \mathcal{F}\bigl(\widehat{\xi}^{\,b_1}\bigr)
  \qquad \text{in } W_\ell(\mathbb{E}),
\end{equation}
for every top cube $\sigma \in B_0(2^\ell)$. Every monomial exponent of $\mathcal{F}$ is divisible by $m_0$, and $d_1$ is independent of $m_{\mathfrak{p}}$ and $m_0$.
\end{proposition}
\begin{proof}
Define symmetric homogeneous polynomials $U_i(z)$ over $\mathbb{Q}$ in a tuple of variables $z = (z_\alpha)$ recursively by $\sum_\alpha z_\alpha^{2^i} = \sum_{j=0}^i 2^j U_j(z)^{2^{i-j}}$. Comparing the $(i-1)$-st identity at $z^2$ with the $i$-th identity and using that $U_j(z^2) \equiv U_j(z)^2 \pmod{2}$ implies $2^j U_j(z^2)^{2^{i-1-j}} \equiv 2^j U_j(z)^{2^{i-j}} \pmod{2^i}$ proves by induction that every $U_i$ has integer coefficients. Writing $U_i = B_i(e_1,\dots,e_{2^i})$ in the elementary symmetric functions and setting $Q_i(Z) \coloneqq \overline{B}_i(S_1(Z), \dots, S_{2^i}(Z)) \bmod 2$ yields homogeneous polynomials of weight $2^i t_0$. Evaluating the identity at $i = \ell - 1$ on $z_\omega = \widehat{T}_*(\omega)^{b_1 m_0}$ reduces $U_j(z) \bmod 2$ to $Q_j(Z)^{b_1 m_0}$. Replacing $U_j(z)$ by the lift $Q_j^{(b_1 m_0)}(Y^{m_0})$ congruent modulo $2$ changes its $2^{\ell-1-j}$-th power only modulo $2^{\ell-j}$, leaving $2^j(\cdots)$ exact modulo $2^\ell$.
\end{proof}

We now show how to localize a $W_\ell(\mathbb{E})$-linear integral on weighted polynomials to a single point $(1, \widehat{\alpha})$. Let $S^{(s)} \coloneqq W_s(\mathbb{E})[A, Z_1, \dots, Z_v]$ be the weighted polynomial ring with $\wt A = 1$ and $\wt Z_q = w_q \ge 1$, write $S^{(s)}_u$ for its weight-$u$ component, and set $\overline{S} \coloneqq S^{(1)}$. Define $L(v, d)$ to be the maximum length of a sequence $\beta_1,\dots,\beta_r \in \mathbb{Z}_{\ge 0}^v$ with $|\beta_i|_1 \le 2^i d$ and $\beta_i \not\le \beta_j$ coordinatewise for $i < j$ (finite by Dickson's lemma and K\"onig's lemma), and set $C(v, d) \coloneqq d\,2^{L(v,d)+2}$. Given a target weight $d \ge 40$, put $J \coloneqq \ell(\ell-1)/2$ and $h_j \coloneqq \dim_{\mathbb{E}}\overline{S}_{2^j d}$, define
\begin{equation}\label{eq:eval-budget}
  a_1 \;\coloneqq\; J + (\ell - 1)\Bigl(1 + \ell\sum_{j=0}^J h_j\Bigr),
\end{equation}
and set $d_2 \coloneqq d\,2^{a_1}$ and choose $D_1 \ge d_2 + C(v, d_2)$.
For $J \le a \le a_1$, let $\mathcal{U}_a \subseteq S^{(\ell)}_{d 2^a}$ be the $W_\ell(\mathbb{E})$-span of monomials $(A^{i_0}\prod_q Z_q^{i_q})^{2^a}$ of weight $d 2^a$.

\begin{proposition}\label{prop:eval}
Let $\Psi : S^{(\ell)}_{D_1} \to W_\ell(\mathbb{E})$ be $W_\ell(\mathbb{E})$-linear with $\Psi(A^{D_1}) \in W_\ell(\mathbb{E})^\times$. After a finite extension of $\mathbb{E}$, there exist an integer $J \le a \le a_1$, a point $\alpha \in \mathbb{E}^v$, and a multiplier form $g \in S^{(\ell)}_{D_1 - d 2^a}$ such that
\begin{equation}\label{eq:eval-functional}
  \Psi(g P) \;=\; P(1, \widehat{\alpha}) \qquad \text{for all } P \in \mathcal{U}_a,
\end{equation}
and moreover $(1, \alpha)$ annihilates every $f \in \overline{S}_u$ ($0 \le u \le d_2$) satisfying $\overline{\Psi}(f H) = 0$ for all $H \in \overline{S}_{D_1-u}$.
\end{proposition}
\begin{proof}
Let $\Psi_s$ be the reduction of $\Psi$ modulo $2^s$, and let $I^{(s)}_u \coloneqq \{P \in S^{(s)}_u : \Psi_s(PH) = 0\;\forall H \in S^{(s)}_{D_1-u}\}$ be the left pairing kernel (with mod-$2$ reduction $\overline{I^{(s)}_u}$).

Take a basis $\{F_i\}$ of $I^{(1)}_{d_2}$ and set $f_i(X_1,\dots,X_v) \coloneqq F_i(1, X_1^{w_1},\dots,X_v^{w_v})$ (ordinary degree $\le d_2$). If the $f_i$ had no common zero over $\overline{\mathbb{E}}$, Buchberger's S-polynomial completion in graded lexicographic order adds at most $L(v, d_2)$ new leading monomials (each at most doubling the degree), producing a Nullstellensatz certificate $1 = \sum_i h_i f_i$ with $\deg(h_i f_i) < C(v, d_2)$. Projecting each $h_i$ onto monomials whose $X_q$-exponents are divisible by $w_q$, substituting back $Z_q = X_q^{w_q}$, and homogenizing with $A$ to weight $D_1$ yields $A^{D_1} = \sum_i G_i F_i$, contradicting $\Psi(A^{D_1}) \in W_\ell(\mathbb{E})^\times$. Thus $\{F_i\}$ has a common zero $(1, \alpha)$, and we extend $\mathbb{E}$ to contain $\alpha$ (kernels commute with finite free Witt extensions). Multiplying by $A^{d_2-u}$ shows that $(1,\alpha)$ annihilates $I^{(1)}_u$ for all $u \le d_2$.

Next, for $0 \le j \le J$, $1 \le s \le \ell$, and $J \le c \le a_1$, the $\mathbb{E}$-subspaces $K_{c,s,j} \coloneqq \{f \in \overline{S}_{d 2^j} : f^{2^{c-j}} \in \overline{I^{(s)}_{d 2^c}}\}$ increase with $c$ and have combined dimension at most $\ell\sum_{j=0}^J h_j$. Partitioning $[J, a_1]$ into $1 + \ell\sum_{j=0}^J h_j$ consecutive intervals of length $\ell - 1$ yields a right endpoint $a \in [J, a_1]$ at which $K_{a-r,s,j} = K_{a,s,j}$ for all $0 \le r < \ell$, $1 \le s \le \ell$, and $0 \le j \le J$.

Set $u = d 2^a$ and $j_s \coloneqq J - s(s-1)/2$ (note $j_\ell = 0$). We prove by induction on $s \ge 1$ that every $P \in I^{(s)}_u$ whose monomial exponents are all multiples of $2^{a - j_s}$ satisfies $P(1, \widehat{\alpha}) = 0$ in $W_s(\mathbb{E})$. The base case $s = 1$ was proved above. For $s \ge 2$, let $j = j_s$ and $e = a - j \ge s - 1$. Since $\mathbb{E}$ is perfect, $\overline{P} = f^{2^e}$ for some $f \in K_{a,s,j} = K_{a-(s-1),s,j}$, supplying $V \in I^{(s)}_{u/2^{s-1}}$ with $\overline{V} = f^{2^{e-(s-1)}}$. Lift $f$ homogeneously to $\widetilde{f}$ in the full torsion-free Witt polynomial ring $W(\mathbb{E})[A, Z_1, \dots, Z_v]$. Reducing modulo $2^s$, the congruence $\widetilde{f}^{\,2^{e-(s-1)}} \equiv V \pmod{2}$ implies $\widetilde{f}^{\,2^e} \equiv V^{2^{s-1}} \in I^{(s)}_u$ over $W_s(\mathbb{E})$, while $f(1,\alpha) = 0$ gives $\widetilde{f}(1,\widehat{\alpha})^{2^e} = 0$ in $W_s(\mathbb{E})$ (as $2^e \ge s$). Moreover, applying $X\partial_X(\widetilde{f}^{\,2^e}) = 2^e \widetilde{f}^{\,2^e-1} X\partial_X\widetilde{f}$ in $W(\mathbb{E})[A, Z_1, \dots, Z_v]$ for every variable $X \in \{A, Z_1, \dots, Z_v\}$ and then reducing modulo $2^s$ shows that every surviving monomial of $\widetilde{f}^{\,2^e} \bmod 2^s$ has all exponents divisible by $2^{e-(s-1)} = 2^{a - j_{s-1}}$. Hence $P' \coloneqq \frac{1}{2}(P - \widetilde{f}^{\,2^e}) \bmod 2^{s-1}$ lies in $I^{(s-1)}_u$ and satisfies the exponent divisibility for $s-1$, completing the induction.

At $s = \ell$, evaluation at $(1, \widehat{\alpha})$ annihilates $\mathcal{U}_a \cap I^{(\ell)}_u$. Putting the multiplication pairing $\mathcal{U}_a \times S^{(\ell)}_{D_1 - u} \to W_\ell(\mathbb{E})$ in Smith normal form over the chain ring $W_\ell(\mathbb{E})$, a diagonal entry $2^c$ has left kernel $2^{\ell-c}W_\ell(\mathbb{E})$, so any functional killing that kernel lies in $2^c W_\ell(\mathbb{E})$, the image of the right factor. This yields $g \in S^{(\ell)}_{D_1 - u}$ satisfying~\eqref{eq:eval-functional}.
\end{proof}

We can now fix the base parameters independently of the growing place $\mathfrak{p}$ and prove Theorem~\ref{thm:trace-pairing}. Fix $\ell, h, b$ satisfying Section~\ref{sec:witt} ($h \ge 2^{2\ell+1}$ and $b \ge 2^{3\ell} h$), and choose odd $M$ large enough for the spectral threshold in Section~\ref{sec:code}. This fixes $b_0$, the number $v$ of base sections in $Z$ besides $\Theta$, and the target weight $d_1 = 2^{\ell-1} t_0 \ge 40$, which in turn fixes $a_1$ and $D_1$ in~\eqref{eq:eval-budget} for $d = d_1$. Next choose $\nu$ (a multiple of $4$) large enough for Sections~\ref{sec:base} and~\ref{sec:code} and satisfying
\begin{align}
  2^\nu \;>\; \max\bigl\{2^{3\ell+5} b,\; 2 b_1 D_1,\; 4\cdot 2^{2\ell-2} b_1 2^{a_1} w\bigr\},
\end{align}
and fix the walking places $\mathfrak{p}_1,\dots,\mathfrak{p}_{2^\ell}$ together with the fixed chart auxiliary orbit of Section~\ref{subsec:deck-decomp} (whereas the interpolation auxiliary orbit of degree $> m_{\mathfrak{p}}$ used in the proof of Proposition~\ref{prop:fibre-rank} is chosen only after $\mathfrak{p}$ and does not enter the fixed base data). Let $h_0$ be the Teichm\"uller lift of $\Theta^{2^{\nu - 1} - b_1 D_1}\bar{\Theta}^{2^{\nu - 1}}$. By~\eqref{eq:base-unit-mod2}, the functional $\Psi(P) \coloneqq \int_{B_0} P(\widehat{Z}^{b_1})\, h_0\, d\mu_{B_0}$ sends $A^{D_1}$ to $\int_{B_0} \widehat{\mathcal{N}}^{\,2^{\nu - 1}}\, d\mu_{B_0} \in W_\ell(\mathbb{E})^\times$.

Applying Proposition~\ref{prop:eval} to $\Psi$ yields $m_0 = 2^a$ ($a \le a_1$), a residue point $(1, \alpha)$, and a multiplier $g \in S^{(\ell)}_{D_1 - d_1 m_0}$ with $\Psi(gP) = P(1,\widehat{\alpha})$ on $\mathcal{U}_a$. Setting $\xi \coloneqq (1, \alpha^{1/b_1})$ by inverse Frobenius, every homogeneous relation of weight $\le 40$ on $Z$ (after raising its coefficients to the $b_1$-th power) lies in the mod-$2$ kernel of $\Psi$ and hence vanishes at $(1,\alpha)$, so $\xi$ satisfies all chart and connection relations. Fix a chart $\alpha$ with $\eta_\alpha(\xi) \ne 0$, enlarge $\mathbb{E}$ to a finite field of square cardinality $\lvert\mathbb{E}\rvert = q_0^2$ containing these fixed data, all $\mathbb{F}_{q_i^2}$, and all fixed frame changes, and set $n_0 \coloneqq b_1 m_0$, $p_0 \coloneqq n_0 w$, and $\lambda_0 \coloneqq 2^{\ell-1} n_0$. Then $b \mid n_0$ and $b \le p_0 \le 2^\nu / (4\cdot 2^{2\ell-2})$, and all local parameters are fixed before choosing the growing congruence place $\mathfrak{p}$ of Proposition~\ref{prop:fibre-rank}.

\begin{proof}[Proof of Theorem~\ref{thm:trace-pairing}]
The trace pairing $(x, y) \mapsto \Tr_{W_\ell(A_{\mathfrak{p}})/W_\ell(\mathbb{E})}(x y)$ on $W_\ell(A_{\mathfrak{p}})$ is perfect, since its mod-$2$ reduction is the nondegenerate trace pairing of the product of finite separable field extensions $A_{\mathfrak{p}} = \prod_{\beta=1}^{r} \mathbb{F}_{\lvert\mathbb{E}\rvert^{d_\beta}}$ over $\mathbb{E}$. Every $W_\ell(\mathbb{E})$-linear functional $\lambda : W_\ell(A_{\mathfrak{p}}) \to W_\ell(\mathbb{E})$ therefore takes the form $\lambda(y) = \Tr_{W_\ell(A_{\mathfrak{p}})/W_\ell(\mathbb{E})}(\theta y)$ for a unique $\theta \in W_\ell(A_{\mathfrak{p}})$.

Write $\lambda_0 = 2^{\ell-1} n_0 = 2^s$ for the fixed integer $s \ge 0$ determined above. First consider $\theta = \widehat{z}$ for $z \in A_{\mathfrak{p}}$, and set the base multiplier on $\widetilde{\sigma} \in \pi_{\mathfrak{p}}^{-1}(\sigma)$ to be
\begin{align}
  g_z(\widetilde{\sigma}) \;\coloneqq\;
  h_0(\sigma)\,
  g\bigl(\widehat{Z}(\sigma)^{b_1}\bigr)\,
  \frac{\widehat{J}_*(\sigma)^{\lambda_0}\,\widehat{P}_z(\widetilde{\sigma})^{\lambda_0}}{\widehat{J}_*(\xi)^{\lambda_0}}.
\end{align}
Every monomial in $g_z$ is an admissible base multiplier (Section~\ref{sec:witt}), since
\begin{align}
\begin{aligned}
  (2^\nu - b_1 D_1) + b_1(D_1 - d_1 m_0) + \lambda_0(\wt J_* + w)
  &\;=\; 2^\nu - \lambda_0\bigl(t_0 - \wt J_* - w\bigr) \\
  &\;=\; 2^\nu - 2^{2\ell-2} p_0.
\end{aligned}
\end{align}
Setting $T_* = J_* P_z\prod_{i=1}^{2^{\ell-1}} P_{u_i}$, Theorem~\ref{prop:readout}, Proposition~\ref{prop:traces}, and Proposition~\ref{prop:eval} yield
\begin{align}
\begin{aligned}
  \int_{X_{\mathfrak{p}}} g_z\,\widetilde{\alpha}_{P_{u_1}}\cdots\widetilde{\alpha}_{P_{u_{2^{\ell-1}}}}\, d\mu_{X_{\mathfrak{p}}}
  &\;=\; \widehat{J}_*(\xi)^{-\lambda_0}\,\Psi(g\mathcal{F})
   \;=\; \widehat{J}_*(\xi)^{-\lambda_0}\,\mathcal{F}\bigl(\widehat{\xi}^{\,b_1}\bigr) \\
  &\;=\; \sum_{\omega \in \Omega_\xi} \widehat{z}(\omega)^{\lambda_0}\prod_{i=1}^{2^{\ell-1}} \widehat{u}_i(\omega)^{\lambda_0} \\
  &\;=\; \Fr^s\!\Bigl(\Tr_{W_\ell(A_{\mathfrak{p}})/W_\ell(\mathbb{E})}\bigl(\widehat{z}\,\widehat{u}_1\cdots\widehat{u}_{2^{\ell-1}}\bigr)\Bigr),
\end{aligned}
\end{align}
where the last equality holds because $\widehat{x}^{\lambda_0} = \Fr^s(\widehat{x})$ on Teichm\"uller lifts and the sum over each $\sigma_{\mathbb{E}}$-orbit of length $d_\beta$ is the trace of $W_\ell(\mathbb{F}_{\lvert\mathbb{E}\rvert^{d_\beta}})/W_\ell(\mathbb{E})$ (with no division by orbit lengths). Finally, expanding $\theta \in W_\ell(A_{\mathfrak{p}})$ in Teichm\"uller digits $\theta = \sum_{j=0}^{\ell-1} 2^j \widehat{z}_j$ and setting $g_\lambda \coloneqq \sum_{j=0}^{\ell-1} 2^j g_{z_j}$, since $\Fr^s$ fixes each $2^j$, this yields $\Fr^s\bigl(\Tr_{W_\ell(A_{\mathfrak{p}})/W_\ell(\mathbb{E})}(\theta\,\widehat{u}_1\cdots\widehat{u}_{2^{\ell-1}})\bigr) = \Fr^s\bigl(\lambda(\widehat{u}_1\cdots\widehat{u}_{2^{\ell-1}})\bigr)$ and establishes~\eqref{eq:trace-pairing}.
\end{proof}

\begin{proof}[Proof of Proposition~\ref{prop:decoder}]
Working blockwise on the factors of $A_{\mathfrak{p}} = \prod_{\beta=1}^{r} \mathbb{F}_{\lvert\mathbb{E}\rvert^{d_\beta}}$, it suffices to treat a single factor $\mathbb{F}_{\lvert\mathbb{E}\rvert^d}$. For $d < 2^{2\ell-2} q_0(q_0+1)$, set $k_d = 1$ with the constant inclusion and any $\mathbb{E}$-linear projection fixing $\mathbb{E}$. Otherwise, choose the largest $a \ge 1$ with $2^{2\ell-2}(q_0+1)q_0^a \le d$, and put $u \coloneqq q_0^a$ and $k_d \coloneqq (q_0 - 1)u$. Over $\mathbb{E} = \mathbb{F}_{q_0^2}$, the Artin--Schreier curve tower of Garcia and Stichtenoth~\cite{GS96} provides a smooth projective geometrically integral curve $C_a$ of genus $g \le q_0^a - q_0 < u$ with at least $(q_0 - 1)q_0^a + 1 = k_d + 1$ $\mathbb{E}$-rational points.

Let $B_d$ be the number of closed points of $C_a$ of degree $d$, and set $U_0 \coloneqq q_0^2$, $Y \coloneqq U_0^{d/2}$, and $N_j \coloneqq \#C_a(\mathbb{F}_{U_0^j})$. Points over $\mathbb{F}_{U_0^d}$ in shorter orbits have degree $\le \lfloor d/2\rfloor$, so Hasse--Weil gives
\begin{align}
  d B_d \;\ge\; N_d - \sum_{i=1}^{\lfloor d/2\rfloor} N_i
  \;\ge\; Y^2 + 1 - 2g Y - \tfrac{4}{3}Y - Y - 4g\sqrt{Y}
  \;\ge\; Y^2 + 1 - \bigl(6g + \tfrac{7}{3}\bigr)Y \;>\; 0,
\end{align}
using $d \ge 2^{2\ell-2}(q_0+1)u \ge 12 u$ (as $\ell \ge 2$, $q_0 \ge 2$) so $Y \ge 2^{12u} > 6u + 7/3$. Pick a closed point $P_*$ of degree $d$ (identifying its residue field with $\mathbb{F}_{\lvert\mathbb{E}\rvert^d}$) and $k_d + 1$ distinct $\mathbb{E}$-rational points $P_1, \dots, P_{k_d}, P_\infty$. For $D_* \coloneqq (k_d + 2g - 1)P_\infty$, Riemann--Roch gives $\dim L(D_*) - \dim L(D_* - \sum_i P_i) = k_d$, so evaluation at $(P_1,\dots,P_{k_d})$ maps $L(D_*)$ onto $\mathbb{E}^{k_d}$. Choose a linear right inverse $s : \mathbb{E}^{k_d} \to L(D_*)$ and define $\phi(v) \coloneqq s(v)(P_*)$. Since $2^{2\ell-2}\deg D_* \le 2^{2\ell-2}((q_0+1)u - 1) < d$, evaluation at $P_*$ is injective on $L(2^{2\ell-2} D_*)$. Inverting evaluation at $P_*$ on its image, evaluating the recovered function at $(P_1,\dots,P_{k_d})$, and extending linearly to $\mathbb{F}_{\lvert\mathbb{E}\rvert^d}$ yields $\psi$ satisfying~\eqref{eq:decoder}. By maximality of $a$, $k_d \ge u > d / (2^{2\ell-2} q_0(q_0+1))$.
\end{proof}

\subsection{Proof of the main theorem}\label{sec:code}

Consider the three-term cochain complex
\begin{equation}\label{eq:css-complex}
  C^1\bigl(X_{\mathfrak{p}}, \mathcal{L}_{X_{\mathfrak{p}}}(1)\bigr)
  \;\xrightarrow{\;\delta_1\;}\;
  C^2\bigl(X_{\mathfrak{p}}, \mathcal{L}_{X_{\mathfrak{p}}}(1)\bigr)
  \;\xrightarrow{\;\delta_2\;}\;
  C^3\bigl(X_{\mathfrak{p}}, \mathcal{L}_{X_{\mathfrak{p}}}(1)\bigr).
\end{equation}
Choosing an $\mathbb{F}_2$-basis on each stalk of $\mathcal{L}_{X_{\mathfrak{p}}}(1)$ identifies $C^2(X_{\mathfrak{p}}, \mathcal{L}_{X_{\mathfrak{p}}}(1)) \cong \mathbb{F}_2^N$, where $N \coloneqq \dim_{\mathbb{F}_2} C^2(X_{\mathfrak{p}}, \mathcal{L}_{X_{\mathfrak{p}}}(1)) = \Theta_\ell(q_{\mathfrak{p}}^2)$. As in Section~\ref{sec:prelim}, this defines a binary CSS code on $N$ physical qubits with parity-check matrices $H_Z \coloneqq \delta_2$ and $H_X \coloneqq \delta_1^{\top}$, cocycles $\mathcal{Z} \coloneqq \ker\delta_2$, and coboundaries $\mathcal{B} \coloneqq \im\delta_1$. Since all stalk dimensions and incidence degrees are bounded independently of $\mathfrak{p}$, both $H_X$ and $H_Z$ have $O_\ell(1)$ row and column weights.

To establish linear distance and constant soundness directly on the arithmetic base $B_{\mathfrak{p}}$, apply the cellular pushforward isomorphism~\eqref{eq:pushforward-iso} along $p_B : X_{\mathfrak{p}} \to B_{\mathfrak{p}}$:
\begin{align}
  C^\bdot\bigl(X_{\mathfrak{p}},\, \mathcal{L}_{X_{\mathfrak{p}}}(1)\bigr)
  \;\cong\;
  C^\bdot\bigl(B_{\mathfrak{p}},\, (p_B)_*\mathcal{L}_{X_{\mathfrak{p}}}(1)\bigr).
\end{align}
Choosing the direct-sum bases on the pushforward stalks only permutes the rows and columns of $H_X$ and $H_Z$. We use the parallel-face graphs of $B_{\mathfrak{p}}$ throughout. Fix a base face $f$ with active axes $I$, a vertex $v \le f$, and a lift of $v$ to the product of the trees and the complete bipartite graphs. Such a lift identifies the entire upper star at once. Indeed, \eqref{eq:bott-action} acts simply transitively on the fiber vertices of any prescribed type, so every fiber coface has a unique representative through the chosen fiber vertex. Each active axis then has one free opposite label. Put
\begin{equation}
  V_{i,(e,a)} \coloneqq \mathcal{L}_{\widetilde{X}_i}(1)_{(e,a)}, \qquad
  W_{i,e} \coloneqq \bigoplus_{a \in \mathbb{Z}/2^\ell} V_{i,(e,a)}, \qquad
  R \coloneqq \dim_{\mathbb{E}} W_{i,e} = 2^\ell b^2(b - h + 1)^2.
\end{equation}
Writing $e(i)$ for the edge of $f$ at $v$ in direction $i \in I$, distributivity in~\eqref{eq:stalk} identifies the local costar complex with
\begin{align}
  \bigotimes_{i \in I} W_{i,e(i)}
  \;\otimes\;
  \bigotimes_{i \notin I} \Bigl[\, C_i \hookrightarrow \bigoplus_{e \ni v} W_{i,e} \,\Bigr],
\end{align}
where $C_i$ is the image of the injective direction-$i$ vertex restriction in~\eqref{eq:direction-row} at weight one. Each inactive factor has $q_i + 1$ vector symbols. By~\cite[Lemma~4.2.1]{GJ}, the local transpose is exact below the top and its top kernel is
\begin{equation}
  \mathcal{K}(f)
  \;=\;
  \bigotimes_{i \in I} W_{i,e(i)}^*
  \;\otimes\;
  \bigotimes_{i \notin I} C_i^\perp.
\end{equation}
For $f \le g$, retaining only top cofaces containing $g$ evaluates the newly active factors. This gives the kernel system of~\cite[(7.4)--(7.6)]{GJ} with local rows $C_i^\perp$. The projections commute with inverse-transpose changes of basis within each top-face block, so one vertex lift suffices for each star.

We use separate invertible changes of basis within each edge symbol for $C_i$ and $C_i^\perp$, which preserve base-face support. Fix an axis $i$ and write $q = q_i$, $F_0 = \sqrt{q}$, and $D_r = D_{i,r}^{(1,1)} = p_0\frac{q-1}{2^\nu+1} + b + h - 2 F_0(b-r)$ from~\eqref{eq:row-degrees} on each opposite-endpoint slot of degree $0 \le r \le 2b - h - 1$. In the local frame at the first endpoint write $P = \xi_+$, $\mathbf{X} = P + \mathrm{u}\xi_-$, and $\mathbf{Y} = P + \mathrm{v}\xi_-$. The second endpoint uses the conjugate frame. Choosing a linear form $\lambda(\mathbf{X})$ nonvanishing on $\mathbb{P}^1(\mathbb{F}_q)$, multiplying each jet by $\lambda(\mathbf{X})^{b-1-h}$, and expanding in $\{X_0^{b-1-j}X_1^j\}_{j=0}^{b-1}$ with coefficients in $\mathbb{E}[X_0^b, X_1^b]$ gives both excited-mode and zero-mode terms degree $D_r - h$ in $P$, embedding $C_i$ into a direct sum of $R$ codes $\operatorname{PRS}_q(D_r - h)$ with $r$ varying by slot. Here the zero mode contributes the factors $\det(P,\mathbf{X})^h \det(P,\mathbf{Y})^{b-h}$ in the two jet variables, giving degree $D_{i,r}^{(1,0)} + b = D_r - h$ in $P$. Restricting $C_i$ to excited modes and expanding in $\{X_0^{(D_r - j)\bmod b} X_1^j\}_{j=0}^{b-1}$ surjects onto a direct sum of Frobenius-permuted copies of $\operatorname{PRS}_q(\lfloor(D_r - j)/b\rfloor)$, so dualizing embeds $C_i^\perp$ into the dual of that direct sum. The coordinate changes within a symbol are invertible. The indicated $b$ monomials, reduced along $\mathbf{X} = P + \mathrm{u}\xi_-$ modulo $\mathrm{u}^b$, form a basis, as is seen in either affine chart by using the successive powers of the affine coordinate after removing a common unit. The $\mathbf{Y}$ coordinate is an ordinary change of homogeneous basis. Under a M\"obius bijection $\mathbb{P}^1(\mathbb{F}_q) \to \Omega_i$, these PRS codes identify up to coordinate scalings with Reed--Solomon codes on $\Omega_i$ of relative dimensions $\frac{p_0}{2^\nu+1} + O(b/F_0)$ and $1 - \frac{p_0}{b(2^\nu+1)} + O(b/F_0)$, all in $[\varepsilon, 1 - \varepsilon]$ for $\varepsilon = 1/(8\cdot 2^\nu)$ once $\nu$ is large (as $b \le p_0 \le 2^\nu/(4\cdot 2^{2\ell-2})$). By Theorem~\ref{thm:ext-gj} (using~\cite[Theorem~11.1.4]{GJ}), the scalar RS summands have product expansion over every field extension with $\kappa_*^{-1} \le C_0 (8 K_0 2^\nu)^{c_0}$, where $K_0 = q_{2^\ell}/q_1 \le 2^{4\nu(2^\ell-1)}$. Splitting the grid by summand indices and recombining the decompositions gives inverse constant $C = R/\kappa_*$ for the direct sums, since each scalar axis now has length $R(q_i+1)$. Restricting one axis to a subcode costs at most $C \mapsto C + C^2$ by the argument of~\cite[Lemma~10]{KP2025Extendable}. Indeed, the component projected onto a complement of the subcode belongs slice by slice to the sum on the other axes. Its weight is bounded by the original number of lines in this direction times their length, so redecomposition costs at most $C^2$ times the input weight. For a singleton the distance can only increase. Thus all nonempty subtuples on either side have expansion $\kappa_1 \ge c_2\, 2^{-c_3\nu}$ with $c_2, c_3 > 0$ depending only on $\ell, h, b$.

In each of the two systems use the above scalar coordinates locally, leaving the active factors passive. Let $a = 2^\ell - |I|$, $0 \le j < a$, $n_- = \min_i (q_i + 1)$, and $\kappa_{a,j}$ be as in~\cite[(4.1)]{GJ} with parameters $\kappa_1, K_0$. A relative degree-$j$ base block splits into $R^j$ fine blocks. Hence for a local coboundary $z$ in relative degree $j+1$, \cite[Proposition~4.3.1]{GJ} gives a primitive $y$ with
\begin{equation}
  R n_- \kappa_{a,j} |y|_{\mathrm{base}}
  \;\le\;
  R n_- \kappa_{a,j} |y|_{\mathrm{fine}}
  \;\le\;
  |z|_{\mathrm{fine}}
  \;\le\;
  R^{j+1} |z|_{\mathrm{base}}.
\end{equation}
Together with local exactness this proves~\cite[(4.2)]{GJ} on both systems with constant $R^{-j}\kappa_{a,j}$.

By Section~\ref{subsec:arith-base}, for sufficiently large $\deg\mathfrak{p}$, $B_{\mathfrak{p}}$ has the unique common face property and connected parallel-face graphs of each fixed transverse type with nontrivial normalized singular values at most $\lambda \le 2^{1-\nu(M+2)}$. The proofs of~\cite[Theorem~6.3.1 and Lemma~6.4.1]{GJ} use only the local filling inequality on coefficients. Apply them in degrees $2, 3$ on the pushforward and $2^\ell - 2, 2^\ell - 1$ on $\mathcal{K}$. In~\cite[(6.6)]{GJ}, the resulting $L_j$ are bounded by $2^{O_{\ell,h,b}(\nu)}$ independently of $M$. Taking odd $M$ and then $\nu$ sufficiently large gives $\lambda L_j < 1/2$. The transpose transfer in the proofs of~\cite[Proposition~7.3.3 and Corollary~7.4.1]{GJ} applies by the local exactness and kernel description above, since the horizontal cube contraction acts separately on each coefficient. All relevant face counts are $\Theta_\ell(N)$ and the block dimensions are bounded independently of $\mathfrak{p}$. Thus~\cite[Proposition~8.1.1]{GJ}, with trace-dual bases and the check names interchanged, gives $d = \Omega_\ell(N)$ and $\rho = \Omega_\ell(1)$~\cite{AharonovEldar2015QLTC} for $(H_X, H_Z)$.

Take $[\alpha_1],\dots,[\alpha_k] \in H^2(X_{\mathfrak{p}}, \mathcal{L}_{X_{\mathfrak{p}}}(1))$ from Theorem~\ref{thm:address} as the first $k_{R_\ell} \coloneqq k = \Theta_\ell(N)$ logical qubits, and fix a $\mathbb{Z}/2^\ell$-linear projection $\pi : W_\ell(\mathbb{E}) \to \mathbb{Z}/2^\ell$ with $\pi(1) = 1$. For any phase mask $\mathbf{m} = (m_1,\dots,m_k) \in (\mathbb{Z}/2^\ell)^k$, evaluating the cochain-level Pontryagin representative $A_\ell(y)$ of~\eqref{eq:cochain-pw} on a bitstring $y \in \{0,1\}^N$ defines
\begin{equation}\label{eq:phase-inv}
  \Phi_{\mathbf{m}}(y)
  \;\coloneqq\;
  \pi\!\left(\int_{X_{\mathfrak{p}}} \Bigl(\sum_{j=1}^k m_j g_j\Bigr)\, A_\ell(y)\, d\mu_{X_{\mathfrak{p}}}\right)
  \;\in\; \mathbb{Z}/2^\ell.
\end{equation}
By Proposition~\ref{prop:witt-op}, Theorem~\ref{prop:readout}(1), and~\eqref{eq:coord-readout}, $\Phi_{\mathbf{m}}$ is a cohomology invariant evaluating to $\sum_{j=1}^k m_j b_j \pmod{2^\ell}$ on any cocycle with logical bits $b_1,\dots,b_k$ along $[\alpha_1],\dots,[\alpha_k]$ and all complementary logical bits zero. Because $A_\ell(y)$ is computed cube by cube and the integral is additive, $\Phi_{\mathbf{m}}(y)$ is a sparse polynomial of degree at most $2^{\ell-1}$ whose monomials are supported on subsets $S$ of size at most $2^{\ell-1}$ within individual top cubes of $X_{\mathfrak{p}}$. Pre-adjoining one parity qubit and its bounded-weight $Z$-check for every nonempty subset $J$ of size at most $2^{\ell-1}$ inside a top cube~\cite{Webster_2023} defines a single fixed CSS code (independent of $\mathbf{m}$) that increases the physical length by a constant factor $O_\ell(1)$ while preserving LDPC check weights, linear distance, and constant soundness. Expanding each monomial via the parity identity
\begin{equation}\label{eq:parity-decomp}
  2^{|S|-1}\prod_{i\in S} y_i
  \;=\;
  \sum_{\varnothing \ne J \subseteq S} (-1)^{|J|-1}\Bigl(\bigoplus_{i\in J} y_i\Bigr)
\end{equation}
from~\cite{Webster_2023} and merging the resulting phase coefficients on each parity qubit realizes $U_{\Phi_{\mathbf{m}}}$, and hence $\bigotimes_{j=1}^k R_\ell^{m_j}$, as a single layer of physical single-qubit diagonal rotations of level $L = \ell + 2^{\ell-1} - 1$. This completes the proof of Theorem~\ref{thm:main}.

\section{Physical interpretation through adelic Chern--Simons theory}\label{sec:physics}

In the adelic viewpoint on gauge theory, the group scheme $\mathbf{G} = \prod_{i=1}^{2^\ell} \SL_2$ produces both continuum and discrete spacetimes through the same quotient $\Gamma \backslash \mathcal{B}(\mathbf{G}, K_v)$ as the place $v$ varies. Over the real place $v = \infty$, the continuous value group $\log|\mathbb{R}^\times|_\infty = \mathbb{R}$ makes $\mathcal{B}(\mathbf{G}, \mathbb{R}) \cong \mathbf{G}(\mathbb{R})/K_\infty \cong (\mathbb{H}^2)^{2^\ell}$ a smooth symmetric space (with $K_\infty$ a maximal compact subgroup), so $M_\infty = \Gamma_\infty \backslash \mathbf{G}(\mathbb{R})/K_\infty$ is a compact locally symmetric manifold carrying the de~Rham complex $\Omega^\bdot(M_\infty, \mathcal{E}_\infty)$ of differential forms valued in a homogeneous bundle. Over non-Archimedean completions $K_{\mathfrak{p}_i}$ (here at the finite places $\mathfrak{p}_1,\dots,\mathfrak{p}_{2^\ell}$ of $K = \mathbb{F}_2(x)$, the equal-characteristic counterpart of $\mathbb{Q}_p$), the discrete valuation partitions every apartment into cells and turns the same quotient into the Bruhat--Tits cubical complex $B_{\mathfrak{p}} = \Gamma_{\mathfrak{p}} \backslash \prod_{i=1}^{2^\ell} \mathcal{T}_i$ of Section~\ref{sec:base}, while the smooth de~Rham complex is replaced by the cellular cochain complex $C^\bdot(B_{\mathfrak{p}}, \mathcal{L}_{B_{\mathfrak{p}}}(d))$. The local field content mirrors this bifurcation: at each vertex along axis $i$, the $q_i + 1$ incident edges are parametrized by the residue projective line $\mathbb{P}^1(\mathbb{F}_{q_i})$, and the stalk $\mathbb{E}[X_0, X_1]_r = H^0(\mathbb{P}^1, \mathcal{O}_{\mathbb{P}^1}(r)) \cong \operatorname{Sym}^r(\mathbb{E}^2)$ realizes the characteristic-$2$ Borel--Weil spin-$r/2$ representation of $\SL_2(\mathbb{F}_{q_i})$, the non-Archimedean counterpart of harmonic boundary modes on $\mathbb{H}^2$.

At the Archimedean place, the bulk topological response of a $(2^\ell - 1)$-dimensional level-$2^\ell$ abelian Chern--Simons theory $A \wedge (dA)^{2^{\ell-1}-1}$ on a $2^\ell$-dimensional spacetime $M^{2^\ell}$ assigns to a $U(1)$ gauge curvature $2$-form $F_A = dA$ the quantized phase
\begin{equation}\label{eq:cs-continuum}
  \exp\left(\frac{2\pi i}{2^\ell} \int_{M^{2^\ell}} F_A^{2^{\ell-1}}\right).
\end{equation}
In our non-Archimedean realization on $X_{\mathfrak{p}}$, a $Z$-closed cochain $y \in Z^2(X_{\mathfrak{p}}, \mathcal{L}_{X_{\mathfrak{p}}}(1))$ plays the role of a discrete $\mathbb{Z}/2$ gauge curvature $2$-form, and the CSS $X$-stabilizers $y \mapsto y + \delta_1 u$ act as local gauge transformations. Because the base sheaf lives in characteristic $2$, ordinary cup powers in $\mathcal{L}_{X_{\mathfrak{p}}}(d)$ erase all higher carry digits modulo $2^\ell$. Recovering a level-$2^\ell$ topological action requires lifting the characteristic-$2$ cellular sheaf along the truncated $2$-adic Witt tower to $W_\ell\mathcal{L}_{X_{\mathfrak{p}}}(d)$ over $W_\ell(\mathbb{E}) = W(\mathbb{E})/2^\ell$, the discrete counterpart of the de~Rham--Witt lift of characteristic-$p$ differential forms to $p$-adic cohomology. Under this $2$-adic lift, the iterated Pontryagin square $\mathfrak{P}^{\ell-1}([y]) \in H^{2^\ell}(X_{\mathfrak{p}}, W_\ell\mathcal{L}_{X_{\mathfrak{p}}}(2^{\ell-1}))$ realizes the discrete Chern--Simons density $F_A^{2^{\ell-1}} \pmod{2^\ell}$, and the pairing $\Phi_{\mathbf{m}}(y)$ in~\eqref{eq:phase-inv} realizes the integrated action. Coboundary invariance of $\Phi_{\mathbf{m}}$ expresses exact discrete gauge invariance of $\exp\bigl(2\pi i\,\Phi_{\mathbf{m}}(y)/2^\ell\bigr)$, so the topological response descends to a well-defined unitary operator on the gauge-invariant code Hilbert space.

In continuum field theory, compactifying an abelian Chern--Simons theory on a product spacetime $M_{\mathrm{ext}} \times M_{\mathrm{int}}$ and integrating out the compact internal manifold $M_{\mathrm{int}}$ extracts its topological intersection number $\int_{M_{\mathrm{int}}} c_1^{2^{\ell-1}}$ and leaves an effective topological phase for the massless zero modes on $M_{\mathrm{ext}}$. Our fiber product
\begin{equation}\label{eq:kk-spacetime}
  X_{\mathfrak{p}} \;=\; B_{\mathfrak{p}} \times_{I^{2^\ell}} F
\end{equation}
is the non-Archimedean counterpart of this compactification, with the Bruhat--Tits quotient $B_{\mathfrak{p}}$ serving as the macroscopic spacetime and the finite Bott tower $F$ serving as the compact internal space carrying the unit background flux $\bigl\langle \phi^*c_1(\mathcal{O}_{\CP}(1))^{2^{\ell-1}}, [F]\bigr\rangle \equiv 1 \pmod{2^\ell}$. Pushing the coupled sheaf $\mathcal{L}_{X_{\mathfrak{p}}}(1)$ forward along $p_B : X_{\mathfrak{p}} \to B_{\mathfrak{p}}$ performs Kaluza--Klein dimensional reduction on the field content, splitting each direction into the massless zero mode $\iota_0(\varphi)$ (whose source cocycles $\alpha_\varphi = p_F^*\omega_F \smile \iota_0(\varphi)$ factorize into the internal flux on $F$ times a macroscopic scalar field on $B_{\mathfrak{p}}$) and the massive fiber excitations $\psi \otimes f$ in~\eqref{eq:direction-row}. From this perspective, the projective-line moment cancellation in Lemma~\ref{lem:moment-cancel} and Theorem~\ref{prop:readout} is an exact Kaluza--Klein decoupling theorem: integrating the $2$-adic Chern--Simons density over the internal fundamental cycle $[F]$ and the base star moments annihilates every massive fiber mode identically modulo $2^\ell$, leaving a pure zero-mode effective action on $B_{\mathfrak{p}}$. Passing from $B_0$ to the growing congruence covers $B_{\mathfrak{p}} \to B_0$ then populates this macroscopic base with multiple independent zero-mode flavors governed by the covering deck group.

\section*{Acknowledgments}

This work is supported in part by NSFC under Grant No.~12475023, the Dushi Program, and startup funding from YMSC.

The authors developed the key insights and strategies, building on their prior work. Generative AI tools assisted with completing the proof details and aspects of the presentation. The authors take full responsibility for the content of the paper.

\bibliographystyle{unsrturl}
\bibliography{references}

\end{document}